\documentclass[12pt,a4paper]{article}
\usepackage[utf8]{inputenc}
\usepackage{amsmath}
\usepackage{amsthm}
\usepackage{amsfonts}
\usepackage{bm,bbm}
\usepackage{multirow,array}
\usepackage{amssymb}
\usepackage{graphicx}
\usepackage[left=2cm,right=2cm,top=3cm,bottom=3cm]{geometry}
\usepackage[english]{babel}
\usepackage{setspace}
\usepackage[authoryear,round]{natbib}
\usepackage[nodvipsnames]{color}
\usepackage{tikz}
\usetikzlibrary{arrows.meta}
\usetikzlibrary{matrix,arrows}
\usepackage{subfig}
\usepackage{xcolor}
\usepackage{booktabs}
\usepackage{enumerate}
\usepackage{url}
\usepackage[pagebackref=false, linktoc=all]{hyperref}
\hypersetup{colorlinks = true, unicode=true,  urlcolor=blue, linkcolor=blue, filecolor=blue, citecolor=blue}
\usetikzlibrary{calc}

\newtheorem{theorem}{Theorem}

\newtheorem{lemma}[theorem]{Lemma}
\newtheorem{proposition}[theorem]{Proposition}
\newtheorem{corollary}[theorem]{Corollary}

\newtheorem{example}{Example}

\begin{document}

\pagenumbering{Alph}
\begin{titlepage}
\title{
The Design of Experience and the Discovery of Preferences\thanks{
Some preliminary results on preference discovery through bundles
were first presented in our working paper
``How do you know you won't like it if you've (never) tried it?
Preference discovery and data design.''
We thank Matteo Aggio, Georgy Artemov, Ivan Balbuzanov, Matteo Bizzarri, Arthur Campbell, Federico Crudu, Alberto Dalmazzo, Domenico Fabrizi, Francesco Feri, Junnan He, Weijia Li, Simon Loertscher, Tiziano Razzolini, Roberto Rozzi, Alex Teytelboym, Chengsi Wang, Simon Weidenholzer, Yves Zenou and the participants in the seminars at ANU, ECARES, University of Melbourne, Universities Complutense and Carlos III of Madrid, Monash University, S.~Anna in Pisa, and to the conferences 2024 ASSET, 2nd DISEI, 26th Max Weber Fellows at EUI, 2024 NSE Conference, 23rd SAET, 35th Stony Brook on Game Theory, WEHIA 2023. SDL gratefully acknowledges funds from FWO-foundation for the project \textit{``Diffusion of Misinformation in Social Networks"} (id. 42933), AM from the F-New Frontiers grant by the University of Siena and from FIN-RIC 2024 grant by Universitas Mercatorum.}}
\author{Sebastiano Della Lena\thanks{Department of Economics, Monash University. Email: sebastiano.dellalena@monash.edu.}
\and
Alessio Muscillo\thanks{Department of Economics, Statistics and Business, Universitas Mercatorum. Email: alessio.muscillo@unimercatorum.it}
\and Paolo Pin\thanks{Department of Economics, Universit\`a di Siena \& BIDSA, Universit\`a Bocconi. Email: paolo.pin@unisi.it}}
\date{December 2026\\}
\maketitle
\vspace{-15.5pt}
\begin{abstract}

Consumers discover their preferences through experience, but firms often design the experiences from which consumers learn. We develop a data-design framework in which consumers infer the value of individual goods or attributes from the utility of bundles. By choosing which goods consumers experience together, a designer can accelerate preference discovery, sustain misperceptions, or even amplify them. Even without knowing consumers' true or perceived preferences, a designer can use their consumption history to control learning: \textit{popularity-biased} designs reinforce familiar consumption patterns and slow discovery, while \textit{correlation-breaking} designs accelerate it. We then study a monopolist who designs the product through which consumers learn. The monopolist favors familiarity in mass markets and discovery in niche markets, sacrificing expected margins to influence learning. As the product category becomes more attractive, the monopolist serves a larger share of consumers, who discover less about their underlying preferences. Restricting learning can increase total surplus at consumers’ expense.
\end{abstract}
\vspace{4pt}
{\small
{\textit{JEL} classification codes: } D81, D83, D85, L12.
\vspace{-1.5pt}}

\thispagestyle{empty}

\end{titlepage}

\pagenumbering{arabic}
\section{Introduction}
Experience is often necessary for individuals to discover what they value.
Consumers may be uncertain about the quality of a product \citep{nelson1970}, but they may also be uncertain about their own preferences \citep{slovic1995,delaney2020,grenet2022}. When several goods or attributes are experienced together, consumers may learn how much they like the combination while remaining uncertain about what they like about it.  Preference discovery therefore depends on how consumption experiences are structured. Yet these experiences are often designed by firms whose profits depend on what consumers learn.

Consider a firm that designs a product consumers can try before buying. By choosing which attributes to combine, the firm determines both what it sells and what consumers can learn from the trial. A more informative trial may persuade some consumers to buy while dissuading others.  When does a profit-maximizing firm benefit from promoting discovery, and when from limiting it?

To address these issues,
we develop a \emph{data-design} framework in which consumption generates the data from which consumers infer their preferences.
The key insight is that more experience need not lead to successful preference discovery. Repeated exposure to similar combinations may leave consumers unable to disentangle the contributions of individual components, whereas relatively small changes in composition may reveal previously unidentified preferences.

Our contribution is twofold. First, we characterize how consumption experiences shape preference discovery. Past consumption defines a network linking goods experienced together. Its structure determines how a new experience affects beliefs about individual goods and identifies the bundles that most effectively promote or hinder learning, even when the designer knows neither consumers' true preferences nor their beliefs.
Second, we characterize the incentives of a profit-maximizing monopolist who designs the very product through which consumers learn their preferences.
The monopolist favors familiarity in mass markets and discovery in niche markets, sacrificing expected margins to influence learning. The larger the market he serves, the less consumers discover about their underlying preferences. Restricting learning in mass markets can increase total surplus at consumers' expense.

We develop a model in which a consumer (she) has stable but unknown preferences over individual goods or attributes, while a designer (he) chooses the bundles she experiences over time. A bundle may consist of several goods consumed together or of the attributes of a single product, so that data design is also product design. Each consumption experience generates a single, noisy observation of the utility of the bundle, from which the consumer infers the contributions of its individual components.

The co-consumption network links goods (or attributes) experienced together and
determines how a \emph{consumption surprise}, the difference between
realized and expected utility, propagates across goods.
We interpret these propagation effects as externalities between goods, which can be positive or negative: a surprise can raise the estimated value of some goods and lower that of others, including goods that have never appeared in the same bundle but are connected through paths of past co-consumption. As a result, the informativeness of new experiences depends on the correlation structure of exposure. When exposure generates sufficiently rich variation, preferences are learned; when it is concentrated along correlated dimensions, information becomes redundant and learning may fail.\footnote{This mechanism reproduces patterns often associated with constructed preferences \citep{slovic1995}, such as shifting or locally inconsistent evaluations, within a rational learning framework. Here, the ``context'' of elicitation can be interpreted as the bundle in which goods are experienced: when goods are evaluated jointly, their effects on perceived utility become statistically interdependent, so that the inferred value of one depends on the others with which it is consumed.}

Our first set of results characterizes what data design can achieve when the designer observes both true and estimated preferences. As a benchmark, holding bundle size fixed, experiencing each good separately and equally often minimizes the mean squared error of estimated preferences. Knowledge of estimation errors allows the designer to target specific misperceptions. Bundles orthogonal to the estimation error leave estimated preferences unchanged in expectation. Moreover, combining an undervalued and an overvalued good can generate a positive surprise that raises the estimated value of both, reinforcing the initial overvaluation.

Our second set of results concerns robust design, which does not rely on knowing true or estimated preferences. Even in this case, the designer can control the speed of learning through the geometry of past consumption. \emph{Popularity-biased} exposure, aligned with the \emph{eigenvector centrality} of the co-occurrence network, places more weight on goods that have been frequently consumed together and reinforces the dominant pattern of past consumption. It is the most effective robust way to slow learning, both locally and in the long run, because it remains so when repeated. \emph{Correlation-breaking} exposure, aligned with what we call \emph{correlation centrality}, instead introduces variation along the least explored direction of past consumption and is the most effective robust way to speed up learning locally.

We then apply the framework to a monopolist selling a bundle of goods or attributes that consumers try before committing to a purchase, as in a free trial preceding a subscription or a purchase with a right of return. The product is both what he sells and the experience from which consumers learn, so in choosing what to sell he chooses how dispersed their valuations become. This generates the demand rotations studied by \citet{johnson2006}, with past consumption determining their feasible range. When all products have the same expected margin, a monopolist serving a \textit{mass market}, whose price lies below the average valuation, loses from dispersion and offers popularity-biased exposure, while one serving a \textit{niche market}, whose price lies above it, gains from dispersion and offers correlation-breaking exposure. When margins differ, the monopolist faces a trade-off between the intrinsic profitability of a product and the information it generates, and gives up some margin to influence learning. The spectral properties of past consumption bound how far the optimal product lies from the designs that minimize or maximize learning. As the product category becomes more attractive, the monopolist serves a strictly larger share of consumers with a strictly less informative product. Although the monopolist values learning only through its effect on demand for his own product, consumers also discover less about their preferences across goods and attributes.
Knowledge of consumers' shared biases can reverse his incentives to inform them: he preserves an overvaluation only when his margin covers the correction that learning brings.

When consumers' beliefs are correct on average, learning creates information rents that a single price cannot extract.
Relative to the product with the highest expected margin, the monopolist's design raises consumer surplus in niche markets and lowers it in mass markets. Yet, when expected margins differ, even a niche monopolist who sacrifices margin to promote discovery induces less learning than would be socially efficient under monopoly pricing. The implications for efficiency are more nuanced. When expected margins are equal, the monopolist switches to popularity-biased exposure strictly before it becomes socially efficient under monopoly pricing. At intermediate levels of category attractiveness, popularity bias reduces both consumer and total surplus. At sufficiently high levels, it increases total surplus at consumers' expense.

These results speak to recent empirical and policy discussions on recommendation systems. Empirical research documents a persistent \textit{popularity bias} in algorithmic recommendation, an overexposure of already prominent goods that limits novelty and diversity \cite[as surveyed in][]{klimashevskaia2024}. Our results provide an economic rationale for such exposure when a firm serves a mass market, even without knowing consumers' estimation errors.\footnote{In \citet{acemoglub2024}, by contrast, platforms harm consumers by exploiting what data reveal about their misperceptions. On algorithms in digital markets, see also \citet{calvano2020} on pricing and collusion.} Regulatory initiatives such as the European Union's Digital Services Act have increased scrutiny of recommendation systems \citep{busch2023}. Our results suggest that the incentives to restrict preference discovery may be particularly relevant in mass-market environments, and that information about consumers' biases deserves attention alongside rules on exposure.

\paragraph{Related literature.} The paper relates to the literature on taste uncertainty and preference discovery, which studies how consumers learn about their own preferences through experience \citep[e.g.,][]{ok2012,cooke2017,cerreia2023}. We contribute by showing how the structure of the data generated by past consumption, which depends on the goods consumed together, determines how much consumers learn about their preferences from new experiences. Moreover, since experience can be designed by someone with his own objectives, how much consumers discover becomes an economic outcome, shaped by the market the firm serves.

Bundling has long been studied as a tool for price discrimination and surplus extraction \citep{adams1976,mcafee1989}, and as a source of entry deterrence and market power \citep{nalebuff2004}.\footnote{See also \citet{whinston1990} on foreclosure, \citet{haghpanah2021} on when pure bundling is optimal, and \citet{loertscher2022} on optimal randomization in the form of conflation and rationing.} We identify an additional, informational effect: bundles generate the data from which consumers learn their own preferences. In \citet{pernoud2025}, a buyer chooses what to learn about her values before purchase, and bundling is the seller's response to what she learns. In our paper, the bundle is itself what consumers learn from. The seller therefore chooses what they learn when he chooses what to sell, and past consumption determines how much each bundle can teach.

Our analysis of product design builds on \citet{johnson2006}, who show that profits are U-shaped in the dispersion of consumers' valuations, with low dispersion favoring mass-market supply and high dispersion niche production. In our setting, dispersion is not chosen directly but generated by what consumers learn from the product, within a range determined by past consumption. \citet{bergemann2006} find a similar dichotomy for a monopolist selling a new experience good. In their model, consumers learn the value of a single good, and the monopolist uses prices to influence who learns, while in ours he designs bundles to influence how much they learn about multiple goods or attributes.

The paper also relates to information design, which studies how a sender shapes receivers' beliefs by choosing an information structure \citep{kamenica2011,bergemann2019}, and to its applications to digital markets and to sellers who influence what buyers learn about their valuations \citep{BergemannBonatti2024,ElliottGaleottiKohLi2026,fainmesser2026,bergemann2026}. We move one step back, from the design of signals to the design of the data that generate them. The designer chooses which goods consumers experience together, and what they learn depends on the bundle and their consumption history. We refer to this as \emph{data design}, a form of constrained information design in which the same choice determines both the information consumers receive and the utility they experience.\footnote{In early work by \citet{lewis1994}, by contrast, the seller chooses how much buyers learn about their tastes without changing the product, and often prefers to supply either the best information or none.}

The networks in our paper, possibly signed, link goods through past consumption. They differ from networks of consumers \citep{galeotti2009,campbell2013,fainmesser2016} or of products \citep{ushchev2018} in industrial organization, and from those of social learning \citep{golub2010,dellalena2026}. They connect the paper to spectral methods in economics \citep{golub2025} and to network interventions, which use eigenvectors to characterize optimal targeting \citep{galeotti2020,galeotti2026,DasarathaGolubShahMimeo}. Here, eigenvectors identify the directions along which preference learning can be slowed down or accelerated.

Finally, our learning results relate to optimal experimental design and statistical learning \citep[e.g.,][]{Kiefer1959,LaiWei1982,Pukelsheim2006}. Related work in economics studies how agents choose which correlated signals to acquire \citep{LiangMu2020}, or which correlated attributes to reveal in order to influence others \citep{Bardhi2024}. While experimental design asks how to generate informative observations, we characterize the experiences from which consumers learn the least as well as the most, and ask when a firm has an incentive to offer each.

\section{The Model}
\label{sec:model}
We model the repeated interaction between a \emph{consumer} (she) and a \emph{designer} (he) in discrete time. At each date $t$, the designer can offer the consumer a \emph{bundle} $\mathbf{x}_t=(x_{i,t})_{i\in I}\in\mathbb{R}^n$, where $I$ is a finite set of cardinality $n$ and $x_{i,t}$ is the amount or intensity of good (or attribute) $i$. A bundle may thus be a set of goods consumed jointly or a product composed of several attributes. Entries may record quantities or simply presence, and can be negative, for instance when measured relative to a reference bundle or along characteristics that go in opposite directions. We denote by $\{\mathbf{e}_i\}_{i\in I}$ the canonical basis of $\mathbb{R}^n$.

The designer may be a firm that wants to raise demand, a platform that wants engagement, or a policymaker who wants support for a reform. In each case he acts through the same channel: the bundles he offers, and hence the data from which the consumer learns.

\subsection{Preferences of the consumer}

The consumer has \emph{linear} preferences over $\mathbb{R}^n$, represented by the vector of marginal utilities $\bm{\beta}:=(\beta_{i})_{i \in I} \in \mathbb{R}^n$, such that, for all $i,j \in I$, $i  \succsim_{\bm{\beta}} j \ \Leftrightarrow \ \beta_i \geq \beta_j$.
The profile $\bm{\beta}$ is exogenous and constant over time, and reflects subjective tastes or objective qualities.

The consumer does not know her preferences $\bm{\beta}$.
We denote by $\hat{\bm{\beta}}_t:=(\hat{\beta}_{i,t})_{i \in I} \in \mathbb{R}^n$ the consumer's estimated preferences at time $t$.
These may rank goods differently from $\bm{\beta}$, with $i\succsim_{\bm{\beta}} j$ but $j\succ_{\hat{\bm{\beta}}_t} i$ for some $i,j\in I$.

After consuming bundle $\mathbf{x}_t$, the consumer experiences utility
\begin{equation}
\label{eq: utility}
u_t = \alpha + \mathbf{x}_t' \bm{\beta} + \varepsilon_t,
\end{equation}
where $\varepsilon_t \sim \mathcal{N}(0,\sigma^2)$ is an i.i.d.\ idiosyncratic shock. Thus, $u_t$ is a noisy signal about the utility of the bundle $\mathbf{x}_t$ as a whole, not of its components. We assume that the consumer knows the baseline utility $\alpha$.\footnote{Appendix \ref{app:alpha} relaxes this assumption by allowing the consumer to $(i)$ hold a misspecified baseline utility and $(ii)$ recognize uncertainty about $\alpha$ and estimate it as well. The main intuitions of the model are robust to these extensions.} Appendix~\ref{subsec:complementarity} extends the analysis to interaction terms that capture complementarity or substitution among goods.

Given the realized utility, she makes inferences about her preferences and updates $\bm{\hat{\beta}}$:
$$
\mathbf{x}_{t}, \bm{\beta}
\;\xrightarrow{\ \ \text{consumption} \ \ }\;
u_t
\;\xrightarrow{\ \ \text{inference} \ \ }\;
\bm{\hat{\beta}}_t.
$$
Estimated preferences $\hat{\bm{\beta}}_t$ govern consumption decisions, such as whether to buy and at what price, as well as broader choices, such as voting over policy packages. Section~\ref{sec:monopolist} studies one such application; elsewhere we abstract from these choices to isolate the mapping from bundle design to belief updating.

\paragraph{Consumption Data}
To estimate her preferences $\bm{\beta}$, the consumer uses the entire history of past observations up to time $t$.
Let $\mathbf{X}_t := (\mathbf{x}_s)_{1 \leq s \leq t}$ denote the $t \times n$ matrix of bundles observed up to $t$.\footnote{We are agnostic about how this history was generated, as past bundles may have been chosen by the consumer or offered by a designer.}
More explicitly,

$$
\mathbf X_t := \begin{bmatrix}
     \mathbf{x}_1' \\
    \vdots \\
    \mathbf{x}_t'
\end{bmatrix}\equiv
\underset{n \  \text{goods}}{
\begin{bmatrix}
x_{1,1} &   \dots   & x_{n,1}   \\
\vdots  &   \ddots   & \vdots    \\
x_{1,t} &   \dots   & x_{n,t}   \\
\end{bmatrix}}\text{\scriptsize $t$ observations}\qquad
\mathbf u_t
=
\begin{bmatrix}
    u_1 \\
    \vdots \\
    u_t
\end{bmatrix}
\in \mathbb{R}^{t}.
$$
The key object of the paper is $\bm{Z}_{t} := \mathbf{X}_t'\mathbf{X}_t \in \mathbb R^{n \times n}$, which summarizes the structure of exposure, that is, how goods have been experienced together. When entries are dummies that simply record whether a good is present, $\bm{Z}_{t}$ is a \emph{co-occurrence matrix}: its diagonal counts how often each good has appeared, and its off-diagonal entries how often two goods have appeared together.\footnote{In general, $z_{ij,t}=\sum_{s\le t}x_{i,s}x_{j,s}$. When entries are continuous quantities rather than dummies, the interpretation is analogous, with intensity as well as frequency determining the size of each entry. The off-diagonal entry $z_{ij,t}$ is zero if goods $i$ and $j$ have never been in the same bundle, and negative if they tend to enter bundles with opposite signs.} In econometric terms, $\bm{Z}_t$ is, up to the factor $1/\sigma^2$, the \textit{information}, or \textit{precision}, \textit{matrix} associated with the consumer's past observations.
Throughout the main text, we assume that $\bm{Z}_t$ is full rank. Appendix~\ref{subsec:multicoll} treats the case in which it is not, as in the first periods when $t < n$ or when some observations are redundant, and shows that estimated preferences and their evolution over time remain well defined at every $t$.

\begin{example}[Line]\label{ex:line}
Consider four goods. Suppose the consumer has first tasted each good once in isolation, $\mathbf{x}_s=\mathbf{e}_s$ for $s=1,\dots,4$, and has then consumed the bundles $\mathbf{x}_5=(1,1,0,0)$, $\mathbf{x}_6=(0,1,1,0)$, and $\mathbf{x}_7=(0,0,1,1)$. Stacking these seven bundles gives the consumption history $\bm{X}_t$ and the co-occurrence matrix, $\bm{Z}_t=\bm{X}_t'\bm{X}_t$:

\bigskip
\bigskip
\noindent
\begin{minipage}{0.55\linewidth}
\[
\bm{Z}_t=
\begin{bmatrix}
2 & 1 & 0 & 0 \\
1 & 3 & 1 & 0 \\
0 & 1 & 3 & 1 \\
0 & 0 & 1 & 2
\end{bmatrix}
\]
\end{minipage}\begin{minipage}{0.45\linewidth}
\centering
\begin{tikzpicture}
  \foreach \x in {0, 1, 2, 3} {
      \node[circle, draw] (node\x) at (\x, 0) {};
  }
  \draw (node0) -- (node1) -- (node2) -- (node3);
\end{tikzpicture}

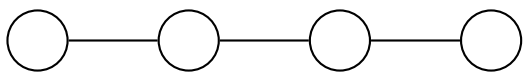
\captionof{figure}{\footnotesize Co-occurrence network.}
\label{fig:line}
\end{minipage}
\bigskip
\bigskip

The associated \emph{co-occurrence network}, in which goods are nodes and $z_{ij,t}$ is the weight of the link between $i$ and $j$, is a line (Figure~\ref{fig:line}): links are undirected and connect goods that have been consumed together.
 The initial singletons ensure that $\bm{Z}_t$ has full rank; with the three bundles alone, the four goods could not be separately identified.\end{example}

\paragraph{Updating of preferences}
At each $t$, the consumer estimates $\bm{\beta}$ from the previous $t$ observations.
Formally, the estimator $\hat{\bm{\beta}}_t$ maximizes the likelihood function
\begin{equation}
\hat{\bm{\beta}}_t \in \arg \max_{\bm\beta} \; \mathcal{L}(\bm{\beta}\,|\,\mathbf{u}_t,\mathbf{X}_t)
:= \prod_{s=1}^t f(u_s\,|\,\bm{\beta}, \mathbf{x}_s),
\label{eq:likelihood}
\end{equation}
where  $f\left(u_s|\bm{\beta}, \mathbf{x}_s\right)$ is the density function of $u_s$ given the preferences $\bm{\beta}$ and  bundle $\mathbf{x}_s $.

Since utility is linear in $\bm{\beta}$ and errors are i.i.d.\ and normally distributed with mean zero, maximizing~\eqref{eq:likelihood} is equivalent to standard ordinary least squares (OLS).
The estimator after $t$ observations is therefore
\begin{equation}\label{eq: beta}
\hat{\bm{\beta}}_t=\bm{W}_t\,\mathbf{X}_t'(\mathbf{u}_t-\mathbf{1}\alpha),
\qquad \bm{W}_t:=\bm{Z}_t^{-1}=(\mathbf{X}_t'\mathbf{X}_t)^{-1},
\end{equation}
where $w_{ij,t}$ denotes the $(i,j)$ entry of $\bm{W}_t$. For bundle sequences independent of the consumption shocks, the variance-covariance matrix of the estimator conditional on $\mathbf{X}_t$ is $\sigma^2\bm{W}_t$. The diagonal entries, $w_{ii,t}$, measure the uncertainty about each preference $\beta_i$, while the off-diagonal entries, $w_{ij,t}$, capture how past consumption makes experience with good $i$ informative about the preference for good $j$, $\beta_j$.

\begin{example}[Line, cont.]\label{ex:linecov}
In Example~\ref{ex:line}, the inverse of the co-occurrence matrix is

\bigskip
\bigskip
\noindent
\begin{minipage}{0.6\linewidth}
\[
\bm{W}_t=\frac{1}{21}
\begin{bmatrix}
13 & -5 & 2 & -1 \\
-5 & 10 & -4 & 2 \\
2 & -4 & 10 & -5 \\
-1 & 2 & -5 & 13
\end{bmatrix}
\]
\end{minipage}\begin{minipage}{0.4\linewidth}
\centering
\begin{tikzpicture}
  \foreach \x in {0, 1, 2, 3} {
      \node[circle, draw] (node\x) at (\x*0.8, 0) {};
  }
  \draw[red] (node0) -- (node1) -- (node2) -- (node3);
  \draw[red] (node0) to[out=-90, in=-90] (node3);
  \foreach \start/\end in {0/2, 1/3} {
      \draw[blue] (node\start) to[out=90, in=90] (node\end);
  }
\end{tikzpicture}

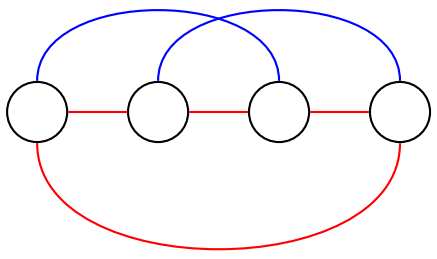
\captionof{figure}{\footnotesize Covariance network (red: negative, blue: positive).}
\label{fig:linecov}
\end{minipage}
\bigskip
\bigskip

Its off-diagonal entries define the covariance network (Figure~\ref{fig:linecov}). Unlike the co-occurrence network, it is complete, since goods never consumed together are still linked through chains of co-consumption, and signed: a positive link means that the two estimates tend to move together, and a negative link that they move in opposite directions. In the line, goods at odd distance are negatively linked, and goods at even distance positively.
\end{example}

\subsection{Dynamic updating and correlated externalities} \label{sec:dynup}

When the consumer receives a new bundle $\mathbf{x}_t$ at time $t$, she expects utility $\alpha+\mathbf{x}'_t\hat{\bm{\beta}}_{t-1}$. Because of errors in her estimates and the noise $\varepsilon_t$, she will likely experience something different. We call the difference between experienced and expected utility the \emph{consumption surprise}, $\Delta u_t:=u_t-(\alpha+\mathbf{x}'_t\hat{\bm{\beta}}_{t-1})=\mathbf{x}'_t(\bm{\beta}-\hat{\bm{\beta}}_{t-1})+\varepsilon_t$, which can be positive or negative. The surprise changes her estimates according to a simple linear rule.

\begin{proposition}
    \label{prop:1}
    The estimated preferences at time $t$ in equation \eqref{eq: beta}
    can be written as
    \begin{equation}
    \hat{\bm{\beta}}_t =\hat{\bm{\beta}}_{t-1}+ \bm{\omega}_t \Delta u_t
    \label{eq: betap1}
    \end{equation}
    with $\bm{\omega}_t:=\frac{1}{1+ \mathbf{x}_{t}'\bm{W}_{t-1} \mathbf{x}_{t}} \bm{W}_{t-1}  \mathbf{x}_t$. In particular, for each $i \in I$
    \begin{equation}
    \hat{\beta}_{i,t} = \hat{\beta}_{i,t-1} + \frac{\sum_{j=1 }^{n} w_{ij,t-1} x_{j,t} }{1+ Var[\hat{u}_t] /\sigma^2}\Delta u_{t}.
    \label{eq:linear_updating}
    \end{equation}
    where ${Var}[\hat{u}_t]:=\sigma^2(\mathbf{x}_{t})' \bm{W}_{t-1}  \mathbf{x}_{t}$ is the fixed-design variance of predicted utility at time $t$.
\end{proposition}

Proposition \ref{prop:1} shows that preference updating is driven by consumption surprises, and that each surprise is distributed across goods according to the covariance structure generated by past consumption.\footnote{\label{fn:bayes}Equation~\eqref{eq: betap1} can also be read in Bayesian terms. Under normality, recursive least squares coincides with sequential Bayesian updating: a consumer with prior $\bm{\beta}\sim\mathcal{N}(\hat{\bm{\beta}}_{t-1},\sigma^2\bm{W}_{t-1})$ who observes $u_t$ holds the posterior $\mathcal{N}(\hat{\bm{\beta}}_{t},\sigma^2\bm{W}_{t})$. The recursion starts from a prior $\mathcal{N}(\hat{\bm{\beta}}_{0},\sigma^2\bm{W}_{0})$. With finite $\bm{W}_0$, the posterior mean is a ridge-type estimator, and the OLS recursion obtains in the diffuse limit $\bm{W}_0=\rho\bm{I}$ with $\rho\to\infty$, which corresponds to an empty history $\bm{Z}_0$ \citep[Section~4]{Pollock2003Recursive}.}
\footnote{Given $\bm{\beta}$, future learning depends only on the current estimate $\hat{\bm{\beta}}_t$ and the co-occurrence matrix $\bm{Z}_t$, so the process is Markov in $(\hat{\bm{\beta}}_t, \bm{Z}_t)$.}

A positive surprise ($\Delta u_t>0$) raises the estimated value of the bundle, and a negative one ($\Delta u_t<0$) lowers it. This revision propagates to other goods through $\bm{W}_{t-1}$. A good $i$ with $w_{ij,t-1}=0$ for every good $j$ in the bundle is unaffected.
If $w_{ij,t-1}>0$ and $x_{j,t}>0$, good $j$ pushes $\hat\beta_{i,t}$ in the direction of the surprise. If $w_{ij,t-1}<0$, it pushes it in the opposite direction.
We call these two cases \textbf{correlated} and \textbf{anti-correlated externalities} of $j$ on $i$.
Throughout, these ``externalities'' are informational spillovers in belief updating, induced by the covariance structure of the estimator, rather than technological or payoff externalities. Their strength is measured by $|w_{ij,t-1}|$, they are symmetric because $\bm{W}_{t-1}$ is, and each good exerts a positive externality on itself, which is larger the more uncertain the consumer is about it.

The structure of $\bm{W}_t$ can be understood through its inverse $\bm{Z}_t$, the adjacency matrix of the co-occurrence network. If there is no path between $i$ and $j$ in the co-occurrence network $\bm{Z}_t$, then $w_{ij,t}=0$. Hence, consuming a bundle changes the estimates only of the goods in it and of the goods connected to them by a path.

With nonnegative bundles, two further properties hold. First, every good that has been consumed together with another good is subject to at least one anti-correlated externality, $w_{ij,t}<0$ for some $j$. Second, if the co-occurrence network is bipartite, $w_{ij,t}\ge 0$ when $i$ and $j$ are on the same side, and $w_{ij,t}\le 0$ when they are on opposite sides, as in the line of Example~1, with goods 1 and 3 on one side and goods 2 and 4 on the other.\footnote{For the first claim, let $z_{ij,t}>0$ with $j\neq i$. The $(i,j)$ entry of $\bm{W}_t\bm{Z}_t=\bm{I}$ gives $\sum_k w_{ik,t}z_{kj,t}=0$. Since $w_{ii,t}z_{ij,t}>0$ and all $z_{kj,t}\ge 0$, some $w_{ik,t}$ must be negative. For the second, let $\bm{D}$ be diagonal, with entries $1$ on one side of the network and $-1$ on the other. Then $\bm{D}\bm{Z}_t\bm{D}$ is positive definite with nonpositive off-diagonal entries, so its inverse $\bm{D}\bm{W}_t\bm{D}$ is entrywise nonnegative \citep{berman1994}. The covariance network is thus structurally balanced \citep{harary1953,dellalena2026}.}

\begin{example}[Line, cont.]\label{ex:lineupdate}
Return to Example~\ref{ex:line} and suppose the consumer tastes good 1 again in isolation and experiences a unitary positive surprise, $\Delta u_t=+1$. By Proposition~\ref{prop:1}, the revision of each estimate is given by $\bm{\omega}_t$, which is proportional to the first column of $\bm{W}_{t-1}$.

\bigskip
\bigskip
\noindent
\begin{minipage}{\linewidth}
\centering
\begin{tikzpicture}
  \foreach \x/\col in {0/blue, 1/white, 2/white, 3/white} {
      \node[circle, draw, fill=\col] (node\x) at (\x, 0) {};
  }
  \node[above=0.3cm] at (node0) {\small $\downarrow$};
  \node[below=0.3cm] at (node0) {\small $+1$};
  \draw (node0) -- (node1) -- (node2) -- (node3);
  \node[below=1cm] at (node1) {$(a)$ $\Delta u_t$};
\end{tikzpicture}
\qquad\qquad
\begin{tikzpicture}
  \foreach \x/\col in {0/blue, 1/red, 2/blue, 3/red} {
      \node[circle, draw, fill=\col] (node\x) at (\x, 0) {};
  }
  \node[above=0.3cm] at (node0) {$+0.382$};
  \node[below=0.3cm] at (node1) {$-0.147$};
  \node[above=0.3cm] at (node2) {$+0.059$};
  \node[below=0.3cm] at (node3) {$-0.029$};
  \draw (node0) -- (node1) -- (node2) -- (node3);
  \node[below=1cm] at (node1) {$(b)$ $\bm{\omega}_t$};
\end{tikzpicture}

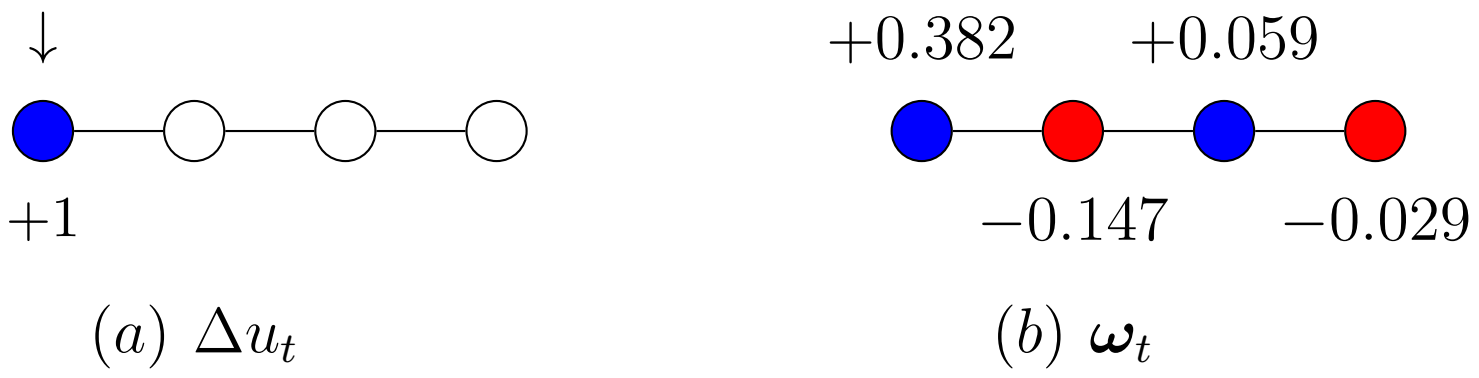
\captionof{figure}{\footnotesize Updating after tasting good 1 with a unitary positive surprise.}
\label{fig:line2}
\end{minipage}
\bigskip
\bigskip

The surprise raises the estimate of good 1 and propagates along the signs of the covariance network: the estimates of goods at odd distance from good 1 fall, and that of the good at even distance rises, even though only good 1 was consumed. The effect weakens with distance.
\end{example}

\subsection{Data Design and Learning}\label{sec:nolearn}

We now discuss how, at each point in time, a designer who observes the consumer's estimation error can design bundles to shape the updating of her estimated preferences, whatever his objective. Let $\Delta\bm{\beta}_{t}:=\hat{\bm{\beta}}_{t}-\bm{\beta}$ denote the estimation error at $t$. The expected surprise after consuming a bundle $\mathbf{x}_{t+1}$ is then $\mathbb{E}\left[\Delta u_{t+1}\right]=-\mathbf{x}'_{t+1}\Delta\bm{\beta}_t=-\sum_{i \in I }x_{i,t+1}\Delta{\beta}_{i,t}$.

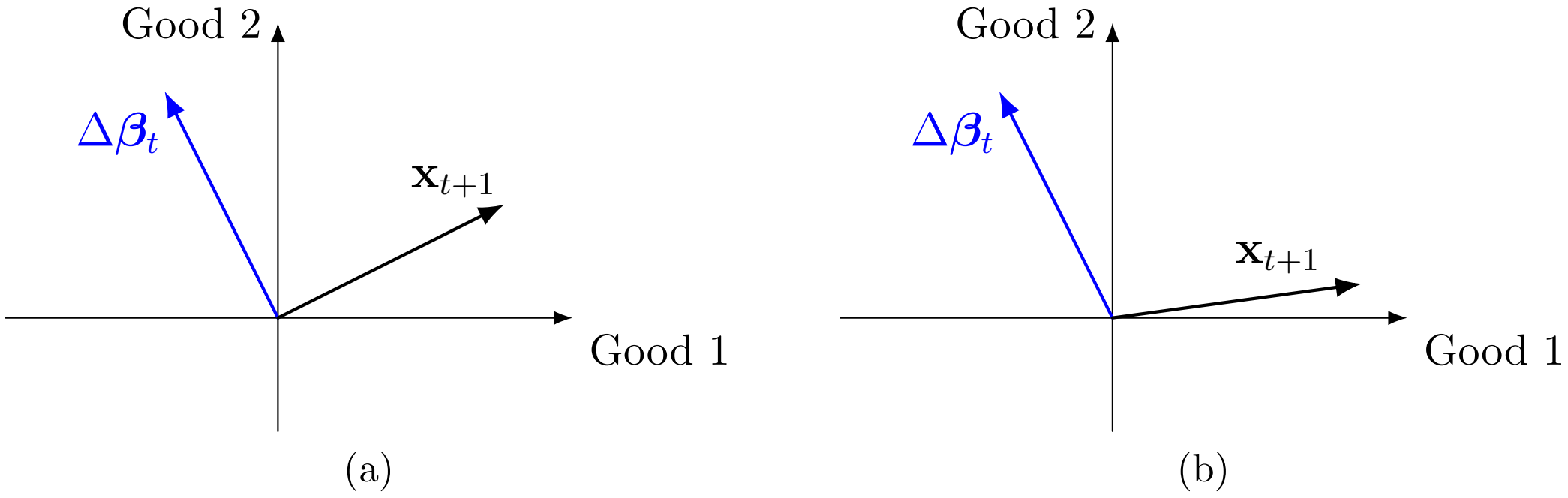
\begin{figure}[h!]
\centering

\subfloat[\small ]{
\begin{tikzpicture}[
    line cap=round,
    line join=round,
    scale=1.0,
    baseline={(O)}
]

  \coordinate (O) at (0,0);

  \draw[-{Latex}] (-2.4,0) -- (2.6,0) node[below right] {\small Good 1};
  \draw[-{Latex}] (0,-1.0) -- (0,2.6) node[left] {\small Good 2};

  \coordinate (Db) at (-1,2);
  \coordinate (xv) at (2,1);

  \draw[-{Latex}, thick, blue] (O) -- (Db)
    node[pos=0.6, xshift=-23pt, yshift=12pt] {$\Delta\bm{\beta}_t$};

  \draw[-{Latex}, thick] (O) -- (xv)
    node[pos=0.6, xshift=10pt, yshift=17pt] {$\mathbf{x}_{t+1}$};

\end{tikzpicture}
}
\hspace{1em}
\subfloat[\small ]{
\begin{tikzpicture}[
    line cap=round,
    line join=round,
    scale=1.0,
    baseline={(O)}
]

  \coordinate (O) at (0,0);

  \draw[-{Latex}] (-2.4,0) -- (2.6,0) node[below right] {\small Good 1};
  \draw[-{Latex}] (0,-1.0) -- (0,2.6) node[left] {\small Good 2};

  \coordinate (Db) at (-1,2);
  \coordinate (xv) at (2.2,0.3);

  \draw[-{Latex}, thick, blue] (O) -- (Db)
    node[pos=0.6, xshift=-23pt, yshift=12pt] {$\Delta\bm{\beta}_t$};

  \draw[-{Latex}, thick] (O) -- (xv)
    node[pos=0.6, xshift=4pt, yshift=10pt] {$\mathbf{x}_{t+1}$};

\end{tikzpicture}
}

\caption{ \footnotesize Example with $\Delta \beta_1<0$ and $\Delta \beta_2>0 $.
(a) Orthogonal bundles $\mathbf x_{t+1} \perp \Delta \bm{\beta}_t$ generate no expected surprise and leave beliefs unchanged in expectation;
(b) bundles such that $\mathbf x_{t+1}' \Delta\bm{\beta}_t < 0$ generate positive expected surprise.}

\label{fig:geometry}

\end{figure}

Not every consumption experience leads the consumer to revise her estimated preferences in expectation. When the chosen bundle combines goods in such a way that the errors on overvalued and undervalued goods offset each other, $\mathbf{x}_{t+1}'\Delta\bm{\beta}_t=0$, the experience generates \textit{no consumption surprise} in expectation and estimates remain unchanged, $\mathbb{E}[\hat{\bm{\beta}}_{t+1}]=\hat{\bm{\beta}}_t$. Geometrically, the set of such bundles forms a hyperplane orthogonal to the current estimation error vector $\Delta\bm{\beta}_t$ (see Figure~\ref{fig:geometry}a). By contrast, a bundle that places relatively more weight on \emph{undervalued} goods generates, in expectation, a \emph{positive consumption surprise}, $\mathbf{x}'_{t+1}\Delta\bm{\beta}_t<0$ (see Figure~\ref{fig:geometry}b), and, conversely, a bundle that places relatively more weight on \emph{overvalued} goods a \emph{negative consumption surprise}.

By Proposition~\ref{prop:1}, the surprise is transmitted across goods through $\bm{W}_t\mathbf{x}_{t+1}$. As a consequence, a surprise can also increase the estimated value of goods that are already overvalued, or decrease that of goods that are already undervalued, depending on the sign pattern of $\bm{W}_t$.

The following result characterizes expected updating after consuming a bundle of two goods, one overvalued and the other undervalued.

\begin{proposition}
Consider $i, j$ such that   $\Delta\beta_{i,t}>0$  and
$\Delta\beta_{j,t}<0$ and a bundle $\mathbf{x}_{t+1}=x_{i,t+1} \cdot \mathbf{e}_i +x_{j,t+1} \cdot \mathbf{e}_j $ with $x_{i,t+1}>0$ and $x_{j,t+1}>0$. Then, in expectation:

\begin{enumerate}
    \item If $\dfrac{x_{j,t+1}}{x_{i,t+1}}=-\dfrac{\Delta\beta_{i,t}}{\Delta\beta_{j,t}}$, then there is no preference updating, i.e. $\mathbb{E}[\hat{\bm{\beta}}_{t+1}]=\hat{\bm{\beta}}_t$.

    \item If $\dfrac{x_{j,t+1}}{x_{i,t+1}}>-\dfrac{\Delta\beta_{i,t}}{\Delta\beta_{j,t}}$, then the estimated  preferences of both goods increase, i.e. $\mathbb{E}[\hat{{\beta}}_{i,t+1}]>\hat{{\beta}}_{i,t}$ and $\mathbb{E}[\hat{{\beta}}_{j,t+1}]>\hat{{\beta}}_{j,t}$, if and only if either
    \begin{itemize}
    \item[(a)] the estimates are nonnegatively correlated---i.e., $w_{ij,t} \geq 0$;
    \item[(b)] or, the estimates are negatively correlated and the bundle
is sufficiently balanced---i.e., $w_{ij,t}<0$ and
\[
\frac{|w_{ij,t}|}{w_{jj,t}}
<
\frac{x_{j,t+1}}{x_{i,t+1}}
<
\frac{w_{ii,t}}{|w_{ij,t}|}.
\]
    \end{itemize}
\end{enumerate}
\label{cor:1}
\end{proposition}

Part 1 of Proposition~\ref{cor:1} identifies the composition at which the two estimation errors offset each other, so that the bundle is orthogonal to $\Delta\bm{\beta}_t$.

Part 2 considers bundles that put more weight on the undervalued good, so that expected surprise is positive. If the two goods are positively correlated (2.a), a positive surprise always increases both estimated coefficients, including that of the good that is initially overvalued. If they are negatively correlated (2.b), this happens only if the bundle is sufficiently balanced. When the undervalued good dominates the bundle, the source of the surprise is easy to identify and updating corrects both errors; when the bundle is more balanced, attribution is weaker and both estimates increase. By the same logic, a negative surprise can further reduce the estimated coefficient of a good that is already undervalued. Through data design, a designer who knows the consumer's errors can thus halt preference updating in expectation or amplify misperceptions.

\begin{figure}[h!]
\centering
\includegraphics[scale=0.45]{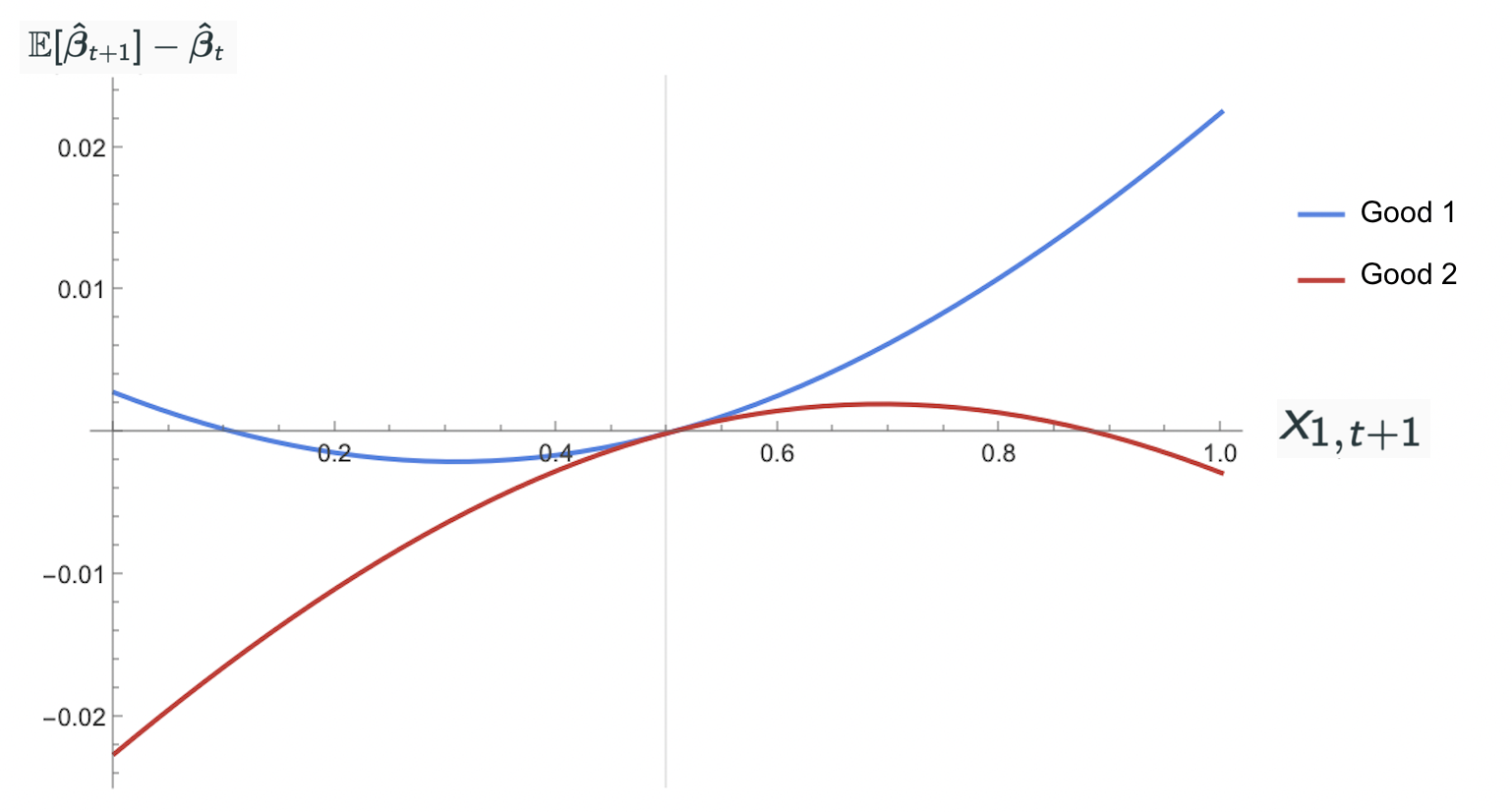}
\caption{\footnotesize{
Updates $\mathbb{E}[\bm{\hat{\beta}}_{t+1}] - \bm{\hat{\beta}}_{t}$ after consuming the bundle $\mathbf{x}_{t+1} = (x_{1,t+1}, 1 - x_{1,t+1})$, when  $w_{12,t}<0$, and the vector of
biases in estimated preferences is
$\Delta\bm{\beta}_{t} = (-0.2, 0.2)$.
If $x_{1,t+1} = \frac{1}{2}$, $\mathbf{x}_{t+1} \perp \Delta\bm{\beta}_{t}$.}}
\label{fig:directbias}
\end{figure}

Figure~\ref{fig:directbias} illustrates the mechanism when the goods are negatively correlated, $w_{12,t}<0$, for bundles $\mathbf{x}_{t+1}=(x_{1,t+1},1-x_{1,t+1})$. At $x_{1,t+1}=1/2$, the bundle is orthogonal to $\Delta\bm{\beta}_t$ and there is no expected updating. Near this point, placing more weight on the undervalued good raises both estimated preferences, while placing less weight on it lowers both. Near the extremes, one good dominates the bundle and updating reduces both biases, whatever the sign of the expected surprise.

\paragraph{Long-run}

Having characterized the local geometry of updating,
we now analyze long-run learning, identifying the
conditions under which $\hat{\bm{\beta}}_t$ converges
to $\bm{\beta}$ and the consumption patterns that make
learning faster. We measure learning quality by the mean squared error, MSE, $\mathbb{E}\left[\|\Delta\bm{\beta}_t\|_2^2\right]$, and ask which bundle sequences minimize it. For this analysis, we normalize $\|\mathbf{x}_t\|_2 = 1$, so that the results depend solely on the relative composition of the bundle, and consider bundle sequences chosen independently of the consumption shocks, so that the estimator is unbiased.\footnote{This restriction is needed for the MSE characterization in Propositions \ref{prop:LT} and \ref{prop:robust}. With bundles that respond to past surprises, long-run consistency requires additional conditions \citep{LaiWei1982}.}
We also denote by $\lambda^{\max}_t$ and $\lambda^{\min}_t$ the largest and smallest eigenvalues of $\bm{Z}_t$.

\begin{proposition}
Consider the estimated preferences dynamics in equation \eqref{eq: betap1}.
\begin{itemize}
    \item[(i)]
$\mathrm{plim}_{t\rightarrow \infty} \Delta \bm{\beta}_{t}=\bm{0}$ if and only if the bundle sequence $(\mathbf{x}_t)_{t\geq 1}$ generates information along every direction of $\mathbb{R}^n$, that is, $\lambda^{\min}_t \to \infty$ as $t \to \infty$.

\item[(ii)] Moreover, under $\|\mathbf{x}_t\|_2=1$, the MSE satisfies $\mathbb{E}\big[\|\Delta\bm\beta_t\|_2^2\big]\geq \sigma^2 n^2/t$, with equality if each observation contains a single good and each good is consumed $t/n$ times.  \end{itemize}
\label{prop:LT}
\end{proposition}

The first part of Proposition~\ref{prop:LT} characterizes when long-run learning of true preferences succeeds: the bundle sequence must keep generating informational variation in every direction of the space of goods. This condition can fail in several ways.   A simple case is when some goods are eventually dropped from all bundles, so that their value is never fully learned.
A more subtle case is when some goods are always consumed in fixed proportions, so that the consumer learns the value of their combination but not of its components.

The second part of Proposition~\ref{prop:LT} concerns
the speed of learning. The total mean squared error reaches its lower bound when each good is consumed in isolation and equally often.
The co-occurrence matrix $\bm{Z}_t$ is then diagonal, and the consumer learns about each good without confounding. Bundles that correlate goods raise the mean squared error above this bound and slow learning.

\subsection{Robust Data Design}
\label{sec:spectral}

In the previous section we showed that, when the estimation error $\Delta\bm{\beta}_t$ is observed, bundles can be designed to target specific biases. In many applied contexts, however, true and estimated preferences are private information, so $\Delta\bm{\beta}_t$ is unknown and such interventions are infeasible. This section studies bundle designs that are robust to (that is, independent of) the consumer’s true preferences and current estimation errors.

Let us first notice that since the co-occurrence matrix $\bm{Z}_{t}$  is positive definite and symmetric, it has all positive real eigenvalues.
Thus, we can decompose it as $$\bm{Z}_{t}=\bm{V}_t\bm{ \Lambda}_t\bm{V}_t',$$ where $\bm{ \Lambda}_t$ is a diagonal matrix, whose diagonal entries $(\lambda_{i,t})_{i \in I}$ are the eigenvalues of $\bm{Z}_{t}$ ordered in descending order from greatest to smallest, and $\bm{V}_t:=(\mathbf{v}_{1,t},...,\mathbf{v}_{n,t})$ is an orthonormal  $(n \times n)$-matrix where the $i$-th column, $\mathbf{v}_{i,t}$, is the real eigenvector of $\bm{Z}_{t}$ associated to the eigenvalue $\lambda_{i,t}$.
We define $\lambda^{max}_t:=\lambda_{1,t}$ as the leading eigenvalue of the co-occurrence matrix $\bm{Z}_{t}$ and ${\mathbf{v}}^{N}_t:=\mathbf{v}_{1,t}$ its associated eigenvector, which corresponds to the largest principal component or the \textbf{eigenvector centralities} of the goods in the co-occurrences network.
Therefore, ${\mathbf{v}}^{N}_t$ identifies the dominant co-consumption pattern in the data observed up to time $t$.
Accordingly, bundles aligned with ${\mathbf{v}}^{N}_t$ place relatively greater weight on goods that have been most frequently experienced {or chosen} together.
Since $\bm{W}_{t}=\bm{Z}^{-1}_{t}$, the same spectral decomposition implies $\bm{W}_{t}=\bm{V}_t\bm{\Lambda}^{-1}_t\bm{V}'_t$. Let $\lambda^{\min}_t:=\lambda_{n,t}$, so that $1/\lambda^{\min}_t$ is the largest eigenvalue of $\bm{W}_{t}$, and denote by ${\mathbf{v}}^{C}_t:=\mathbf{v}_{n,t}$ the associated eigenvector. Then $\mathbf{v}^C_t$ summarizes the dominant component of the covariance structure across goods. The signs of its entries split goods into two groups: along this component, the estimates of goods in the same group move together, while those of goods in different groups move in opposite directions.\footnote{This is analogous to the sign-based split associated with the lowest eigenvalue of a network, as in \citet{bramoulle2014} and \citet{galeotti2020}.} For this reason, we refer to the entries of ${\mathbf{v}}^{C}_t$ as the \textbf{correlation centralities}.

The next proposition identifies the bundles that slow down or speed up learning the most, as measured by the MSE. Since the MSE depends only on past consumption, through $\bm{Z}_t$, these designs are \emph{robust}: they are optimal for any true preferences $\bm{\beta}$ and require no knowledge of the current estimation error.\footnote{They are optimal on average over estimation errors. Equivalently, they are optimal for a Bayesian designer with a flat prior over $\bm{\beta}$, for whom $\Delta\bm{\beta}_t\sim\mathcal{N}(\mathbf{0},\sigma^2\bm{W}_t)$.} \emph{Locally} means one period ahead, and \emph{in the long run} means over any number of future periods.

\begin{proposition}\label{prop:robust}
Restrict attention to feasible bundles with $\|\mathbf{x}_{t+1}\|_2=1$. Then, at each time $t$:
\begin{itemize}
\item[(i)] The bundle $\mathbf{x}_{t+1}\equiv\mathbf{v}^N_t$ is the most effective robust way to slow down learning, both locally and in the long run.
\item[(ii)] The bundle $\mathbf{x}_{t+1}\equiv\mathbf{v}^C_t$ is the most effective robust way to speed up learning locally.
\end{itemize}
\end{proposition}

\begin{figure}[h]
\centering
\subfloat[\textit{Popularity-biased} bundle, $\mathbf{v}^N$]{
\includegraphics[scale=0.35]{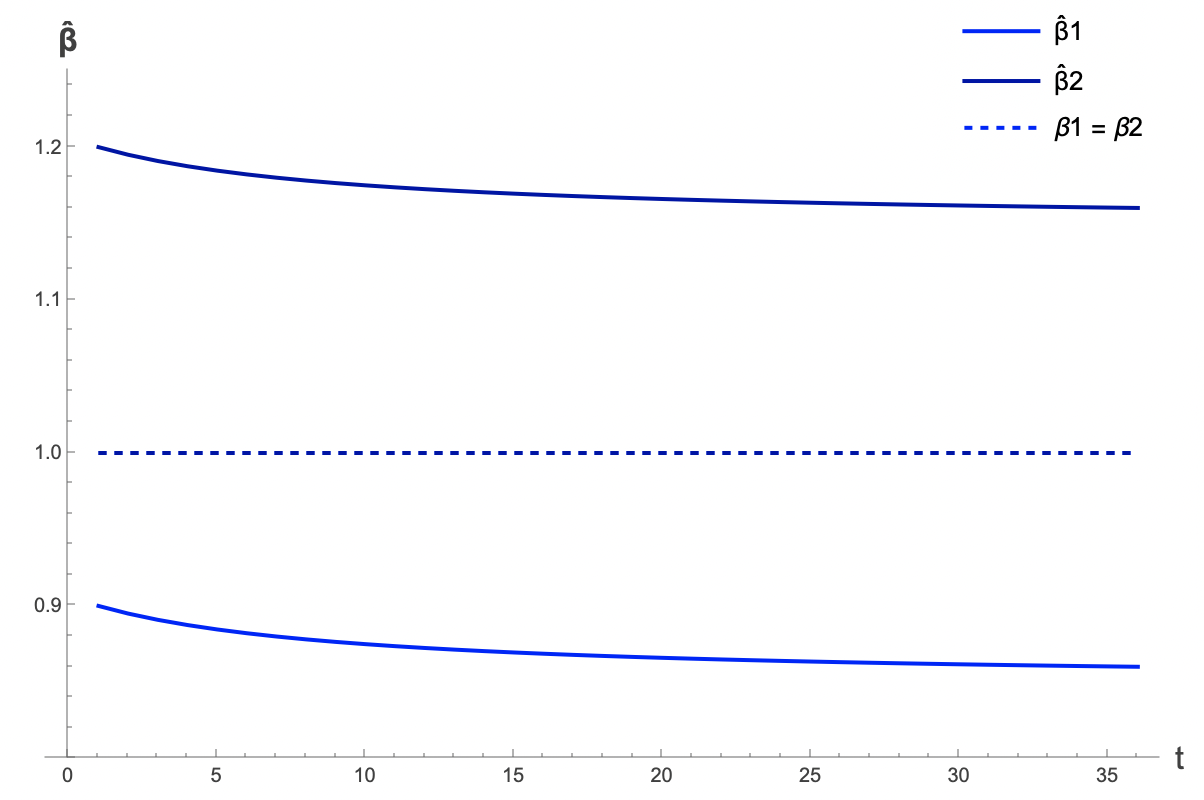}} \ \ \ \ \ \
\subfloat[\textit{Correlation-breaking} bundle, $\mathbf{v}^C$]{\includegraphics[scale=0.35]{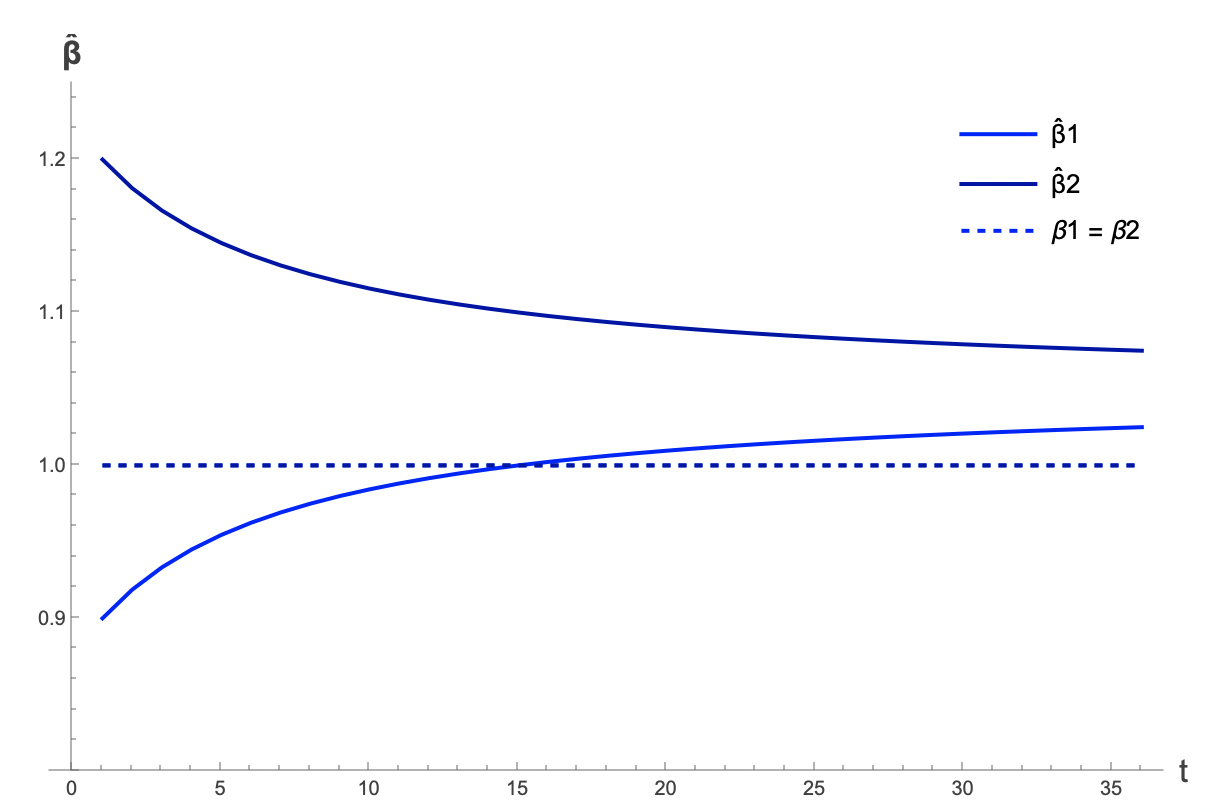}}
\\
\subfloat[Orthogonal bundle, $\perp \Delta \beta$]{
\includegraphics[scale=0.34]{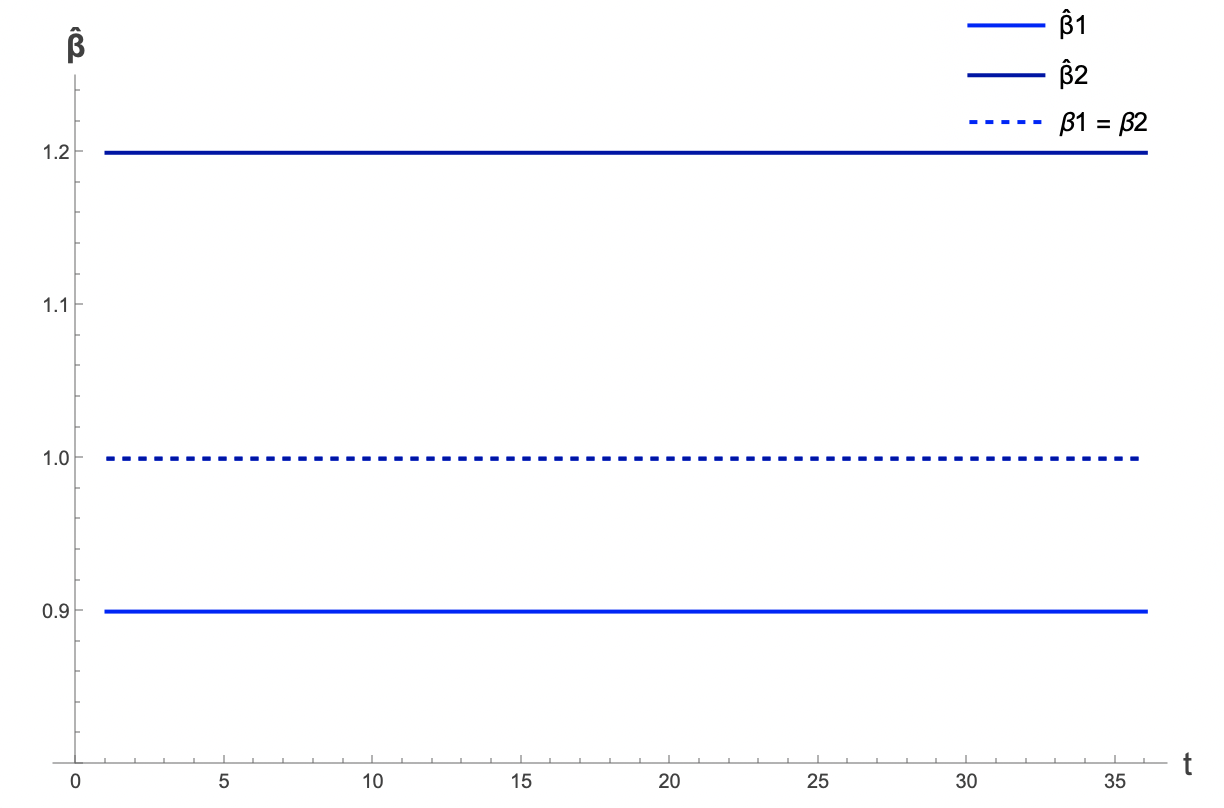}} \ \ \ \ \ \
\subfloat[Single-goods interventions ]{
\includegraphics[scale=0.34]{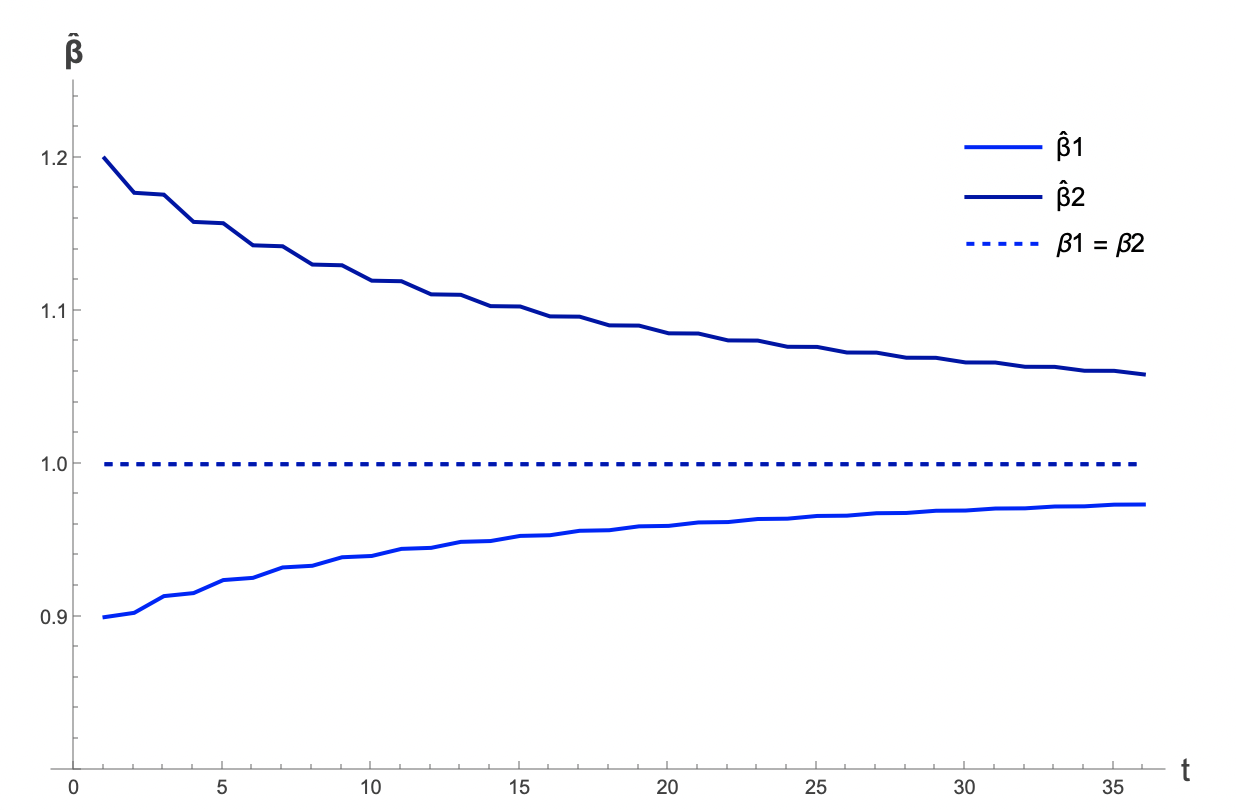}}
\caption{\footnotesize  Learning dynamics with two goods ($|I|=2$) under different bundle designs, starting from $\hat{\bm{\beta}}_0=(0.9,1.2)$, with $\bm{\beta}=(1,1)$ and all subsequent shocks set to zero.}
\label{fig:interventions}
\end{figure}

Adding $\mathbf{x}_{t+1}\equiv \mathbf{v}^N_t$ leaves the eigenvectors of $\bm{Z}_t$ unchanged and only raises the leading eigenvalue, so that $\lambda^{\max}_{t+1}=\lambda^{\max}_t+1$, and $\mathbf{v}^N_t$ remains the leading eigenvector once chosen.
Intuitively, $\mathbf{v}^N_t$ consists of the most recurrent co-consumption pattern in the consumer’s history, so the resulting observation is largely redundant: it reinforces information already embedded in $\bm{Z}_t$ rather than adding new variation. This captures a form of \emph{popularity bias}: since $\bm{Z}_t\mathbf{v}^N_t=\lambda^{\max}_t\mathbf{v}^N_t$, the weight of good $i$ satisfies $\lambda^{\max}_t v^N_{i,t}=z_{ii,t}v^N_{i,t}+\sum_{j\neq i}z_{ij,t}v^N_{j,t}$, so the bundle over-weighs goods that have been consumed often and together with other such goods, and over-exposing the consumer to them reduces the informativeness of new data.
This is illustrated in Figure~\ref{fig:interventions}(a), where the popularity-biased bundle, $\mathbf{v}^N$, generates only limited updating, close to the benchmark with orthogonal bundles in Figure~\ref{fig:interventions}(c), where estimates do not change in expectation.

Conversely, $\mathbf{v}^C_t$ targets the weakest direction of $\bm{Z}_t$ and acts as a \emph{correlation-breaking} bundle: it counteracts the dominant dependence structure in the existing data and improves identification across multiple goods in a single step.\footnote{In the terminology of optimal experimental design \citep[Ch.~9]{Pukelsheim2006}, $\mathbf{v}^C_t$ is an optimal one-step design under the three standard criteria. Adding $\mathbf{x}_{t+1}$ reduces $\operatorname{tr}\bm{W}_t$, which is proportional to the MSE, by $\mathbf{x}_{t+1}'\bm{W}_t^2\mathbf{x}_{t+1}/(1+\mathbf{x}_{t+1}'\bm{W}_t\mathbf{x}_{t+1})$ (A-criterion) and increases $\log\det\bm{Z}_t$ by $\log(1+\mathbf{x}_{t+1}'\bm{W}_t\mathbf{x}_{t+1})$ (D-criterion). Both are largest at $\mathbf{v}^C_t$, which also raises $\lambda^{\min}_t$ by the largest feasible amount (E-criterion). When the extreme eigenvalues are simple, $\mathbf{v}^N_t$ is the unique worst design up to sign under the A- and D-criteria, while under the E-criterion every bundle orthogonal to $\mathbf{v}^C_t$ leaves $\lambda^{\min}_t$ unchanged.} As above, adding $\mathbf{x}_{t+1}\equiv\mathbf{v}^C_t$ leaves the eigenvectors of $\bm{Z}_t$ unchanged and raises only its smallest eigenvalue by one.
As a result, that eigen-direction need not remain the least-explored one at $t+1$: if the second-smallest eigenvalue is below $\lambda^{\min}_t+1$, it becomes the new minimum, and the most effective correlation-breaking bundle changes.

Finally, the single-good exposures of Proposition~\ref{prop:LT} are also robust, since they do not depend on the current estimation error $\Delta\bm{\beta}_t$. The difference is that $\mathbf{v}^C_t$ targets the direction that past consumption has explored the least, whereas single goods, consumed in turn, cover all directions over time. Figure~\ref{fig:interventions} illustrates this. When $\mathbf{v}^C$ is held fixed, beliefs move toward the truth but stop before reaching it, because a fixed bundle is informative along one direction only (Figure~\ref{fig:interventions}(b)). When single goods alternate, beliefs converge to the true preferences (Figure~\ref{fig:interventions}(d)).

\begin{example}[Line, cont.]\label{ex:line_ext}
Consider the line co-occurrence network from Example~\ref{ex:line}. The extreme eigenvalues and the associated eigenvector and correlation centralities are
\[
\lambda^{\max}_t = 3 + \sqrt{2}, \qquad \lambda^{\min}_t = 1, \qquad
\mathbf{v}^N_t
\propto \begin{bmatrix}
    1 \\
    1 + \sqrt{2} \\
    1 + \sqrt{2} \\
    1
\end{bmatrix}, \qquad
\mathbf{v}^C_t \propto
\begin{bmatrix}
    -1 \\
    1 \\
    -1 \\
    1
\end{bmatrix}.
\]
The popularity-biased bundle $\mathbf{v}^N_t$ places more weight on the two central goods, which are the most frequently co-consumed in the line. The correlation-breaking bundle $\mathbf{v}^C_t$ instead alternates signs and partitions goods into two sides. This sign pattern captures the dominant correlation structure encoded in $\bm{W}_t$: goods on the same side exhibit correlated externalities, whereas goods on opposite sides exhibit anti-correlated externalities.
\end{example}

The negative entries of $\mathbf{v}^C$ have a natural interpretation in many applied settings. When bundles describe attributes, they represent variations relative to a reference design, trading one attribute against another, as in a smartphone that gains screen size at the expense of battery capacity, or a song that leans toward jazz and away from pop. In policy design, they correspond to scaling back specific provisions, as in a fiscal package that increases healthcare spending while reducing defense outlays. In recommendation systems and other settings where offers cannot have negative entries, the most informative design must instead be sought within the feasible set, as discussed in Section~\ref{sec:conclusion}.

\section{Data Design by a Monopolist}\label{sec:monopolist}

Section~\ref{sec:model} shows what a designer can achieve, but not what he chooses, which depends on what he gains from consumers' beliefs. This section closes the gap for a monopolist who sells a product to consumers who learn their preferences from it, so that what they learn determines what he earns. To isolate how learning shapes demand, we focus on a single new experience, a trial of the product, followed by the purchase decision.

\paragraph{The monopolist's problem}
The monopolist sells a single product, a bundle $\mathbf{x}$ of the $n$ goods or attributes. It can be thought of as a device that combines features, a series that mixes
genres, or a blend, such as a dietary supplement, whose components are
experienced only jointly.\footnote{The components of $\mathbf{x}$ can be thought of as attributes measured from a neutral level, such as how far a catalogue tilts toward or away from a genre, so negative entries are meaningful. Equivalently, $\mathbf{x}$ can be thought of as a variation relative to a reference product whose value consumers already know well, with that value included in $\alpha$ and costs measured relative to it.}
Consumers try it before buying, as in the free trial that precedes a subscription, and the trial yields a single overall experience of the bundle, from which they learn about all of its components at once. In choosing what to sell, the monopolist therefore chooses what they will learn.\footnote{We take the trial as given: the monopolist cannot avoid it, as when consumers can return the product for a full refund. The utility experienced during the trial is the signal from which consumers learn. The purchase can be thought of as a long-term subscription at a fixed price, so we do not count the trial's utility in consumer surplus, nor the cost of the trial or of returns in profit. Since consumers decide only once, what they learn after the purchase does not affect demand. Section~\ref{sec:conclusion} discusses what changes if they can cancel or if the price can be revised.}

For tractability, we assume that all consumers $j\in[0,1]$ have had the same past experiences, that is, the same bundles and the same utilities, so they share the exposure history $\bm{Z}_0$ and the estimate $\hat{\bm{\beta}}_0$.\footnote{If estimates differed around a common one, $\hat{\bm{\beta}}^j_0\overset{\text{i.i.d.}}{\sim}\mathcal N\big(\hat{\bm{\beta}}_0,c\,\bm{W}_0\big)$, then $s(\mathbf{x})^2$ below would include the additional term $c\,\mathbf{x}'\bm{W}_0\mathbf{x}$. Dispersion would still depend on the product only through $\mathbf{x}'\bm{W}_0\mathbf{x}$ and increase in it, which is all our results use. With different exposure histories, valuations after the trial would be a mixture of normals, and the closed form below would be lost.} Their true tastes nevertheless differ and are distributed as $\bm{\beta}^j\overset{\text{i.i.d.}}{\sim}\mathcal N\big(\hat{\bm{\beta}}_0,\sigma^2\bm{W}_0\big)$.\footnote{This is the posterior of a Bayesian with a flat prior after these experiences (see footnote~\ref{fn:bayes}). Equivalently, $\mathcal N\big(\hat{\bm{\beta}}_0,\sigma^2\bm{W}_0\big)$ can be taken directly as the common prior with which consumers enter the trial. The least-squares estimate is therefore each consumer's best forecast of her own utility, and her purchase decision maximizes expected utility. With a single consumer, the share of buyers below becomes her probability of purchase.}

The monopolist faces marginal costs $\bm{\gamma}=(\gamma_i)_{i\in I}$, so a product $\mathbf{x}$, normalized to $\|\mathbf{x}\|_2=1$, costs $\mathbf{x}'\bm{\gamma}$ per unit. He observes the history of consumption $\bm{Z}_0$ but neither consumers' tastes nor their estimate. About their estimate, he holds the prior $\hat{\bm{\beta}}_0\sim\mathcal{N}\big(\bm{\beta}_m,\sigma_m^2\bm{I}\big)$, with $\sigma_m^2\geq0$. Since tastes are centered on the estimate, $\bm{\beta}_m$ is also the average taste he expects.
For instance, a platform or retailer knows what consumers bought but not how they experienced it. Throughout, we assume that the largest and smallest eigenvalues of $\bm{Z}_0$ are simple, $\lambda_1>\lambda_2$ and $\lambda_{n-1}>\lambda_n$, so that, up to sign, there is a unique least informative and a unique most informative product.
The monopolist chooses the product $\mathbf{x}$ and its price $p$. Each consumer then tries the product free of charge, updates her estimate to $\hat{\bm{\beta}}^j_1$ as in Proposition~\ref{prop:1}, and buys if and only if her updated valuation exceeds the price, $\alpha+\mathbf{x}'\hat{\bm{\beta}}^j_1\ge p$. From the monopolist's perspective, this valuation can be decomposed as
$$
\alpha+\mathbf{x}'\hat{\bm{\beta}}_1^j
=
\underbrace{\alpha+\mathbf{x}'\bm{\beta}_m}_{\text{expected mean valuation}}
+
\underbrace{\mathbf{x}'(\hat{\bm{\beta}}_0-\bm{\beta}_m)}_{\text{common uncertainty}}
+
\underbrace{\frac{\mathbf{x}'\bm{W}_0\mathbf{x}}{1+\mathbf{x}'\bm{W}_0\mathbf{x}}\,\Delta u_1^j}_{\text{trial-induced dispersion}}.
$$
Common uncertainty concerns consumers' average valuation and is the same for every product. Dispersion is instead generated by learning and increases with the product's informativeness, $\mathbf{x}'\bm{W}_0\mathbf{x}$: the less consumers already know about the product, the more the trial spreads their valuations apart. Product design thus controls how much valuations differ across consumers, not how uncertain the monopolist is about their mean, and learning matters to him only through this dispersion.
 The share of consumers he expects to buy is $$\mathbb{E}\!\left[\int_0^1\mathbbm{1}\big\{\alpha+\mathbf{x}'\hat{\bm{\beta}}^j_1\ge p\big\}\,dj\right]=\Phi\!\left(\frac{\alpha+\mathbf{x}'\bm{\beta}_m-p}{s(\mathbf{x})}\right),$$ where
$
s(\mathbf{x})^2=\sigma_m^2+\sigma^2\,\frac{(\mathbf{x}'\bm{W}_0\mathbf{x})^2}{1+\mathbf{x}'\bm{W}_0\mathbf{x}}
$
adds up the variances of the last two terms.\footnote{Since $\|\mathbf{x}\|_2=1$, common uncertainty is distributed $\mathcal N(0,\sigma_m^2)$. The surprise $\Delta u^j_1=\mathbf{x}'(\bm{\beta}^j-\hat{\bm{\beta}}_0)+\varepsilon^j_1$ is distributed $\mathcal N\big(0,\sigma^2(1+\mathbf{x}'\bm{W}_0\mathbf{x})\big)$, independently across consumers. By the law of large numbers, the share of buyers given $\hat{\bm{\beta}}_0$ is the probability that a consumer's valuation exceeds $p$, and the monopolist averages it over his prior on $\hat{\bm{\beta}}_0$.} He therefore solves
\begin{equation}\label{eq:mono_problem}
\max_{\|\mathbf{x}\|_2=1,\;p}\;\Pi(\mathbf{x},p)=\big(p-\mathbf{x}'\bm{\gamma}\big)\,\Phi\!\left(\frac{\alpha+\mathbf{x}'\bm{\beta}_m-p}{s(\mathbf{x})}\right).
\end{equation}

\paragraph{Pricing} Fix a product $\mathbf{x}$. Let $m(\mathbf{x}):=\alpha+\mathbf{x}'(\bm{\beta}_m-\bm{\gamma})$ denote its \emph{expected margin}, the average valuation minus the unit cost, which captures the attractiveness of the product independently of its price and of the dispersion of valuations. Let $z(\mathbf{x},p):=\big(\alpha+\mathbf{x}'\bm{\beta}_m-p\big)/s(\mathbf{x})$ denote the distance of the price below the average valuation, in units of dispersion, so that the expected share of buyers is $\Phi(z)$. The optimal price is unique and equals\footnote{The first-order condition, $\Phi(z^*)=\big(p^*-\mathbf{x}'\bm{\gamma}\big)\phi(z^*)/s(\mathbf{x})$, gives the markup. Since $p^*-\mathbf{x}'\bm{\gamma}=m(\mathbf{x})-s(\mathbf{x})\,z^*$, it can be written as $z^*+\Phi(z^*)/\phi(z^*)=m(\mathbf{x})/s(\mathbf{x})$. The left-hand side is strictly increasing in $z^*$, because $\Phi/\phi$ is increasing, so the solution, and hence the optimal price, is unique.}
\[
p^*(\mathbf{x})=
\underbrace{\mathbf{x}'\bm{\gamma}}_{\text{cost}}
+
\underbrace{s(\mathbf{x})\,\frac{\Phi(z^*(\mathbf{x}))}{\phi(z^*(\mathbf{x}))}}_{\text{markup}},
\]
where $z^*(\mathbf{x}):=z(\mathbf{x},p^*(\mathbf{x}))$, the \emph{optimal pricing index}, is the unique solution of
\[
z^*(\mathbf{x})+\frac{\Phi(z^*(\mathbf{x}))}{\phi(z^*(\mathbf{x}))}=\frac{m(\mathbf{x})}{s(\mathbf{x})}.
\]

\paragraph{Mass market and niche market.} At the optimal price, profit depends on the product only through its margin $m(\mathbf{x})$ and its dispersion $s(\mathbf{x})$:
\begin{equation}\label{eq:mono_envelope}
\Pi^*\big(m(\mathbf{x}),s(\mathbf{x})\big)=s(\mathbf{x})\,\frac{\Phi\big(z^*(\mathbf{x})\big)^2}{\phi\big(z^*(\mathbf{x})\big)},
\qquad
\frac{\partial\Pi^*}{\partial m}=\Phi\big(z^*(\mathbf{x})\big)>0,
\qquad
\frac{\partial\Pi^*}{\partial s}=-\,z^*(\mathbf{x})\,\Phi\big(z^*(\mathbf{x})\big).\footnotemark
\end{equation}
\footnotetext{For any price $p$, let $z=(\alpha+\mathbf{x}'\bm{\beta}_m-p)/s(\mathbf{x})$, so that $p-\mathbf{x}'\bm{\gamma}=m(\mathbf{x})-s(\mathbf{x})\,z$. Optimal profit is then $\Pi^*(m,s)=\max_z\,(m-s\,z)\,\Phi(z)$, which equals the markup times the share of buyers, $s\,\Phi(z^*)/\phi(z^*)\cdot\Phi(z^*)$; the derivatives follow from the envelope theorem.}
A higher margin always raises profit. The effect of dispersion depends on the sign of $z^*(\mathbf{x})$, which determines the monopolist's position in the market, as in \citet{johnson2006}:\footnote{In \citet{johnson2006}, profit is U-shaped in dispersion, and the firm adopts either a mass-market or a niche posture. In a model of consumer search, \citet{barisaac2012} show that high-quality firms choose broad designs and low-quality firms niche ones. Here, dispersion is not chosen directly but generated by consumers' learning, within the bounds set by the history of consumption.}
\begin{itemize}
\item \emph{Mass market} ($z^*(\mathbf{x})>0$). The price lies below the average valuation, and the monopolist expects most consumers to buy. Dispersion lowers profit: consumers whose valuation falls below the price are lost, while those whose valuation rises were buying anyway.
\item \emph{Niche market} ($z^*(\mathbf{x})<0$). The price lies above the average valuation, and only the consumers who value the product most buy. Dispersion raises profit: consumers whose valuation rises above the price become buyers, while those whose valuation falls were not buying anyway.
\end{itemize}
The monopolist serves a mass market when the margin is large relative to the dispersion, $m(\mathbf{x})>\sqrt{\pi/2}\,s(\mathbf{x})$, and a niche market when it is small, $m(\mathbf{x})<\sqrt{\pi/2}\,s(\mathbf{x})$. A key determinant is $\alpha$, the value of the category itself, for instance of having a streaming service at all, which every consumer enjoys independently of the composition of the product. A higher $\alpha$ raises the margin of every product without affecting its dispersion. We denote by $\bar\alpha$ the threshold at which the monopolist switches from a niche to a mass market.\footnote{Its value depends on expected margins. Propositions~\ref{prop:mono_neutral} and~\ref{prop:mono_general} show that it exists and is unique.}

\paragraph{Neutral margins.} We first isolate the learning motive. Suppose the monopolist expects each good to be valued, on average, at its cost, $\bm{\beta}_m=\bm{\gamma}$, so that all products share the same margin, $m(\mathbf{x})=\alpha$, and differ in profitability only through what consumers learn from their trial. Dispersion $s(\mathbf{x})$ is strictly increasing in informativeness, $\mathbf{x}'\bm{W}_0\mathbf{x}$, which is minimized by $\mathbf{v}^N$ and maximized by $\mathbf{v}^C$, the two designs of Proposition~\ref{prop:robust}. Which of the two is more profitable depends on the attractiveness of the category, $\alpha$.

\begin{proposition}\label{prop:mono_neutral}
Let $\bm{\beta}_m=\bm{\gamma}$. There exists a unique $\bar\alpha>0$ such that
\begin{itemize}
\item if $\alpha>\bar\alpha$, the monopolist serves a mass market and offers popularity-biased exposure, $\mathbf{x}^*=\mathbf{v}^N$;
\item if $\alpha<\bar\alpha$, the monopolist serves a niche market and offers correlation-breaking exposure, $\mathbf{x}^*=\mathbf{v}^C$.\footnote{With equal margins, $\mathbf{x}$ and $-\mathbf{x}$ yield the same margin and dispersion, so the optimal product is determined up to its sign. By~\eqref{eq:mono_envelope}, profit is U-shaped in dispersion for $\alpha>0$ and strictly increasing for $\alpha\leq 0$, so the optimum is always at one of the two extremes. The threshold $\bar\alpha$ is the category value at which they yield equal profit.}
\end{itemize}
\end{proposition}

Proposition~\ref{prop:mono_neutral} provides a microfoundation for popularity bias: it arises from profit maximization alone, without any knowledge of consumers' errors. A monopolist serving a mass market benefits from keeping valuations concentrated around a mean above the price, so he offers what consumers already know. A monopolist serving a niche market needs some consumers to become enthusiastic enough to pay a high price, so he offers what they know least. For intermediate values of $\alpha$, i.e., $\sqrt{\pi/2}\,s(\mathbf{v}^N)<\alpha<\sqrt{\pi/2}\,s(\mathbf{v}^C)$, the monopolist can serve either a mass market or a niche market by varying product composition. Market positioning is therefore endogenous to product design. The threshold $\bar\alpha$ lies within this interval: as $\alpha$ crosses it, the optimal design switches discontinuously, and the expected market share jumps from below to above one half.

This suggests why general entertainment platforms may have an incentive to steer subscribers toward what is already popular, while specialized platforms may want them to discover what they did not know they liked. The two strategies also differ in their persistence. Popularity bias is self-reinforcing, as discussed in Section~\ref{sec:spectral}, whereas discovery erodes the very uncertainty a niche monopolist relies on.

By Proposition~\ref{prop:robust}, these products also minimize and maximize, respectively, the reduction in the MSE of estimated preferences. Thus, although the monopolist cares only about the demand for his own product, he also controls the pace of preference discovery across goods.

\paragraph{General margins.} When goods differ in expected margin, the monopolist faces two competing benchmarks. The product with the highest expected margin,
\[
\mathbf{x}^M:=\frac{\bm{\beta}_m-\bm{\gamma}}{\|\bm{\beta}_m-\bm{\gamma}\|_2},
\]
ignores learning, while the spectral products $\mathbf{v}^N$ and $\mathbf{v}^C$ minimize and maximize dispersion but ignore margins. By~\eqref{eq:mono_envelope}, the monopolist is pulled between $\mathbf{x}^M$ and $\mathbf{v}^N$ in a mass market, and between $\mathbf{x}^M$ and $\mathbf{v}^C$ in a niche market. Since eigenvectors are defined up to sign, we measure the distance between a product $\mathbf{x}$ and the direction of a unit vector $\mathbf{v}$ by $\operatorname{dist}(\mathbf{x},\mathbf{v}):=\min\{\|\mathbf{x}-\mathbf{v}\|_2,\|\mathbf{x}+\mathbf{v}\|_2\}$. We assume that $\bm{\beta}_m-\bm{\gamma}\neq\mathbf{0}$ is not an eigenvector of $\bm{Z}_0$, which holds generically.

\begin{proposition}\label{prop:mono_general}
Let $\mathbf{x}^*$ be an optimal product.
\begin{itemize}
\item[(i)] As $\alpha$ increases, the monopolist serves a strictly larger expected share of consumers with a strictly more familiar product: $s(\mathbf{x}^*)$ strictly decreases.
\item[(ii)] There exists a unique $\bar\alpha$ such that the monopolist serves a mass market if $\alpha>\bar\alpha$, with $s(\mathbf{v}^N)<s(\mathbf{x}^*)<s(\mathbf{x}^M)$, and a niche market if $\alpha<\bar\alpha$, with $s(\mathbf{x}^M)<s(\mathbf{x}^*)<s(\mathbf{v}^C)$. In both cases he gives up margin: $m(\mathbf{x}^*)<m(\mathbf{x}^M)$.
\item[(iii)] There exist $K^N>0$, decreasing in $\alpha$, and $K^C>0$, increasing in $\alpha$, such that
\[
\operatorname{dist}(\mathbf{x}^*,\mathbf{v}^N)\leq \frac{K^N\,\|\bm{\beta}_m-\bm{\gamma}\|_2}{1/\lambda_2-1/\lambda_1}\ \text{ if }\alpha>\bar\alpha,
\qquad
\operatorname{dist}(\mathbf{x}^*,\mathbf{v}^C)\leq \frac{K^C\,\|\bm{\beta}_m-\bm{\gamma}\|_2}{1/\lambda_n-1/\lambda_{n-1}}\ \text{ if }\alpha<\bar\alpha.
\]
\end{itemize}
\end{proposition}

Whether he serves a mass or a niche market, the monopolist gives up some margin to shape what consumers learn. By~\eqref{eq:mono_envelope}, the slope of an iso-profit curve in the $(s,m)$-space is $dm/ds=z^*$: its sign determines whether he sacrifices margin to reduce or to increase dispersion, and its absolute value how much. The bounds show how far he moves. The optimal product is close to $\mathbf{v}^N$ or $\mathbf{v}^C$ when margins differ little, when the value of the category is extreme, and when the spectral gap in the denominator is large, that is, when consumers know the dominant pattern of past consumption much better than any other direction, or the least explored direction much less than any other. Popularity bias is therefore not a knife-edge outcome of neutral margins: a mass-market monopolist makes his product more familiar even at the cost of margin. As in targeting interventions in networks \citep{galeotti2020}, extreme principal components thus shape the optimal design.

\begin{corollary}\label{cor:discovery}
Overall preference discovery, measured by the reduction in the MSE of estimated preferences, strictly decreases with $\alpha$. It is lower than under $\mathbf{x}^M$ if $\alpha>\bar\alpha$, and higher if $\alpha<\bar\alpha$.
\end{corollary}

Market size and preference discovery thus move in opposite directions: as the category becomes more attractive, the monopolist serves more consumers, who learn less both about his product and about their underlying preferences. The second effect is not immediate, since products generating identical demand can differ in how much consumers learn about their preferences.\footnote{The dispersion of valuations depends on $\mathbf{x}'\bm{W}_0\mathbf{x}$, whereas the reduction in the MSE also depends on $\mathbf{x}'\bm{W}_0^2\mathbf{x}$. When $\bm{W}_0$ has at least three distinct eigenvalues, the former need not determine the latter.} At the optimum, however, the two move together because, as the market expands, the monopolist shifts exposure toward directions that consumers already know well.

\paragraph{Information advantage.} So far, consumers' beliefs have been correct on average. In practice, consumers often share biases, overrating goods that benefit from hype or fashion and underrating those with a stale reputation. A platform observing many users may detect such biases, for instance by comparing purchases, which reveal estimated preferences, with ratings or retention, which reveal realized utility. We therefore suppose that, conditional on their common estimate, consumers' tastes are distributed as $\bm{\beta}^j\sim\mathcal N\big(\hat{\bm{\beta}}_0-\Delta\bm{\beta},\sigma^2\bm{W}_0\big)$, where the shared bias $\Delta\bm{\beta}$, positive on the goods consumers overvalue, is known to the monopolist. He thus expects consumers' estimates to be $\bm{\beta}_m$ but their average tastes to be $\bm{\beta}_m-\Delta\bm{\beta}$, so here margins can be neutral either at estimates, $\bm{\beta}_m=\bm{\gamma}$, or at average tastes, $\bm{\beta}_m-\Delta\bm{\beta}=\bm{\gamma}$. Consumers update as in Proposition~\ref{prop:1} and do not infer their biases from the monopolist's offer.\footnote{If the monopolist did not know the bias and held the independent prior $\Delta\bm{\beta}\sim\mathcal N(\mathbf{0},\tau^2\bm{I})$, the bias would only add $\tau^2\big(\mathbf{x}'\bm{W}_0\mathbf{x}/(1+\mathbf{x}'\bm{W}_0\mathbf{x})\big)^2$ to $s(\mathbf{x})^2$. This term is increasing in $\mathbf{x}'\bm{W}_0\mathbf{x}$, so the arguments behind Propositions~\ref{prop:mono_neutral} and~\ref{prop:mono_general} apply with the adjusted dispersion, threshold and constants.}

The trial now also moves the average valuation: consumers are disappointed, on average, by what they overvalue and pleasantly surprised by what they undervalue. It corrects a share $\mathbf{x}'\bm{W}_0\mathbf{x}/(1+\mathbf{x}'\bm{W}_0\mathbf{x})$ of the bias the product carries, $\mathbf{x}'\Delta\bm{\beta}$, so familiar products leave biases largely in place, while unfamiliar ones expose them. The margin at the time of purchase becomes
\begin{equation}\label{eq:mono_margin_error}
m(\mathbf{x})=\alpha+\underbrace{\mathbf{x}'(\bm{\beta}_m-\bm{\gamma})}_{\text{margin advantage}}-\underbrace{\frac{\mathbf{x}'\bm{W}_0\mathbf{x}}{1+\mathbf{x}'\bm{W}_0\mathbf{x}}\;\mathbf{x}'\Delta\bm{\beta}}_{\text{bias correction}},
\end{equation}
while the dispersion $s(\mathbf{x})$ is unchanged.\footnote{Consumer $j$'s surprise now has mean $-\mathbf{x}'\Delta\bm{\beta}$ and the same variance as before, so by Proposition~\ref{prop:1} her valuation after the trial has mean $\alpha+\mathbf{x}'\hat{\bm{\beta}}_0-\mathbf{x}'\Delta\bm{\beta}\;\mathbf{x}'\bm{W}_0\mathbf{x}/(1+\mathbf{x}'\bm{W}_0\mathbf{x})$ and the same variance as before.}

\begin{proposition}\label{prop:mono_info}
Suppose the monopolist knows consumers' bias $\Delta\bm{\beta}$.
\begin{itemize}
\item[(i)] Holding a product's margin advantage and bias fixed, a marginal increase in its informativeness raises the profit of a mass-market monopolist only if consumers undervalue the product, and lowers the profit of a niche-market monopolist only if they overvalue it.
\item[(ii)] If margins are neutral at average tastes, the monopolist never sells a product that consumers, on average, undervalue. If they are neutral at estimates, he never sells one that consumers, on average, overvalue.
\end{itemize}
\end{proposition}
Part~(i) shows that an information advantage can reverse the incentive tied to market position. When consumers are biased, learning also moves their average valuation, which can raise the profit of a mass-market monopolist when they undervalue the product, and reduce that of a niche monopolist when they overvalue it.

Part~(ii) shows that, when goods are equally profitable at average tastes, the monopolist favors those that consumers overvalue. Conversely, when goods only appear equally profitable, he favors those that consumers undervalue. With a known bias, the incentive to restrict or foster preference discovery thus depends not only on the market the firm serves, but also on whether it profits from what consumers get wrong or from what they have yet to discover.

\subsection{Welfare and policy}\label{subsec:mono_welfare}

We now ask how the monopolist's control over what consumers learn affects their welfare. In the baseline, consumers' estimates are correct on average, so the valuation a buyer holds after the trial equals, on average, the utility she obtains, and her surplus measures her welfare from this product. At the optimal price of product $\mathbf{x}$, the monopolist earns the markup $m(\mathbf{x})-s(\mathbf{x})z^*(\mathbf{x})$ on a share $\Phi(z^*(\mathbf{x}))$ of consumers, and each buyer gains the amount by which her valuation exceeds the price. Expected consumer surplus and total surplus, the sum of consumer surplus and profit, are therefore\footnote{From the monopolist's perspective, valuations after the trial are normally distributed with mean $m(\mathbf{x})+\mathbf{x}'\bm{\gamma}$ and standard deviation $s(\mathbf{x})$, and the optimal price lies $z^*(\mathbf{x})$ standard deviations below this mean. Integrating the excess of valuations over the price across buyers gives $CS(\mathbf{x})$. In total surplus, the price, paid by buyers and received by the monopolist, cancels.}
\[
CS(\mathbf{x})=s(\mathbf{x})\big[z^*(\mathbf{x})\Phi(z^*(\mathbf{x}))+\phi(z^*(\mathbf{x}))\big],\qquad
TS(\mathbf{x})=m(\mathbf{x})\,\Phi(z^*(\mathbf{x}))+s(\mathbf{x})\,\phi(z^*(\mathbf{x})).
\]
Learning raises consumer surplus. By spreading valuations apart, it widens the gap between the price and the valuations of the consumers who like the product most, and a single price cannot capture this gap. It remains with consumers as an \emph{information rent}, even after the monopolist adjusts his price. This rent creates a conflict: consumers value dispersion in every market, the monopolist only in a niche market. Moreover, of two products that earn the same profit, consumers prefer the more informative one.

\begin{proposition}\label{prop:mono_welfare}
The monopolist's control of learning benefits consumers when he seeks learning and harms them when he avoids it.
\begin{enumerate}
\item[(i)] \emph{Niche markets}, $\alpha<\bar\alpha$. With neutral margins, his product $\mathbf{v}^C$ maximizes consumer surplus. With general margins, consumers gain relative to the product with the highest expected margin: $CS(\mathbf{x}^*)>CS(\mathbf{x}^M)$.
\item[(ii)] \emph{Mass markets}, $\alpha>\bar\alpha$. With neutral margins, his product $\mathbf{v}^N$ minimizes consumer surplus. With general margins, consumers lose relative to the product with the highest expected margin: $CS(\mathbf{x}^*)<CS(\mathbf{x}^M)$.
\item[(iii)] \emph{Total surplus.} With neutral margins, there exists a unique threshold $\alpha^{TS}>\bar\alpha$ such that total surplus is maximized by $\mathbf{v}^C$ if $\alpha<\alpha^{TS}$ and by $\mathbf{v}^N$ if $\alpha>\alpha^{TS}$. With general margins, $TS(\mathbf{x}^*)>TS(\mathbf{x}^M)$ if $\alpha<\bar\alpha$.
\item[(iv)]
\emph{Preference discovery under monopoly pricing.}
With general margins as in Proposition~\ref{prop:mono_general},
fix any $\alpha$. Let $\mathbf{x}^*$, $\mathbf{x}^{TS}$ and
$\mathbf{x}^{CS}$ maximize profit, total surplus and consumer surplus,
respectively, each evaluated at the monopoly price for the chosen product.
For any such maximizers,
\[
 s(\mathbf{x}^*)<s(\mathbf{x}^{TS})<s(\mathbf{x}^{CS}),
 \qquad
 L(\mathbf{x}^*)<L(\mathbf{x}^{TS})<L(\mathbf{x}^{CS}),
\]
where $L(\mathbf{x})$ is the reduction in the MSE of estimated preferences.
\end{enumerate}
\end{proposition}

The benchmark $\mathbf{x}^M$ is the product the monopolist would offer if consumers did not learn from the trial. In a niche market, he gives up margin to sell discovery, and consumers gain from it, since learning leaves them a larger information rent. In a mass market, he gives up margin to sell familiarity, and consumers pay for it. Popularity bias is thus harmful to consumers exactly where it is chosen.

Whether it also lowers total surplus depends on the value of the category, $\alpha$. With neutral margins, the monopolist switches to popularity-biased exposure before it becomes socially efficient under monopoly pricing. For $\bar\alpha<\alpha<\alpha^{TS}$, he sacrifices total surplus to keep consumers alike and therefore easy to price. For $\alpha>\alpha^{TS}$, his gain from restricting learning more than offsets the loss of consumer surplus. Even then, the case for popularity bias may be weaker than it appears: the trial also teaches consumers about goods they may buy elsewhere, and our measure does not count this benefit of discovery.

With general margins, even a niche monopolist who promotes discovery
relative to $\mathbf{x}^M$ induces less learning than would be efficient
under monopoly pricing. As part~(iv) shows, in both markets consumers
learn more under $\mathbf{x}^{TS}$ than under $\mathbf{x}^*$ and more
still under $\mathbf{x}^{CS}$.

An information advantage may generate an additional source of consumer harm. When consumers overvalue a product $\mathbf{x}$, their valuations after the trial still exceed their expected true utility by $\mathbf{x}'\Delta\bm{\beta}/(1+\mathbf{x}'\bm{W}_0\mathbf{x})$. The bias harms them through the price, since some buy a product worth less than what they pay, and through the product, since the monopolist may have an incentive to limit the learning that would correct their mistake. Conversely, when he uses his information to promote discovery, the trial can reveal value that consumers had undervalued.

\paragraph{Policy implications.} These results have three implications for policy. First, scrutiny of exposure design should extend to niche platforms. With general margins, switching from $\mathbf{x}^*$ to $\mathbf{x}^{TS}$ in either market would promote discovery and raise both consumer and total surplus, even after the platform adjusts its price. Second, the case for intervention differs across mass markets. With neutral margins, replacing popularity-biased exposure with correlation-breaking exposure always benefits consumers, but it increases total surplus only near the boundary with niche markets. In larger mass markets, it creates a trade-off between consumer protection and efficiency. Third, information about consumers' biases may give platforms incentives to preserve misperceptions, so access to and transparency of such data deserve attention alongside rules on exposure.

\section{Final Discussion}\label{sec:conclusion}

{This paper studies how the design of consumption experiences shapes what consumers learn about their own preferences. When consumers learn from bundles, the history of co-consumption determines how a surprise about one good spills over to the others, so more experience need not lead to better learning, and the composition of past and current consumption determines whether estimation errors are corrected, sustained, or amplified. A designer who knows these errors can halt preference updating in expectation or amplify misperceptions. A designer who does not can still control the pace of learning through the geometry of past consumption, slowing it with exposure along the dominant co-consumption pattern and speeding it with exposure along the least explored direction.}

{Applied to a monopolist who sells a product that consumers try before buying, these designs become optimal choices. Because learning spreads valuations apart, a monopolist serving a mass market offers what consumers already know, while one serving a niche market offers what they know least.  Popularity bias thus arises from profit maximization without any knowledge of consumers' errors, and it harms consumers exactly where it is chosen. Beyond price discrimination and product differentiation, bundling therefore shapes the data through which consumers discover their preferences. }

\paragraph{Nonnegative bundles.}
Throughout the paper, we have allowed bundles with entries of both signs. These are natural whenever a design trades one attribute against another, as in a streaming catalogue that tilts toward comedy and away from drama, or reallocates across goods, as in a supplement that raises one ingredient and cuts another. The main economic mechanisms, however, survive under nonnegative bundles, although some of our spectral characterizations require modification.
Belief updating holds for any bundle, and single goods attain the bound on the MSE in Proposition~\ref{prop:LT}. The popularity-biased bundle $\mathbf{v}^N_t$ is nonnegative by the Perron--Frobenius theorem, since past bundles are, so it remains the bundle whose value consumers know best, and hence the slowest robust design and, under neutral margins, the product of a mass-market monopolist. What changes is the most informative design. When the co-occurrence network is connected, $\mathbf{v}^N_t$ is strictly positive, so the correlation-breaking bundle $\mathbf{v}^C_t$, being orthogonal to it, has entries of both signs. The logic, however, is unchanged. Under neutral margins, the product of a niche monopolist becomes the nonnegative bundle whose value consumers know least, and the fastest robust design the nonnegative bundle that most reduces the MSE. With neutral margins, the welfare comparisons of Proposition~\ref{prop:mono_welfare} carry over.
The distance bounds in Proposition \ref{prop:mono_general}, however, need not extend unchanged, and the comparison with the opposite product in Proposition~\ref{prop:mono_info}(ii) requires signed bundles.

\paragraph{Future directions.}
This paper offers a first framework to study how the design of experience shapes people's ability to learn their own preferences, and through it their future demand and choices.
We have kept the environment deliberately simple to isolate this mechanism, but it extends naturally in several directions.

{First, our results show that a designer can shape what consumers learn even without learning about them himself, and making his information endogenous is a natural next step. A firm that learns from purchases would face an exploration--exploitation trade-off of his own, since exposure would shape both what consumers learn about their preferences and what he learns about them. The interaction between the two learning processes could reveal when a firm explores even in a mass market, accepting more dispersed valuations today in exchange for better knowledge of future demand. Related dynamics would arise if consumers could cancel their purchase, or if the product and its price could change over time. Each period of consumption would then be a new trial: consumers could act on what they discover, and discovery today would reduce the uncertainty left for tomorrow.}

{Second, consumers could differ in their histories of consumption. The same product would then be familiar to some consumers and new to others, so its trial would spread valuations by different amounts across the market. This links exposure design to market segmentation and to personalized recommendation, in which the firm tailors the informativeness of each offer to each consumer's history. The firm could also sell different products to different consumers after the trial. Those disappointed by one product could then be served with another, so learning would no longer cost the firm customers, and even a mass-market firm could prefer discovery.}

{Third, several firms could design exposure. Competing firms may differentiate in how much they let consumers learn, some offering familiarity and others discovery, much as they choose mass-market or niche positions. A platform that also sells its own products alongside those of independent producers could use exposure design to steer what consumers learn to value toward its own products, a form of self-preferencing that operates through learning rather than through rankings or prices and that bears directly on the regulation of digital gatekeepers.}

Finally, the framework applies beyond firms and consumers: to citizens learning which policies they favor from reform packages, workers which tasks they enjoy from their jobs, and students which subjects suit them from their degrees. In each case, whoever designs the experience shapes what people learn from it. A policymaker, for instance, may bundle provisions to preserve support for some or to reveal the value of others. The same tools could also guide a benevolent designer, such as a public broadcaster or an education system, that seeks to help people discover what they value.

\appendix
\setcounter{equation}{0}
\renewcommand{\theequation}{A-\arabic{equation}}
\renewcommand{\theHequation}{A.\arabic{equation}}

\begin{center}
	{\LARGE \textbf{Appendix}}
\end{center}

\section{An illustrative example: The Movie Industry}
\label{sec:movies}

As a final exercise, we apply our model to a real dataset. In doing so, we do not aim to provide theoretical support for our model nor to find empirical evidence of causality in the data. Our goal is to clarify the mechanism by which we model the updating of estimated preferences, using an enjoyable and easy-to-remember dataset. Here, we treat movies as bundles and actors as goods.
This allows us to use the \emph{co--starring} network, where nodes represent actors, and two actors are linked if they have acted together in at least one movie, as in \cite{watts1999small}, one of the first to apply complex networks to the social sciences in a chapter of his book. Specifically, we include actors as dummy variables in the bundle related to a movie.

We used the \href{https://www.imdb.com/}{IMDb movie database}. This dataset contains comprehensive information on more than 140,000 movies, dating back to the early 20th century (and on more than 97,000 actors). However, for only around 1,000 of these movies, it also includes \href{https://www.boxofficemojo.com/chart/top\_lifetime_gross_adjusted/?adjust\_gross\_to=2022}{\emph{box office} earnings}, which are adjusted for inflation to 2022 US dollars.\footnote{As explained on the
\href{https://help.imdb.com/article/imdbpro/industry-research/box-office-mojo-by-imdbpro-faq/GCWTV4MQKGWRAUAP?ref_=mojo\_cso\_md\#inflation}{IMDbPro website}, ``[a]djusting for ticket price inflation is not an exact science and should be used for a general idea of what a movie might have made if released in a different year, assuming it sold the same number of tickets. [...] Since these figures are based on average ticket prices they cannot take into effect other factors that may affect a movie's overall popularity and success.''}
We assume, with the necessary caveats set aside for this illustrative exercise, that the global audience represents our representative consumer and that the box office earnings of each movie reflect how much people liked it. In fact, we use this information as a proxy for the \emph{utility} perceived by the representative consumer.

In this smaller set of 986 movies with box office data, there are 1,836 actors. Each movie features between 1 and 4 actors, with an average of 3.9 actors per movie. Conversely, each actor appears in an average of 2.1 movies (with a minimum of 1 and a maximum of 21).\footnote{The minimum number of movies per actor is 1, the median 1, the maximum is 21 and the top 5-th percentile is 6.}
Only 123 of these actors appear in at least 6 movies with box office data (the top 5th percentile). We restrict our analysis to the 121 actors retained after accounting for perfect collinearity to facilitate the clear display of the co--occurrence network.\footnote{When two actors appear in exactly the same movies, their individual contributions cannot be separately identified, so we retain only one representative of each such group (see Appendix \ref{subsec:multicoll}). This is the case of Daniel Radcliffe and Rupert Grint from the \emph{Harry Potter} saga, for example.}
In this way, we are left with 680 movies, released between 1964 and 2020. We order these movies chronologically: for every $t \in \{ 1, \dots , 680 \}$, vector $\mathbf x_t \in \mathbb R^{121}$ represents a movie where component $i$ is 1 if actor $i$ starred in that movie and 0 otherwise, and $u_t$ its box office earnings (expressed in millions of dollars). In this simplified interpretation of the exercise, $\beta_i$ can be seen as the additional earnings that a particular actor $i$ contributes to a movie's total earnings, and $\hat{\beta}_{i,t}$ is an estimate of this value based on the history up to time $t$. Here, the history refers to the sequential release of movies over time, $t \in \{ 1, \dots , 680 \}$.

\subsection{Networks and centrality measures}

\begin{figure}[h]
    \vspace{-30mm}
    \hspace{-20mm}
    \setlength{\abovecaptionskip}{-20mm}
    \includegraphics[width=1.24\textwidth]{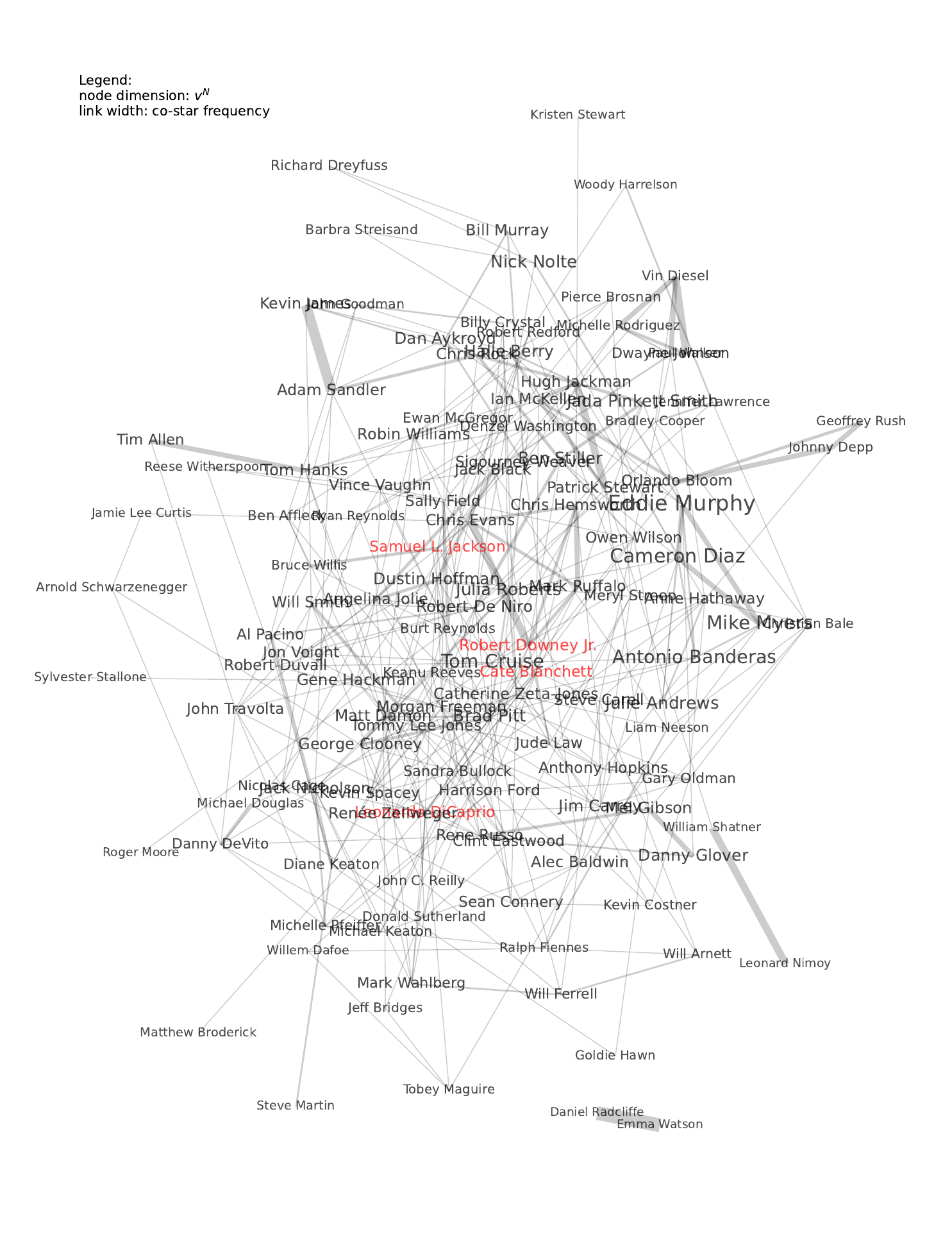}
    \caption{\footnotesize Co--starring network of the 121 actors in our database, with larger font size for more central nodes according to network centrality $\mathbf v^N$. The link width is proportional to the number of movies two actors co-star in. Samuel L. Jackson, Robert Downey Jr., Cate Blanchett and Leonardo DiCaprio are in red for readability, as we focus on them in Section \ref{subsec:moviebeta}.}
    \label{fig:net1}
\end{figure}

Figure \ref{fig:net1} illustrates the co--starring network represented by the adjacency matrix $\bm{Z}_{680}$, based on the 680 movies we selected.
In the figure, the font size of the actor names is proportional to their network centrality $\mathbf v^N$ while the width of the links is proportional to the number of movies in which the two actors have appeared together.

Clusters of strongly connected actors often correspond to high-grossing movies from well-known sagas. For instance, Hugh Jackman, Ian McKellen, and Patrick Stewart from the \emph{X-Men} saga; Johnny Depp, Geoffrey Rush, and Orlando Bloom from the \emph{Pirates of the Caribbean} saga; Dwayne Johnson, Michelle Rodriguez, and Vin Diesel from the \emph{Fast and Furious} saga; and William Shatner and Leonard Nimoy from the \emph{Star Trek} saga.
Table \ref{table:network_centrality} reports the first 10 actors, ranked by network centrality.

\begin{table}[h!]
    \centering
    \begin{tabular}{|c|c|c|}
    \hline
    \textbf{Rank} & \textbf{Actor/Actress} & \textbf{Network Centrality} \\
    \hline
    1 & Eddie Murphy & 0.766 \\
    \hline
    2 & Cameron Diaz & 0.360 \\
    \hline
    3 & Mike Myers & 0.302 \\
    \hline
    4 & Tom Cruise & 0.260 \\
    \hline
    5 & Antonio Banderas & 0.208 \\
    \hline
    6 & Brad Pitt & 0.086 \\
    \hline
    7 & Nick Nolte & 0.085 \\
    \hline
    8 & Julie Andrews & 0.084 \\
    \hline
    9 & Julia Roberts & 0.082 \\
    \hline
    10 & Jada Pinkett Smith	& 0.072 \\
    \hline
    \end{tabular}
    \caption{\footnotesize Top 10 actors for network centrality $\mathbf v^N$.}
    \label{table:network_centrality}
\end{table}

If we consider the same network but we focus on correlation centrality $\mathbf v^C$, this measure generates a partition of the nodes into two groups, where each group tends to have a positive externality on those in the same group, and a negative one on those in the other group (see Section \ref{sec:spectral}).
Table \ref{table:correlation_centrality} reports the first $5$ actors for each of the two groups, according to this measure.
Interestingly, the two top scorers are William Shatner and Leonard Nimoy who almost always starred together in the \emph{Star Trek} saga. Moreover, in the same saga they starred also together with Patrick Stewart who, in turn, is also part of the \emph{X-men} saga where he acts very often together with Hugh Jackman, Ian McKellen and Halle Berry. In line with our model, actors who are very often together will tend to have opposite effects on one another, as signaled by the opposite signs of their correlation centrality.\footnote{See Figure \ref{fig:net2} in Appendix \ref{sec:appendix_movies}.}

\begin{table}[h!]
\centering
\begin{tabular}{|c|c|c|c|}
\hline
\textbf{Group} & \textbf{Rank} & \textbf{Actor/Actress} & \textbf{Correlation Centrality} \\
\hline
\multirow{5}{*}{\textbf{\textcolor{blue}{Positive}}} & 1 & {\textcolor{blue}{William Shatner}} & {\textcolor{blue}{0.701}} \\
\cline{2-4}
& 2 & Hugh Jackman & 0.074 \\
\cline{2-4}
& 3 & Ian McKellen & 0.041 \\
\cline{2-4}
& 4 & Halle Berry & 0.034 \\
\cline{2-4}
& 5 & Mel Gibson & 0.016 \\
\hline
\hline
\multirow{5}{*}{\textbf{\textcolor{orange}{Negative}}} & 1 & {\textcolor{orange}{Leonard Nimoy}} & {\textcolor{orange}{$-0.683$}} \\
\cline{2-4}
& 2 & Patrick Stewart & $-0.181$ \\
\cline{2-4}
& 3 & Orlando Bloom & $-0.026$ \\
\cline{2-4}
& 4 & Ryan Reynolds & $-0.013$ \\
\cline{2-4}
& 5 & Danny Glover & $-0.010$ \\
\hline
\end{tabular}
\caption{\footnotesize Top 5 actors for correlation centrality $\mathbf v^C$ in two groups: positive and negative.}
\label{table:correlation_centrality}
\end{table}

\subsection{Updating of $\hat\beta$'s}
\label{subsec:moviebeta}

\begin{figure}[htb]
    \hspace{-19mm}
\includegraphics[width=1.2\textwidth]{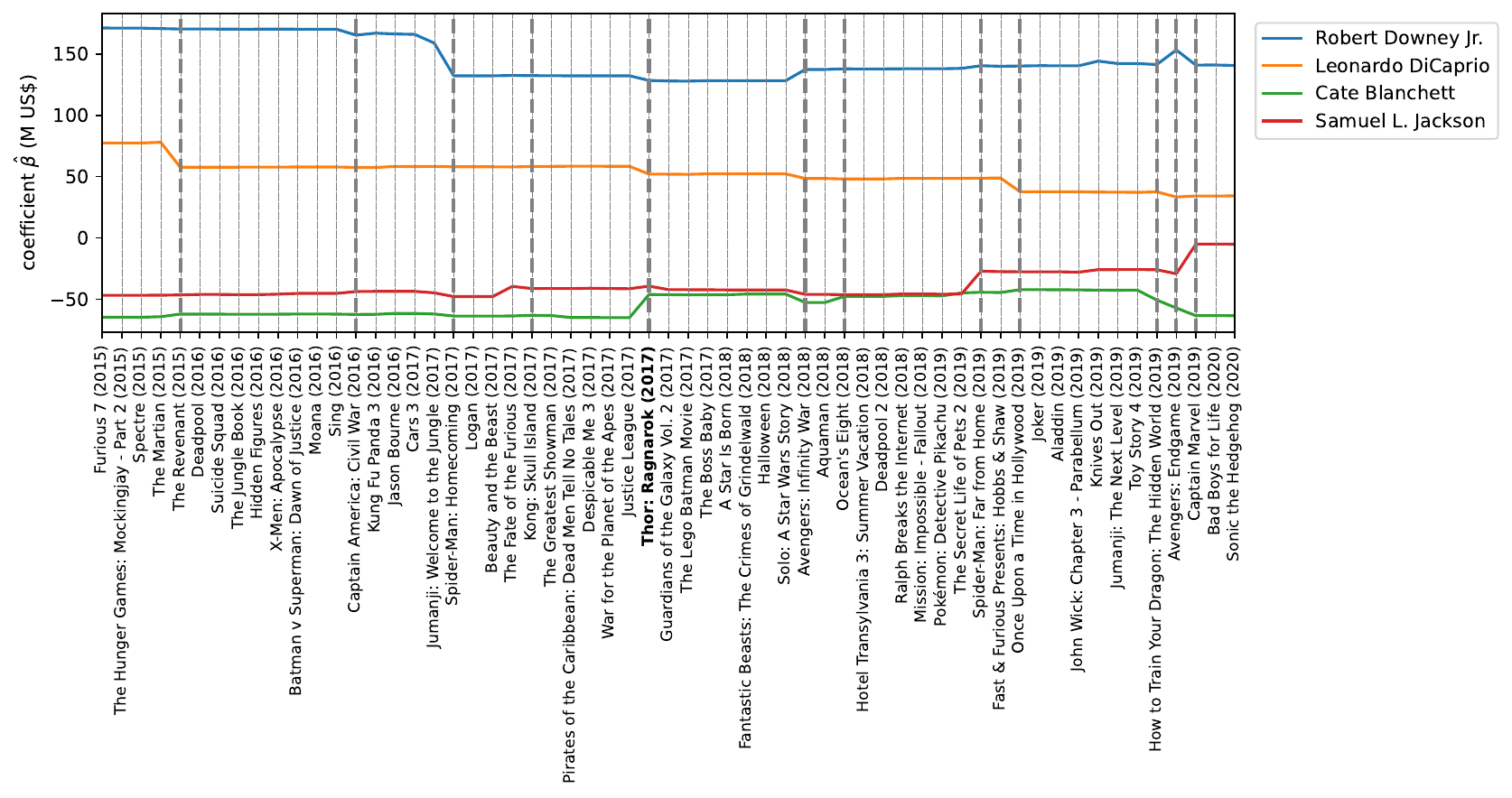}
        \caption{\footnotesize  History of the $\hat\beta$'s of four actors (in million US\$): Robert Downey Jr., Leonardo DiCaprio, Cate Blanchett and Samuel L. Jackson. Dashed lines denote movies where at least one of them acted, for readability. Cate Blanchett stars in \emph{Thor: Ragnarok (2017)} which explains the jump in her $\hat\beta$. Notably, however, even if the other actors do not appear in such a movie, their $\hat\beta$'s are also updated. Since $\bm Z_t$ first reaches full rank at $t=554$ (2011), all coefficient paths displayed here lie in the post-full-rank region of the sample.}
    \label{fig:DDBJ_zoom}
\end{figure}

The previous descriptive statistics came from an ex--post analysis of the full history of \emph{consumption}, that is, considering all the movies up to the last time/movie $t=680$.
Instead, here we provide an intuition of how, according to our model, actors' estimated preferences $\hat\beta$'s evolve over time.
For this purpose, we focus on four actors: Robert Downey Jr., Leonardo DiCaprio, Cate Blanchett and Samuel L. Jackson.
Figure \ref{fig:DDBJ_zoom} reports how their estimated $\hat\beta$'s change as new movies are released over time. On the horizontal axis we have the chronological order of movies in our database, by release year. \footnote{Since $\mathbf x_t$ has 121 dimensions and many actors debut and enter only later in the chronological sample, the recursive OLS estimator initially faces a rank-deficient phase in which $\bm Z_t$ is singular. To reduce identification concerns related to this initial phase, we restrict attention to actors who appear in at least 4 movies both before and after $t=554$, the first observation at which $\bm Z_t$ reaches full rank (corresponding to \emph{Puss in Boots}, 2011). This ensures that the actors retained for the analysis are observed sufficiently often on both sides of the full-rank threshold, and rules out cases in which the post-2011 dynamics are driven by actors who enter only very late in the sample or whose estimated $\hat\beta$ is very noisy.
The four actors highlighted in Figure \ref{fig:DDBJ_zoom} --- Robert Downey Jr., Leonardo DiCaprio, Cate Blanchett, and Samuel L. Jackson --- belong to this restricted set.}

To make sense of the evolution of the $\hat\beta$'s, let us focus on an example.
Cate Blanchett stars in \emph{Thor: Ragnarok (2017)}, so her estimated $\hat\beta$ is updated, as is visible in the corresponding jump of the green line in Figure \ref{fig:DDBJ_zoom}.
Crucially, and coherently with our model, that same movie updates also the $\hat\beta$'s of the other three actors even if they were not part of that movie. The estimates of Robert Downey Jr. and Leonardo DiCaprio decrease while Samuel L. Jackson's increases.

\section{Aggregation and Identification}
\label{app:ext}

This appendix addresses two structural properties underlying the baseline model.
First, we show that the learning dynamics are preserved when the consumer is interpreted as a representative agent obtained by linear aggregation of heterogeneous individuals with independent idiosyncratic shocks. The recursive least–squares structure remains unchanged, with aggregation affecting only the variance of the error term.
Second, we discuss identification and rank conditions. When some goods always appear in fixed proportions, the precision matrix may fail to be full rank, generating multicollinearity. We show that the problem can be reduced to a lower–dimensional representation without altering the updating mechanism or the qualitative properties of learning.

Together, these results clarify that the core mechanism does not rely on a literal single-agent interpretation or on full-rank consumption data, but only on the informational geometry encoded in the precision matrix.

\subsection{Representative consumer}
\label{subsec:repcon}

Note that, having assumed linear preferences in \eqref{eq: utility}, the decision-maker ($DM$) can actually be representative of many consumers.
Indeed, suppose that we have $K$ consumers and we adopt a linear combination $\boldsymbol{\phi} \in {[0,1]}^K$ of them, with $\sum_{k=1}^{K} \phi_k = 1$.
Imagine that they all had the same history of consumption, but different $\alpha$'s, $\boldsymbol{\beta}$'s, and i.i.d. errors $\varepsilon_{k,t}$.
Call $\mathbf{B} \in \mathbb{R}^{I \times K}$ the rectangular matrix where $\mathbf{B}_{ik}= \beta_{i,k}$ is the real coefficient of consumer $k$ for good $i$, and similarly $\hat{\mathbf{B}}_t$ their estimated preferences at time $t$.
$\mathbf{u}_t \in \mathbb{R}^K$ will be the vector of all utilities at time $t$, and ${\mathbf{U}}_t \in \mathbb{R}^{K \times t}$ the rectangular matrix recording all past utilities up to time $t$, so that $\mathbf{U}_{kt}= u_{k,t}$.
All their experiences at time $t$ can be aggregated as
\[ \sum_{k=1}^{K} \phi_k u_{k,t} = \mathbf{u}'_t \boldsymbol{\phi} = \boldsymbol{\alpha}' \boldsymbol{\phi} + \mathbf{x}_t' \mathbf{B} \boldsymbol{\phi} + \boldsymbol{\varepsilon}'_t \boldsymbol{\phi} . \]

From equation \eqref{eq: beta}, their estimated preferences can be aggregated as
\[
\hat{\mathbf{B}}_t \boldsymbol{\phi}
= \sum_{k=1}^{K} \phi_k \hat{\boldsymbol{\beta}}_{k,t}
= \bm{W}_{t} (\mathbf{X}_t)'
\bigl(\mathbf{U}_t' - \mathbf{1}_t\boldsymbol{\alpha}'\bigr)
\boldsymbol{\phi}.
\]
where $\bm{W}_{t} (\mathbf{X}_t)'$ is common to all consumers.

This means that everything can be aggregated linearly, considering them as a single representative consumer who has real preferences $\boldsymbol{\alpha}' \boldsymbol{\phi}$ and $\mathbf{B} \boldsymbol{\phi}$, and estimated preferences $\hat{\mathbf{B}}_t \boldsymbol{\phi}$ at time $t$.
What only changes is the error term $\boldsymbol{\varepsilon}'_t \boldsymbol{\phi}$ that washes away idiosyncratic fluctuations and has a reduced variance of $\boldsymbol{\phi}' \boldsymbol{\phi} ~\sigma^2 \leq \sigma^2$ (since all errors are independent, we do not need to take into account covariances of the random variables).\footnote{Note that in principle, from an econometric point of view, the sum of $\boldsymbol{\alpha}' \boldsymbol{\phi} + \boldsymbol{\varepsilon}'_t \boldsymbol{\phi}$ can also include the effect of missing variables (missing goods, in our setup), as long as their effect is not correlated with the observed variables (the goods we include in the analysis, in our setup).}

So, the interpretation of our consumer as a representative consumer preserves the updating rule and makes it plausible to model an external designer who knows the true preferences of the representative consumer, while she does not.
Indeed, the designer can run surveys and market experiments to get this information, while each individual consumer cannot, as she does not know the other consumers and may not even know the weights $\boldsymbol{\phi}$.\footnote{It would be interesting, and we leave this for future research, to model a social network of consumers, where they share and aggregate information over time.}

\subsection{Multicollinearity and rank deficiency}
\label{subsec:multicoll}

Before characterizing the learning process, we note that some of
the goods in $I$ may always appear together in fixed proportions
across bundles. In such cases, their individual contributions
cannot be identified, and the consumer effectively treats them as
a single good. Formally, this corresponds to some columns of
$\mathbf{X}_t$ being linear combinations of others, so that the
precision matrix $\bm{Z}_t=\mathbf{X}_t'\mathbf{X}_t$ is not
full rank.

Let $m(\mathbf{X}_t)$ denote the rank of $\mathbf{X}_t$. When
$m(\mathbf{X}_t) < n$, the consumer can reduce the dimensionality
of the problem by projecting $\mathbf{X}_t$ onto an
$m(\mathbf{X}_t)$-dimensional subspace, obtaining a reduced matrix
$\underline{\mathbf{X}}_t \in \mathbb{R}^{t \times m(\mathbf{X}_t)}$
on which the precision matrix is full rank and preference updating
remains well defined. In principle, any basis of the column space
of $\mathbf{X}_t$ yields a valid reduction. Different choices,
however, may differ in economic interpretability. A natural and
symmetric approach is to proceed class by class: for each set of
perfectly collinear goods, replace that set with a single
representative composite, for example its equally weighted average,
while leaving all other goods unchanged. If multiple disjoint
collinear classes are present, the same construction is applied
separately to each class. Equal weighting is simply a normalization
that treats goods symmetrically within a collinear class. The
associated restricted preference vector and estimate are denoted
$\bm{\beta}^m_t$ and $\hat{\bm{\beta}}^m_t$, and the restricted
precision matrix is
$\bm{Z}^m_t = \underline{\mathbf{X}}_t'\underline{\mathbf{X}}_t$.

In the main body of the paper, we assume that the observed data do not exhibit
multicollinearity, with the implicit understanding that, if
detected, the consumer reduces the dimensionality of the problem
using the method described above. Note that, as $\mathbf{X}_t$
grows by acquiring new rows over time, the rank $m(\mathbf{X}_t)$
cannot decrease: once two goods are observed in sufficiently
varied proportions, their contributions become separately
identified and collinearity is resolved. This implies that
multicollinearity cannot spontaneously arise during the learning
process. Nevertheless, as we discuss in
Section~\ref{sec:spectral}, the designer can approach the
boundary of multicollinearity asymptotically through strategic
bundling choices that gradually reduce the information content
of new observations.

\paragraph{Dynamics before full rank.} Equivalently to the reduction above, which yields the same predicted utility for every bundle in the span of past bundles, one can work in the original space. When $\bm{Z}_{t-1}$ is singular, let $\hat{\bm{\beta}}_t$ be the minimum-norm least-squares estimator, $\hat{\bm{\beta}}_t=\bm{Z}_t^{+}\bm{X}_t'(\mathbf{u}_t-\bm{1}\alpha)$, where $^{+}$ denotes the Moore–Penrose inverse, and let $\mathbf{c}_t:=(\bm{I}-\bm{Z}_{t-1}^{+}\bm{Z}_{t-1})\mathbf{x}_t$ be the component of the new bundle orthogonal to the span of past bundles. If $\mathbf{c}_t=\bm{0}$, equation~\eqref{eq: betap1} holds with $\bm{W}_{t-1}=\bm{Z}_{t-1}^{+}$. If $\mathbf{c}_t\neq\bm{0}$, then
$$\hat{\bm{\beta}}_t=\hat{\bm{\beta}}_{t-1}+\frac{\mathbf{c}_t}{\|\mathbf{c}_t\|_2^2}\,\Delta u_t ,$$
so the new observation is fitted exactly and the estimated value of every combination of goods already experienced is unchanged, since $\bm{X}_{t-1}\mathbf{c}_t=\bm{0}$ \citep{greville1960}. The dynamics are therefore defined at every $t$, and equation~\eqref{eq: betap1} applies once $\bm{Z}_t$ reaches full rank. In the Bayesian interpretation of footnote~\ref{fn:bayes}, the minimum-norm estimator is the limit of the posterior mean under a prior centred at zero that becomes diffuse, so along directions not yet experienced the consumer keeps her prior estimate. With a proper prior every direction is covered from the start, and equation~\eqref{eq: betap1} applies at every $t$.

\section{Complementarities and substitution effects}
\label{subsec:complementarity}

In this appendix we extend the baseline model to allow for complementarities across components and revisit the main results under this more general specification.
Complementarities can be interpreted as
restrictions on the feasible bundle space: interaction regressors are
mechanically determined by primitive quantities and therefore cannot be
freely chosen by the designer.

\subsection{Augmented linear representation}

The linear specification in equation~\eqref{eq: utility} allows us to analyze also cases in which there are complementarities or substitution between goods. We do so by treating $I$ as composed by primitive goods and the interaction terms between them. Considering all pairwise interactions, if there are $m$ primitive goods, then the cardinality of $I$ is
$n = m + \frac{m(m-1)}{2}$.

Formally, let $\mathbf{x}^p_t$ denote the $m$-dimensional vector of primitive goods consumed at time $t$, with associated coefficients $\bm{\beta}^p$. For each pair $(i,j)$ with $i<j$, we define the interaction regressor $x_{i,t}x_{j,t}$ with associated coefficient $\beta_{ij}=\beta_{ji}$. The full regressor vector and coefficient vector can thus be written as
$\mathbf{x}_t = \big(\,\mathbf{x}^p_t,\; (x_{i,t}x_{j,t})_{\,1 \le i < j \le m}\,\big)'$ and
$\bm{\beta} = \big(\,\bm{\beta}^p,\; (\beta_{ij})_{\,1 \le i < j \le m}\,\big)'$.

When some elements of $I$ represent interaction terms,
we can rewrite the utility in~\eqref{eq: utility} as
\begin{align}
u_t =& \alpha + \mathbf{x}_t' \bm{\beta}  + \varepsilon_t \nonumber \\
=& \alpha + \mathbf{x}^{p \prime}_t \bm{\beta}^p + \sum_{i< j}\beta_{ij}\,x_{i,t}x_{j,t} + \varepsilon_t,
\label{eq:u_complementarities}
\end{align}
where $\beta_{ij}>0$ represents complementarity  and $\beta_{ij}<0$ represents substitution of goods $i$ and $j$.

Allowing the set $I$ to include interaction terms does not qualitatively affect the consumer’s learning process given her consumption history.
It does, however, restrict the designer’s capacity to manipulate bundles.
As shown in~\eqref{eq:u_complementarities}, the consumer’s preferences may include coefficients $\beta_{ij}$ capturing complementarities and substitutions, but the designer’s choice set remains $m$-dimensional.
The remaining $n-m$ components of $\mathbf{x}_t$ are mechanically determined by the interactions $x_{i,t}x_{j,t}$ and cannot be freely chosen.

In what follows, we discuss how each of our main results adapts when interactions are present, clarifying which propositions remain valid and under what assumptions.

As previously discussed, Equation~\eqref{eq: beta}
and Proposition \ref{prop:1} hold independently of whether complementarities or substitutions are present.
Since the updating rule operates on the full regressor vector $\mathbf{x}_t$, interaction terms can be treated as additional ``goods'' with corresponding coefficients $\beta_{ij}$.
Hence, all results concerning the convergence of estimated preferences, the decomposition of biases, and the characterization of the learning dynamics remain valid under the extended specification.

\subsection{Orthogonal bundles under complementarities}

For Proposition \ref{cor:1}, we can show that even in the presence of complementarities and substitution effects it is always possible to construct a bundle orthogonal to $\Delta\bm{\beta}_t$.
This is done in the following result.

\begin{proposition}
    \label{app:ortho_compl}
Consider $i, j$ such that $\Delta\beta_{i,t}>0$, $\Delta\beta_{j,t}<0$ and $\Delta\beta_{ij,t}\neq 0$, and a bundle
$\mathbf{x}_{t+1}^{p}=x_{i,t+1} \cdot \mathbf{e}_i +x_{j,t+1} \cdot \mathbf{e}_j $ with $x_{i,t+1}>0$ and $x_{j,t+1}>0$. Then, in expectation, if $x_{i,t+1}$ is equal to the only outcome of the formula
\[
\frac{\Delta\beta_{i,t}+\Delta\beta_{ij,t}-\Delta\beta_{j,t}
\pm
\sqrt{\Delta\beta_{i,t}^2
+2\Delta\beta_{i,t}(\Delta\beta_{ij,t}-\Delta\beta_{j,t})
+(\Delta\beta_{ij,t}+\Delta\beta_{j,t})^2}}
{2\Delta\beta_{ij,t}}
\]
strictly between $0$ and $1$,
and $x_{j,t+1}=1-x_{i,t+1}$,
there is no preference updating, $\mathbb{E}[\hat{\bm{\beta}}_{t+1}]=\hat{\bm{\beta}}_t$.
\end{proposition}

\subsection{Recursive learning with interaction terms}

Proposition~\ref{prop:LT} extends to the case with complementarities and substitution only in its long-run identification logic. Since the augmented parameter vector includes both primitive and interaction coefficients, convergence requires variation not only in primitive goods but also in their pairwise interaction regressors.

A learning path consisting exclusively of single-good bundles cannot identify interaction coefficients, since interaction regressors are observed only when the corresponding primitives co-vary. Repeated exposure to every singleton and every pair suffices to identify both primitive and interaction coefficients.

From now on, we consider dummy bundles and normalize primitive exposures by imposing
\[
\|\mathbf{x}_t\|_\infty = 1 \quad \text{for all } t,
\]
which fixes the scale of primitive quantities and keeps interaction terms uniformly bounded.

Even with histories restricted to singletons and pairs, pair exposures mechanically couple primitive and interaction regressors, so $\mathbf{Z}_t$ is no longer diagonal in the augmented parameter space. The next result shows, however, that the inverse information matrix still retains a sparse local structure.

\begin{proposition}
\label{prop:Wzeros_interactions}
Consider the augmented specification with $m$ primitive goods and all $\frac{m(m-1)}{2}$ pairwise interaction terms, under dummy consumption.
Assume the consumer's history consists only of singleton bundles and pair bundles.
Let $s_i$ be the number of singleton observations of good $i$ and
$c_{ij}$ the number of pair observations of $(i,j)$. Let $\mathbf{Z}$
be the corresponding information matrix, assumed to be invertible,
and let $\mathbf{W}=\mathbf{Z}^{-1}$.

Then, for any interaction term $(i,j)$ and any primitive good $h\notin\{i,j\}$,
\[
\mathbf{W}_{ij,h}=0 .
\]
Equivalently, in the primitive--interaction off-diagonal blocks of $\mathbf{W}$, an interaction regressor $(i,j)$ has nonzero entries only in the columns corresponding to $i$ and $j$.
\end{proposition}

Proposition \ref{prop:Wzeros_interactions} shows that, under singleton and pair exposures, the inverse information matrix retains a remarkably sparse structure despite the presence of interaction terms. Although pair bundles mechanically couple primitive and interaction regressors in $\mathbf{Z}$, this dependence does not propagate arbitrarily in $\mathbf{W}=\mathbf{Z}^{-1}$.

In particular, an interaction regressor $(i,j)$ is conditionally orthogonal to every primitive $h\notin\{i,j\}$. Thus, learning about complementarities between $i$ and $j$ does not directly affect the estimated marginal utility of unrelated goods. The only primitive coefficients directly linked to $\beta_{ij}$ through the updating rule are $\beta_i$ and $\beta_j$.

This structural property preserves a form of local learning even with complementarities, by limiting the direct spillovers between interaction coefficients and unrelated primitive goods.
Hence, while complementarities enlarge the parameter space, they do not generate full cross-contamination of beliefs. The geometry of exposure still governs the propagation of updates, but the interaction structure preserves a localized pattern of conditional dependence.\footnote{This property may be relevant for experimental economists when designing sessions. If more than one treatment is varied, restricting attention to at most two treatments at a time preserves conditional orthogonality between unrelated treatments in the inverse information matrix, limiting cross-contamination in estimated coefficients and improving interpretability.}

\subsection{Spectral properties and implications for bundle design}

Finally, Proposition \ref{prop:robust}  does not extend unchanged once feasibility constraints are imposed.
With complementarities or substitutions
the designer chooses only primitive consumption levels, while the augmented regressors are mechanically induced by those choices. The feasible set in the augmented space is therefore constrained, generally nonlinear, and need not contain the eigenvectors of $\mathbf Z_t$.

Nevertheless, the core message of Proposition \ref{prop:robust} survives. The extreme eigenvectors of the augmented information matrix identify the directions of greatest redundancy and weakest identification. When these directions are infeasible, the designer faces a constrained optimization problem over primitive bundles, whose induced interaction terms determine the information generated by each observation. The spectral directions therefore remain useful benchmarks for evaluating feasible designs.

\section{Unknown Baseline Utility}
\label{app:alpha}

In the baseline model, we assume that the consumer knows the
baseline utility $\alpha$. We now relax this assumption and
consider two cases. In the first, we consider the case of
\emph{misspecified intercept}, in which the consumer holds a fixed
incorrect value $\hat{\alpha} \neq \alpha$ and estimates
$\bm{\beta}$ alone. In the second, we consider the case of \emph{estimated intercept}, in which the consumer recognizes her
uncertainty about $\alpha$ and estimates the intercept jointly with
$\bm{\beta}$.

\paragraph{Misspecified intercept.}
The main results of the model can be retrieved under this
specification, with the following modifications.
The estimator in Equation~\eqref{eq: beta}
becomes
$$
\hat{\bm{\beta}}_t
= \bm{W}_{t}\,\mathbf{X}_t'(\mathbf{u}_t - \hat{\alpha}\bm{1}),
$$
which expands to
$$
\hat{\bm{\beta}}_t
= \bm{\beta}
+ (\alpha - \hat{\alpha})\bm{W}_{t}(\mathbf{X}_t)'\bm{1}
+ \bm{W}_{t}(\mathbf{X}_t)'\bm{\varepsilon}_t.$$
The second term on the right-hand side captures the bias induced by intercept misspecification. Unlike the noise component, which vanishes under the identification conditions of Proposition~\ref{prop:LT}, this bias need not disappear as the number of observations increases. Consequently, even when the consumption history generates information along every direction, consistent estimation of \(\beta\) additionally requires \(\bm{W}_t(\mathbf{X}_t)'\bm{1} \to 0\). This condition holds, for example, when the regressors are mean-centered.

The updating rule in Proposition~\ref{prop:1} is
unchanged in form, but the consumption surprise at time $t$
becomes
$\Delta u_t
= \alpha + \mathbf{x}'_t\bm{\beta} + \varepsilon_t
- \hat{\alpha} - \mathbf{x}'_t\hat{\bm{\beta}}_{t-1}$,
so that even in the absence of estimation error
($\hat{\bm{\beta}}_{t-1} = \bm{\beta}$), the consumer
experiences a non-zero expected surprise
$\mathbb{E}[\Delta u_t] = \alpha - \hat{\alpha}$ at every
period.

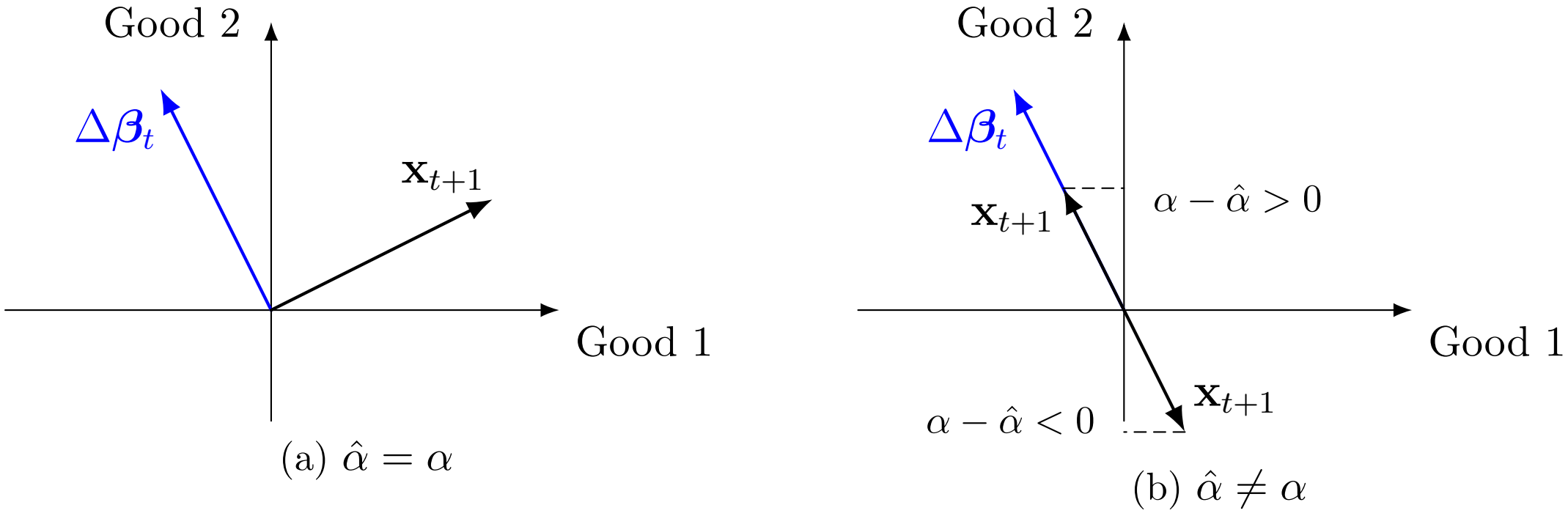
\begin{figure}[h!]
\label{fig:nolearn}
\centering

\subfloat[\small $\hat{\alpha}=\alpha$]{
\begin{tikzpicture}[line cap=round, line join=round, scale=1.0, baseline={(0,-0.2)}]
  \draw[-{Latex}] (-2.4,0) -- (2.6,0) node[below right] {\small Good 1};
  \draw[-{Latex}] (0,-1.0) -- (0,2.6) node[left] {\small Good 2 \ };

  \coordinate (O)  at (0,0);
  \coordinate (Db) at (-1,2);
  \coordinate (xv) at ( 2,1);

  \draw[-{Latex},thick, blue] (O) -- (Db)
    node[pos=0.6, xshift=-23pt, yshift=12pt] {$\Delta\bm{\beta}_t$};
  \draw[-{Latex},thick] (O) -- (xv)
    node[pos=0.6, xshift= 10pt, yshift=17pt] {$\mathbf{x}_{t+1}$};
\end{tikzpicture}
\label{fig:orthogonal_case}
}
\hspace{0.75cm}
\subfloat[\small $\hat{\alpha}\neq\alpha$]{
\begin{tikzpicture}[line cap=round, line join=round, scale=1.0, baseline={(0,-0.2)}]
  \draw[-{Latex}] (-2.4,0) -- (2.6,0) node[below right] {\small Good 1};
  \draw[-{Latex}] (0,-1.0) -- (0,2.6) node[left] {\small Good 2 \ };

  \coordinate (O)  at (0,0);
  \coordinate (Db) at (-1,2);
  \draw[-{Latex},thick,blue] (O) -- (Db)
    node[pos=0.6, xshift=-23pt, yshift=12pt, text=blue] {$\Delta\bm{\beta}_t$};

  \coordinate (xQII) at (-0.55, 1.1);
  \coordinate (xQIV) at ( 0.55,-1.1);
  \draw[-{Latex},thick] (O) -- (xQII)
    node[pos=0.55, xshift=-20pt, yshift= 6pt] {$\mathbf{x}_{t+1}$};
  \draw[-{Latex},thick] (O) -- (xQIV)
    node[pos=0.55, xshift= 20pt, yshift=-6pt] {$\mathbf{x}_{t+1}$};

  \draw[densely dashed] (xQII) -- (0, 1.1);
  \draw[densely dashed] (xQIV) -- (0,-1.1);

  \node[right]  at (0, 1) {\footnotesize  \ $\alpha-\hat{\alpha}>0$};
  \node[left]   at (0,-1) {\footnotesize   $\alpha-\hat{\alpha}<0$ \ };
\end{tikzpicture}
}

\caption{\footnotesize  Bundles that do not generate expected surprise and thus no expected learning.
(a) If $\hat{\alpha}=\alpha$, any bundle orthogonal to $\Delta\bm{\beta}_t$;
(b) if $\hat{\alpha}\neq\alpha$, bundles lying on a shifted hyperplane orthogonal to $\Delta\bm{\beta}_t$, with the shift determined by the sign of $(\hat{\alpha}-\alpha)$.}
\label{fig:learning_vectors}
\end{figure}

If the consumer holds a misspecified intercept, it is still possible for the designer to halt
learning. However, the structure of the zero-surprise condition
changes relative to the baseline model. When the intercept is
correctly specified, any bundle orthogonal to $\Delta\bm{\beta}_t$
generates zero expected surprise. When the intercept is
misspecified, orthogonal bundles no longer suffice: the designer
must instead offer bundles that lie on a shifted hyperplane,
as characterized by Proposition~\ref{prop:nolearn} below
and illustrated in Figure~\ref{fig:learning_vectors} for both cases.

\begin{proposition}\label{prop:nolearn}
Let $\Delta\bm{\beta}_t := \hat{\bm{\beta}}_t - \bm{\beta}$
denote the bias in estimated preferences at time $t$,
and suppose that $\Delta\bm\beta_t\neq\bm 0$.
Let
$\mathbf{x}_{t+1} \neq \bm{0}$ be the bundle consumed at time
$t{+}1$. Then, in expectation, the consumer experiences no
surprise, $\mathbb{E}[\Delta u_{t+1}] = 0$, and therefore does
not update her estimated preferences,
$\mathbb{E}[\hat{\bm{\beta}}_{t+1}] = \hat{\bm{\beta}}_t$,
if and only if
\begin{equation}
\mathbf{x}_{t+1}
=
-\frac{\hat{\alpha}-\alpha}{\|\Delta\bm{\beta}_t\|_2^{2}}
\Delta\bm{\beta}_t
+ \mathbf{z},
\label{eq:xnolearn}
\end{equation}
where $\mathbf{z}$ is any vector orthogonal to
$\Delta\bm{\beta}_t$.
\end{proposition}

\paragraph{Estimated intercept.}
If instead the consumer recognizes her uncertainty about
$\alpha$ and estimates it jointly with $\bm{\beta}$, the OLS
problem uses the augmented design
$\mathbf{X}^*_t = (\bm{1}_t, \mathbf{X}_t)$ with parameter
vector $(\alpha,\bm{\beta})'$. By the Frisch--Waugh--Lovell
theorem, one can partial out the intercept via the demeaning
matrix $\bm{M}_t := \bm{I}_t - \tfrac{1}{t}\bm{1}_t \bm{1}_t'$,
where $\bm{I}_t$ is the $t\times t$ identity and $\bm{1}_t$ is
the $t$-dimensional vector of ones. Letting
$\bar{u}_t := \tfrac{1}{t}\bm{1}_t'\mathbf{u}_t$ and
$\bar{\mathbf{x}}_t := \tfrac{1}{t}\mathbf{X}_t'\bm{1}_t$,
the slope and intercept estimators are
\[
\hat{\bm{\beta}}_t
= (\mathbf{X}_t' \bm{M}_t \mathbf{X}_t)^{-1}
\mathbf{X}_t' \bm{M}_t \mathbf{u}_t,
\qquad
\hat{\alpha}_t = \bar{u}_t -
\bar{\mathbf{x}}_t'\hat{\bm{\beta}}_t.
\]
Since $\bm{M}_t \bm{1}_t = \bm{0}$, the intercept drops out
of the slope regression and is recovered from sample means.
When regressors are mean-centered ($\bar{\mathbf{x}}_t =
\bm{0}$), $\bm{M}_t\mathbf{X}_t = \mathbf{X}_t$ and the slope
estimator reduces to
$(\mathbf{X}_t'\mathbf{X}_t)^{-1}\mathbf{X}_t'\mathbf{u}_t$,
exactly as in the baseline model.

The qualitative logic of the model remains the same, but the
relevant geometry is now defined in terms of demeaned
regressors.
The precision matrix becomes
\[
\bm{Z}^M_t := \mathbf{X}_t'\bm{M}_t\mathbf{X}_t,
\]
and the effect of a new observation on $\hat{\bm{\beta}}_t$ is
governed by the demeaned component of the new bundle, rather
than by the raw bundle itself. For this reason, the results of
the main text do not extend by a simple notational replacement
of $\bm{Z}_t = \mathbf{X}_t'\mathbf{X}_t$ with
$\bm{Z}^M_t$. Rather, the same intuition survives after
residualizing bundles with respect to the intercept: the
updating rule, the no-surprise conditions, and the spectral
arguments must all be reformulated using demeaned bundles.
Accordingly, the co-occurrence structure and the associated
eigen-directions should here be interpreted as those induced by
the residualized design matrix $\bm{M}_t\mathbf{X}_t$.

\section{Proofs}\label{app:proofs}

\subsection*{Proof of Proposition \ref{prop:1}}

Since $\bm{Z}_{t}=\bm{Z}_{t-1}+\mathbf{x}_{t}\mathbf{x}'_{t}$, the \cite{sherman1950} formula gives
\begin{equation*}
\bm{W}_{t}=\bm{W}_{t-1}-\frac{\bm{W}_{t-1}\mathbf{x}_{t}\mathbf{x}'_{t}\bm{W}_{t-1}}{1+\mathbf{x}'_{t}\bm{W}_{t-1}\mathbf{x}_{t}},
\qquad\text{so that}\qquad
\bm{W}_{t}\mathbf{x}_{t}=\frac{1}{1+\mathbf{x}'_{t}\bm{W}_{t-1}\mathbf{x}_{t}}\,\bm{W}_{t-1}\mathbf{x}_{t}=\bm{\omega}_t,
\end{equation*}
where $1+\mathbf{x}'_{t}\bm{W}_{t-1}\mathbf{x}_{t}>0$ because $\bm{W}_{t-1}$ is positive definite.

By equation~\eqref{eq: beta} at $t-1$, $\mathbf{X}'_{t-1}(\mathbf{u}_{t-1}-\mathbf{1}\alpha)=\bm{Z}_{t-1}\hat{\bm{\beta}}_{t-1}$. Separating the last observation in equation~\eqref{eq: beta} at $t$, and using $\bm{Z}_{t-1}=\bm{Z}_{t}-\mathbf{x}_{t}\mathbf{x}'_{t}$, we obtain
\begin{align*}
\hat{\bm{\beta}}_{t}
&=\bm{W}_{t}\left[\mathbf{X}'_{t-1}(\mathbf{u}_{t-1}-\mathbf{1}\alpha)+\mathbf{x}_{t}(u_{t}-\alpha)\right]\\
&=\bm{W}_{t}\left[(\bm{Z}_{t}-\mathbf{x}_{t}\mathbf{x}'_{t})\hat{\bm{\beta}}_{t-1}+\mathbf{x}_{t}(u_{t}-\alpha)\right]\\
&=\hat{\bm{\beta}}_{t-1}+\bm{W}_{t}\mathbf{x}_{t}\left(u_{t}-\alpha-\mathbf{x}'_{t}\hat{\bm{\beta}}_{t-1}\right).
\end{align*}
Since $\Delta u_t=u_t-(\alpha+\mathbf{x}'_{t}\hat{\bm{\beta}}_{t-1})$ and $\bm{W}_{t}\mathbf{x}_{t}=\bm{\omega}_t$, this gives
\begin{equation}
\label{eq: consequence_sherman_morrison}
\hat{\bm{\beta}}_{t}=\hat{\bm{\beta}}_{t-1}+\bm{\omega}_t\,\Delta u_t,
\qquad
\Delta u_t=\mathbf{x}'_{t}(\bm{\beta}-\hat{\bm{\beta}}_{t-1})+\varepsilon_t,
\end{equation}
where the second equality substitutes $u_t=\alpha+\mathbf{x}'_{t}\bm{\beta}+\varepsilon_t$.

Finally, the predicted utility is $\hat{u}_t=\alpha+\mathbf{x}'_{t}\hat{\bm{\beta}}_{t-1}$. Treating the bundles as fixed gives $\text{Var}[\hat{u}_t]=\sigma^2\,\mathbf{x}'_{t}\bm{W}_{t-1}\mathbf{x}_{t}$ and $1+\mathbf{x}'_{t}\bm{W}_{t-1}\mathbf{x}_{t}=1+\text{Var}[\hat{u}_t]/\sigma^2$. The update of each component is therefore
\[
\hat{\beta}_{i,t}=\hat{\beta}_{i,t-1}+\frac{\sum_{j=1}^{n}w_{ij,t-1}\,x_{j,t}}{1+\text{Var}[\hat{u}_t]/\sigma^2}\,\Delta u_{t}.
\]
\hfill$\blacksquare$

\subsection*{Proof of Proposition \ref{cor:1}}
Fix time $t$ and consider two goods $i, j$ with estimation errors
$\Delta\beta_{i,t} > 0$ and $\Delta\beta_{j,t} < 0$. Let the bundle be
$\mathbf{x}_{t+1} = x_{i,t+1} \cdot \mathbf{e}_i + x_{j,t+1} \cdot \mathbf{e}_j$
with $x_{i,t+1} > 0$ and $x_{j,t+1} > 0$.
From Proposition~\ref{prop:1}, the expected consumption surprise is:
$
\mathbb{E}[\Delta u_{t+1}] = -\mathbf{x}'_{t+1}\Delta\bm{\beta}_t =
-x_{i,t+1}\Delta\beta_{i,t} - x_{j,t+1}\Delta\beta_{j,t}$,
and the expected update for each good $k \in \{i,j\}$ is:
\begin{equation}
\mathbb{E}[\hat{\beta}_{k,t+1} - \hat{\beta}_{k,t}] =
\frac{\sum_{\ell} w_{k\ell,t}\, x_{\ell,t+1}}
{1 + \mathbf{x}'_{t+1}\bm{W}_t \mathbf{x}_{t+1}}
\cdot \mathbb{E}[\Delta u_{t+1}].
\end{equation}
Since the bundle has nonzero components only on $i$ and $j$, the relevant
entries of $\bm{W}_t$ are $w_{ii,t}$, $w_{jj,t}$, and $w_{ij,t} = w_{ji,t}$,
so:
\begin{align}
\sum_\ell w_{i\ell,t}\, x_{\ell,t+1}
&= w_{ii,t}\, x_{i,t+1} + w_{ij,t}\, x_{j,t+1}, \\
\sum_\ell w_{j\ell,t}\, x_{\ell,t+1}
&= w_{ji,t}\, x_{i,t+1} + w_{jj,t}\, x_{j,t+1}.
\end{align}
Let $D := 1 + w_{ii,t}x_{i,t+1}^2 + 2w_{ij,t}x_{i,t+1}x_{j,t+1} +
w_{jj,t}x_{j,t+1}^2 > 0$, where positivity follows from positive
definiteness of $\bm{W}_t$.

\begin{enumerate}
    \item
The condition $\frac{x_{j,t+1}}{x_{i,t+1}} =
-\frac{\Delta\beta_{i,t}}{\Delta\beta_{j,t}}$ is well-defined and positive
since the two estimation errors have opposite signs. Substituting into the
expected surprise:
\[
\mathbb{E}[\Delta u_{t+1}]
= -x_{i,t+1}\!\left(\Delta\beta_{i,t} +
\frac{x_{j,t+1}}{x_{i,t+1}}\Delta\beta_{j,t}\right)
= -x_{i,t+1}\!\left(\Delta\beta_{i,t} -
\frac{\Delta\beta_{i,t}}{\Delta\beta_{j,t}}\Delta\beta_{j,t}\right)
= 0.
\]
Since $D > 0$, the entire expected update vector is zero, so
$\mathbb{E}[\hat{\bm{\beta}}_{t+1}] = \hat{\bm{\beta}}_t$.

\item
The condition $\frac{x_{j,t+1}}{x_{i,t+1}} >
-\frac{\Delta\beta_{i,t}}{\Delta\beta_{j,t}}$ implies
$\mathbb{E}[\Delta u_{t+1}] > 0$. To see this, note that
$\Delta\beta_{j,t} < 0$ so
$-\frac{\Delta\beta_{i,t}}{\Delta\beta_{j,t}} > 0$, and:
\[
\mathbb{E}[\Delta u_{t+1}]
= -x_{i,t+1}\Delta\beta_{i,t} - x_{j,t+1}\Delta\beta_{j,t}.
\]
The first term is negative (since $\Delta\beta_{i,t}>0$) and the second
is positive (since $\Delta\beta_{j,t}<0$). The stated condition ensures
the bundle places sufficient relative weight on the undervalued good
$j$, so the positive term dominates and $\mathbb{E}[\Delta u_{t+1}] > 0$.

Since $D>0$ and $\mathbb{E}[\Delta u_{t+1}]>0$, the sign of
$\mathbb{E}[\hat{\beta}_{i,t+1} - \hat{\beta}_{i,t}]$ is determined
entirely by $w_{ii,t}\,x_{i,t+1} + w_{ij,t}\,x_{j,t+1}$, and the sign
of $\mathbb{E}[\hat{\beta}_{j,t+1} - \hat{\beta}_{j,t}]$ by
$w_{ji,t}\,x_{i,t+1} + w_{jj,t}\,x_{j,t+1}$.

\begin{itemize}
    \item[(a)]
Let us consider the case in which $w_{ij,t} \geq 0$.
Since $w_{ii,t} > 0$, $w_{ij,t} \geq 0$, $x_{i,t+1} > 0$, and
$x_{j,t+1} > 0$, we have
$w_{ii,t}\,x_{i,t+1} + w_{ij,t}\,x_{j,t+1} > 0$. By a symmetric
argument, $w_{ji,t}\,x_{i,t+1} + w_{jj,t}\,x_{j,t+1} > 0$. Hence
both expected updates are strictly positive, including when
$w_{ij,t}=0$.

\item[(b)] Let us consider the case in which $w_{ij,t} < 0$.
The expected update for good $i$ is positive if and only if
\[
w_{ii,t}\, x_{i,t+1} > |w_{ij,t}|\, x_{j,t+1}
\quad\Longleftrightarrow\quad
\frac{x_{j,t+1}}{x_{i,t+1}} < \frac{w_{ii,t}}{|w_{ij,t}|}.
\]
The expected update for good $j$ is positive if and only if
\[
w_{jj,t}\, x_{j,t+1} > |w_{ji,t}|\, x_{i,t+1}
\quad\Longleftrightarrow\quad
\frac{x_{j,t+1}}{x_{i,t+1}} > \frac{|w_{ij,t}|}{w_{jj,t}}.
\]
Both expected updates are simultaneously positive if and only if
\[
\frac{|w_{ij,t}|}{w_{jj,t}} < \frac{x_{j,t+1}}{x_{i,t+1}} <
\frac{w_{ii,t}}{|w_{ij,t}|}.
\]
This interval is non-empty if and only if
$w_{ij,t}^2 < w_{ii,t}\,w_{jj,t}$, which holds strictly since
$\bm{W}_t$ is positive definite. Indeed, the determinant of every
principal submatrix of a positive definite matrix is positive, so in
particular $w_{ii,t}\,w_{jj,t} - w_{ij,t}^2 > 0$. \hfill$\blacksquare$
\end{itemize}
\end{enumerate}

\subsection*{Proof of Proposition \ref{prop:LT}}

Recall that the estimation error is
$\Delta\bm\beta_t = \bm{W}_{t}(\mathbf{X}_t)' \bm{\varepsilon}_t$.
Since $\mathbb{E}[\varepsilon_s]=0$, taking expectations we get
$\mathbb{E}[\Delta\bm\beta_t]=\bm{0}$.

We now find the conditions under which the variance of the estimation
error shrinks to zero. Recall that
\[
\operatorname{Var}\big[\Delta\bm{\beta}_t\big]
= \operatorname{Var}\big[\hat{\bm{\beta}}_t\big]
= \sigma^2\bm{W}_{t} = \sigma^2\bm{Z}_{t}^{-1}.
\]

Since bundles are independent of the shocks, conditional on the bundle sequence $\Delta\bm\beta_t\sim\mathcal{N}(\bm{0},\sigma^2\bm{W}_t)$, with $\bm{W}_t=\bm{Z}_t^{-1}$. Note also that $\lambda^{\min}_t$ is nondecreasing in $t$, since each observation adds the positive semidefinite matrix $\mathbf{x}_t\mathbf{x}_t'$ to $\bm{Z}_t$.

\noindent
\emph{Sufficiency.} If $\lambda^{\min}_t\to\infty$, then
\[
\mathbb{E}\big[\|\Delta\bm\beta_t\|_2^2\big]=\sigma^2\operatorname{tr}(\bm{W}_t)\leq\frac{\sigma^2 n}{\lambda^{\min}_t}\to0,
\]
and Chebyshev's inequality gives $\Delta\bm\beta_t\to\bm{0}$ in probability.

\noindent
\emph{Necessity.} Suppose instead that $\lambda^{\min}_t\leq c<\infty$ for all $t$, and let $\mathbf{v}^C_t$ be a unit eigenvector of $\bm{Z}_t$ associated with $\lambda^{\min}_t$. Then $\mathbf{v}^{C\prime}_t\Delta\bm\beta_t\sim\mathcal{N}(0,\sigma^2/\lambda^{\min}_t)$, whose variance is at least $\sigma^2/c$. Since $\|\Delta\bm\beta_t\|_2\geq|\mathbf{v}^{C\prime}_t\Delta\bm\beta_t|$, for any $\epsilon>0$ the probability $\Pr(\|\Delta\bm\beta_t\|_2>\epsilon)$ is bounded away from zero, so $\Delta\bm\beta_t$ does not converge to zero in probability.

We now characterize which bundle sequences minimize the total mean
squared error. Since
$\hat{\bm{\beta}}_t$ is unbiased:
\[
\mathbb{E} \left[||\Delta\bm{\beta}_t||_2^2\right]
= \operatorname{tr}\!\left(\operatorname{Var}
  \big[\hat{\bm{\beta}}_t\big]\right)
= \sigma^2\operatorname{tr}(\bm{W}_t)
= \sigma^2\sum_{i=1}^{n}\frac{1}{\lambda_i(\bm{Z}_t)}.
\]
Since $\operatorname{tr}(\bm{Z}_t)=\sum_{s=1}^{t}
\|\mathbf{x}_s\|_2^2=t$, the AM-HM inequality gives:
$$
\sum_{i=1}^{n}\frac{1}{\lambda_i(\bm{Z}_t)}
\geq \frac{n^2}{\sum_{i=1}^{n}\lambda_i(\bm{Z}_t)}
= \frac{n^2}{t},
$$
with equality if and only if all eigenvalues equal $t/n$,
i.e., $\bm{Z}_t=\frac{t}{n}\bm{I}$. Therefore:
\[
\mathbb{E}\!\left[||\Delta\bm{\beta}_t||_2^2\right]
\geq \frac{\sigma^2 n^2}{t},
\]
with equality if and only if $\bm{Z}_t=\frac{t}{n}\bm{I}$.
It remains to show this holds if
bundles are
equal-frequency singletons.

\medskip
\noindent\textit{Sufficiency.}
Suppose that at each period $s$ the bundle is $\mathbf{x}_s=\pm\mathbf{e}_i$
for some $i\in I$, and that each good appears in exactly $t/n$ periods. Then:
$\bm{Z}_t
= \sum_{s=1}^{t}\mathbf{x}_s\mathbf{x}_s'
= \sum_{i=1}^{n}\frac{t}{n}\mathbf{e}_i\mathbf{e}_i'
= \frac{t}{n}\bm{I}$,
so equality holds.

\medskip
\noindent\textit{Necessity and the role of the sign restriction.}
Equal-frequency singletons are not the only sequences achieving
$\bm{Z}_t=\frac{t}{n}\bm{I}$ in general. Non-singleton bundles with
mixed signs can also attain equality, provided their negative components
allow off-diagonal contributions to cancel across observations.
A simple example is $\mathbf{x}_1=(1/\sqrt{2}, 1/\sqrt{2})$ and
$\mathbf{x}_2=(1/\sqrt{2},-1/\sqrt{2})$ for $n=t=2$, which gives
$\bm{Z}_2=\bm{I}=\frac{t}{n}\bm{I}$.
When bundles are restricted to $\mathbf{x}_t\in\mathbb{R}_+^n$, however,
this cancellation is impossible. If $x_{i,s}>0$ and $x_{j,s}>0$
for some $i\neq j$, then $\mathbf{x}_s\mathbf{x}_s'$ contributes
$x_{i,s}x_{j,s}>0$ to off-diagonal entry $(i,j)$ of $\bm{Z}_t$,
and since all remaining observations also have non-negative components,
every other observation contributes $x_{i,r}x_{j,r}\geq 0$ to the
same entry. Hence $Z_{ij}>0$, contradicting $\bm{Z}_t=\frac{t}{n}\bm{I}$.
If $t/n$ is an integer and bundles are nonnegative, equal-frequency singletons are
therefore the unique minimizers of $\mathbb{E}[\|\Delta\bm{\beta}_t\|^2]$.
\hfill$\blacksquare$

\subsection*{Proof of Proposition \ref{prop:robust}}

For any symmetric positive definite matrix, its normalized eigenvectors
$\{\mathbf{v}_{i,t}\}_{i=1,\dots,n}$ form an orthonormal basis of $\mathbb{R}^n$.
For a generic $\mathbf{x}\in\mathbb{R}^n$, the rank-one matrix $\mathbf{x}\mathbf{x}'$
has $n-1$ zero eigenvalues and one nonzero eigenvalue $\|\mathbf{x}\|_2^2$ with
eigenvector $\mathbf{x}/\|\mathbf{x}\|_2$. In our model, adding observation
$\mathbf{x}_{t+1}$ updates the precision matrix as
$
\bm{Z}_{t+1} = \bm{Z}_t + \mathbf{x}_{t+1}\mathbf{x}'_{t+1}$.

We denoted by $\lambda^{\min}_t$ and $\lambda^{\max}_t$ the minimum and maximum
eigenvalues of $\bm{Z}_t$, with corresponding normalized eigenvectors $\mathbf{v}^C_t$
and $\mathbf{v}^N_t$ respectively. Recall from the proof of Proposition~\ref{prop:LT} that the MSE is $\mathbb{E}\big[\|\Delta\bm\beta_t\|_2^2\big]=\sigma^2\operatorname{tr}(\bm{W}_t)$.

\begin{lemma}\label{lemma:add}
If we add observation $\mathbf{x}_{t+1} = \mathbf{v}_{i,t}$ to $\bm{Z}_t$,
then $\bm{Z}_{t+1}$ retains the same eigenvectors as $\bm{Z}_t$; the $n-1$
eigenvalues $\{\lambda_{j,t}\}_{j\neq i}$ remain unchanged, while the eigenvalue
corresponding to $\mathbf{v}_{i,t}$ becomes $\lambda_{i,t+1} = \lambda_{i,t} + 1$.\footnote{Lemma~\ref{lemma:add} follows from the fact that adding $\mathbf{x}_{t+1}=\mathbf{v}_{i,t}$ gives
$\bm{Z}_{t+1} = \bm{Z}_t + \mathbf{v}_{i,t}\mathbf{v}_{i,t}'$.
For any eigenvector $\mathbf{v}_{j,t}$ with $j\neq i$,
$\bm{Z}_{t+1}\mathbf{v}_{j,t} = \lambda_{j,t}\mathbf{v}_{j,t} +
\mathbf{v}_{i,t}\mathbf{v}_{i,t}'\mathbf{v}_{j,t} =
\lambda_{j,t}\mathbf{v}_{j,t}$, and for $\mathbf{v}_{i,t}$,
$\bm{Z}_{t+1}\mathbf{v}_{i,t} = \lambda_{i,t}\mathbf{v}_{i,t} +
\mathbf{v}_{i,t}\mathbf{v}_{i,t}'\mathbf{v}_{i,t} =
(\lambda_{i,t}+1)\mathbf{v}_{i,t}$, where both steps use
orthonormality of eigenvectors. Hence all eigenvectors are
preserved and only $\lambda_{i,t}$ increases by one. }
\end{lemma}
Let us now prove the two points of Proposition \ref{prop:robust}. We first compare bundles one step ahead, which proves (ii) and the local part of (i), and then show the long-run part of (i).

\emph{One-step comparison.} By Sherman--Morrison, the one-step reduction in
MSE
for any unit-norm bundle $\mathbf{x}_{t+1}$ is
$$\mathbb{E}\left[\|\Delta\bm{\beta}_t\|_2^2\right]
-\mathbb{E}\left[\|\Delta\bm{\beta}_{t+1}\|_2^2\right]
= \sigma^2\cdot\frac{\mathbf{x}_{t+1}'\bm{W}_t^2\mathbf{x}_{t+1}}
{1+\mathbf{x}_{t+1}'\bm{W}_t\mathbf{x}_{t+1}}.$$
Since $\{\mathbf{v}_{i,t}\}$ is an orthonormal basis, write
$\mathbf{x}_{t+1}=\sum_i c_i\mathbf{v}_{i,t}$ with
$\sum_i c_i^2=1$. Using $\bm{W}_t\mathbf{v}_{i,t}=
(1/\lambda_{i,t})\mathbf{v}_{i,t}$ and orthonormality,
this becomes
$\sigma^2\cdot\frac{\sum_i c_i^2/\lambda_{i,t}^2}
{1+\sum_i c_i^2/\lambda_{i,t}}$,
which depends only on $(c_1^2,\ldots,c_n^2)$ lying in the
simplex $\{c_i^2\geq 0,\,\sum_i c_i^2=1\}$. The upper and
lower level sets of this expression are both halfspaces in
$(c_1^2,\ldots,c_n^2)$, so it is quasilinear on the simplex
and its maximum and minimum are both attained at vertices.
At vertex $c_k^2=1$ and $c_i^2=0$ for $i\neq k$, the
expression equals $\frac{\sigma^2}{\lambda_{k,t}(\lambda_{k,t}+1)}$,
strictly decreasing in $\lambda_{k,t}$. Hence the one-step
MSE reduction is maximized at $c_n^2=1$,
i.e.\ $\mathbf{x}_{t+1}=\mathbf{v}^C_t$,
and minimized at $c_1^2=1$,
i.e.\ $\mathbf{x}_{t+1}=\mathbf{v}^N_t$.

\emph{Long run.} Consider any sequence of $k$ unit-norm bundles and let $\bm{B}=\sum_{s=1}^{k}\mathbf{x}_{t+s}\mathbf{x}_{t+s}'$, so that $\bm{B}\succeq\bm{0}$, $\operatorname{tr}(\bm{B})=k$, and the MSE after $k$ periods is $\sigma^2F(\bm{B})$, where $F(\bm{B}):=\operatorname{tr}\big[(\bm{Z}_t+\bm{B})^{-1}\big]$. Slowing learning means maximizing $F$. The function $F$ is convex on positive semidefinite matrices, since matrix inversion is operator convex on positive definite matrices. Write the eigendecomposition $\bm{B}=\sum_i\mu_i\mathbf{u}_i\mathbf{u}_i'$, with $\mu_i\geq0$, $\sum_i\mu_i=k$, and $\|\mathbf{u}_i\|_2=1$. Then $\bm{B}=\sum_i(\mu_i/k)\,k\mathbf{u}_i\mathbf{u}_i'$ is a convex combination of rank-one matrices, and convexity gives
\[
F(\bm{B})\leq\sum_i\frac{\mu_i}{k}F(k\mathbf{u}_i\mathbf{u}_i')\leq\max_{\|\mathbf{v}\|_2=1}F(k\mathbf{v}\mathbf{v}').
\]
For a rank-one matrix, Sherman--Morrison gives
\[
F(k\mathbf{v}\mathbf{v}')=\operatorname{tr}(\bm{W}_t)-\frac{k\,\mathbf{v}'\bm{W}_t^2\mathbf{v}}{1+k\,\mathbf{v}'\bm{W}_t\mathbf{v}},
\]
and the argument of the one-step comparison, with vertex value $k/\big(\lambda_{i,t}(\lambda_{i,t}+k)\big)$, strictly decreasing in $\lambda_{i,t}$, shows that the subtracted term is minimized at $\mathbf{v}=\mathbf{v}^N_t$. Hence $F(\bm{B})\leq F\big(k\mathbf{v}^N_t(\mathbf{v}^N_t)'\big)$ for every sequence, and the bound is attained by consuming $\mathbf{v}^N_t$ in each of the $k$ periods. By Lemma~\ref{lemma:add}, $\mathbf{v}^N_t$ also remains the leading eigenvector along this sequence, so that $\lambda^{\max}_{t+k}=\lambda^{\max}_t+k$.

\medskip
\noindent Both optimal strategies depend only on the spectral decomposition of $\bm{Z}_t$ and require no knowledge of true or estimated preferences. This is the sense in which both strategies are robust.
\hfill $\blacksquare$

\subsection*{Proof of Proposition~\ref{prop:mono_neutral}}
With $\bm{\beta}_m=\bm{\gamma}$, every product has margin $\alpha$. The profit from product $\mathbf{x}$ is therefore $\Pi^*\big(\alpha,s(\mathbf{x})\big)$, and products differ only in their dispersion.

We first determine the range of dispersion across products. Since $\sigma>0$ and $(\mathbf{x}'\bm{W}_0\mathbf{x})^2/(1+\mathbf{x}'\bm{W}_0\mathbf{x})$ is strictly increasing in $\mathbf{x}'\bm{W}_0\mathbf{x}>0$, the dispersion $s(\mathbf{x})$ is strictly increasing in $\mathbf{x}'\bm{W}_0\mathbf{x}$. By the Rayleigh--Ritz theorem, over unit vectors $\mathbf{x}'\bm{W}_0\mathbf{x}$ ranges from $1/\lambda_1$ to $1/\lambda_n$, and, since $\lambda_1$ and $\lambda_n$ are simple, it is minimized only at $\pm\mathbf{v}^N$ and maximized only at $\pm\mathbf{v}^C$. Every product thus has dispersion between $s(\mathbf{v}^N)$ and $s(\mathbf{v}^C)$, and $s(\mathbf{v}^N)<s(\mathbf{v}^C)$ because $\lambda_1>\lambda_n$.

We next show that profit is maximized at one of these two extremes. The index $z^*$ solves $z+\Phi(z)/\phi(z)=\alpha/s$, whose left-hand side is strictly increasing in $z$ and equals $\sqrt{\pi/2}$ at $z=0$. Hence $z^*$ is strictly increasing in $\alpha/s$, and $z^*>0$ if and only if $\alpha/s>\sqrt{\pi/2}$. By~\eqref{eq:mono_envelope}, the derivative of profit with respect to $s$ has the sign of $-z^*$. If $\alpha\le0$, then $z^*<0$ for every $s$, and profit is strictly increasing in $s$. If $\alpha>0$, then $z^*$ is strictly decreasing in $s$ and changes sign at most once, from positive to negative, so profit is first strictly decreasing and then strictly increasing in $s$. In both cases, over $\big[s(\mathbf{v}^N),s(\mathbf{v}^C)\big]$, profit is maximized only at an endpoint, and every interior value lies strictly below the larger endpoint value.

We then find the category value at which the two extremes yield equal profit. Let $D(\alpha):=\Pi^*\big(\alpha,s(\mathbf{v}^N)\big)-\Pi^*\big(\alpha,s(\mathbf{v}^C)\big)$, which is continuous in $\alpha$. If $\alpha\le\sqrt{\pi/2}\,s(\mathbf{v}^N)$, then $\alpha/s\le\sqrt{\pi/2}$ over the whole interval, with equality at most at its lower end, so profit is strictly increasing in $s$ and $D(\alpha)<0$. Symmetrically, if $\alpha\ge\sqrt{\pi/2}\,s(\mathbf{v}^C)$, profit is strictly decreasing in $s$ and $D(\alpha)>0$. In between, $\alpha>0$ and $\alpha/s(\mathbf{v}^N)>\alpha/s(\mathbf{v}^C)$. By~\eqref{eq:mono_envelope}, $D'(\alpha)$ equals $\Phi(z^*)$ evaluated at $s(\mathbf{v}^N)$ minus $\Phi(z^*)$ evaluated at $s(\mathbf{v}^C)$, which is positive because $z^*$ is strictly increasing in $\alpha/s$. Hence $D$ has a unique zero $\bar\alpha\in\big(\sqrt{\pi/2}\,s(\mathbf{v}^N),\sqrt{\pi/2}\,s(\mathbf{v}^C)\big)$, with $D<0$ below it and $D>0$ above it. In particular, $\bar\alpha>0$.

Finally, we characterize the optimal product and the market served. If $\alpha>\bar\alpha$, then $D(\alpha)>0$, and every product with $s(\mathbf{x})>s(\mathbf{v}^N)$ earns strictly less than $\mathbf{v}^N$. Every optimal product therefore minimizes $\mathbf{x}'\bm{W}_0\mathbf{x}$, so it is $\pm\mathbf{v}^N$. Moreover, $\alpha>\sqrt{\pi/2}\,s(\mathbf{v}^N)$, so $z^*>0$ and the monopolist serves a mass market. If $\alpha<\bar\alpha$, then $D(\alpha)<0$, and every product with $s(\mathbf{x})<s(\mathbf{v}^C)$ earns strictly less than $\mathbf{v}^C$. Every optimal product therefore maximizes $\mathbf{x}'\bm{W}_0\mathbf{x}$, so it is $\pm\mathbf{v}^C$. Moreover, $\alpha<\sqrt{\pi/2}\,s(\mathbf{v}^C)$, so $z^*<0$ and the monopolist serves a niche market.

\hfill $\blacksquare$
\subsection*{Proof of Proposition~\ref{prop:mono_general}}
Recall that $m(\mathbf{x})=\alpha+\mathbf{x}'(\bm{\beta}_m-\bm{\gamma})$ and $\mathbf{x}^M=(\bm{\beta}_m-\bm{\gamma})/\|\bm{\beta}_m-\bm{\gamma}\|_2$, and denote by $z^*$ the index at an optimal product $\mathbf{x}^*$.

We first show that the monopolist serves a mass market when $\alpha$ is high enough and a niche market when it is low enough. By the Cauchy--Schwarz inequality, every product satisfies $\alpha-\|\bm{\beta}_m-\bm{\gamma}\|_2\le m(\mathbf{x})\le\alpha+\|\bm{\beta}_m-\bm{\gamma}\|_2$, and, by the Rayleigh--Ritz theorem, $s(\mathbf{v}^N)\le s(\mathbf{x})\le s(\mathbf{v}^C)$. Since $z+\Phi(z)/\phi(z)$ is strictly increasing and equals $\sqrt{\pi/2}$ at $z=0$, the monopolist serves a mass market with $\mathbf{x}$ if and only if $m(\mathbf{x})>\sqrt{\pi/2}\,s(\mathbf{x})$, and a niche market if and only if $m(\mathbf{x})<\sqrt{\pi/2}\,s(\mathbf{x})$. Let
\[
\alpha^M:=\|\bm{\beta}_m-\bm{\gamma}\|_2+\sqrt{\pi/2}\;s(\mathbf{v}^C),
\qquad
\alpha^N:=-\|\bm{\beta}_m-\bm{\gamma}\|_2+\sqrt{\pi/2}\;s(\mathbf{v}^N).
\]
If $\alpha>\alpha^M$, then for every product
\[
m(\mathbf{x})\ge\alpha-\|\bm{\beta}_m-\bm{\gamma}\|_2>\sqrt{\pi/2}\;s(\mathbf{v}^C)\ge\sqrt{\pi/2}\;s(\mathbf{x}),
\]
so $z^*>0$. If $\alpha<\alpha^N$, then for every product
\[
m(\mathbf{x})\le\alpha+\|\bm{\beta}_m-\bm{\gamma}\|_2<\sqrt{\pi/2}\;s(\mathbf{v}^N)\le\sqrt{\pi/2}\;s(\mathbf{x}),
\]
so $z^*<0$.

We next show that the optimal product maximizes margin net of a penalty on dispersion. For given margin $m$ and dispersion $s$, every price corresponds to a value of $z$, with markup $m-sz$, so that $\Pi^*(m,s)=\max_z(m-sz)\Phi(z)$. As a maximum of functions that are linear in $(m,s)$, $\Pi^*$ is convex, and by~\eqref{eq:mono_envelope} its gradient at $\big(m(\mathbf{x}^*),s(\mathbf{x}^*)\big)$ is $\Phi(z^*)\,(1,-z^*)$. A convex function lies above its tangent plane, so for every product $\mathbf{x}$,
\[
\Pi^*\big(m(\mathbf{x}),s(\mathbf{x})\big)\ge\Pi^*\big(m(\mathbf{x}^*),s(\mathbf{x}^*)\big)+\Phi(z^*)\Big[\big(m(\mathbf{x})-z^*s(\mathbf{x})\big)-\big(m(\mathbf{x}^*)-z^*s(\mathbf{x}^*)\big)\Big].
\]
Since $\mathbf{x}^*$ is optimal, the left-hand side is at most $\Pi^*\big(m(\mathbf{x}^*),s(\mathbf{x}^*)\big)$, and since $\Phi(z^*)>0$, it follows that
\begin{equation}\label{eq:mono_tangent}
m(\mathbf{x}^*)-z^*s(\mathbf{x}^*)\ge m(\mathbf{x})-z^*s(\mathbf{x})\qquad\text{for every product }\mathbf{x}.
\end{equation}

\noindent\emph{Part (i).} Consider $\alpha_2>\alpha_1$ and let $(\mathbf{x}_1,z_1)$ and $(\mathbf{x}_2,z_2)$ be corresponding optimal products and pricing indices. Recall that the monopolist solves
\[
\max_{\|\mathbf{x}\|_2=1,\,z}\left[\alpha+\mathbf{x}'(\bm{\beta}_m-\bm{\gamma})-zs(\mathbf{x})\right]\Phi(z).
\]
Adding the two optimality inequalities gives
\[
(\alpha_2-\alpha_1)\big[\Phi(z_2)-\Phi(z_1)\big]\geq 0,
\]
so $z_2\geq z_1$. Equality would imply that $(\mathbf{x}_1,z_1)$ is optimal at both values of $\alpha$, contradicting the fact that, for any fixed product, the optimal pricing index is strictly increasing in $\alpha$. Hence $z_2>z_1$, and the monopolist serves a strictly larger expected share of consumers.

Applying~\eqref{eq:mono_tangent} to the two optimal products and adding the resulting inequalities yields
\[
(z_2-z_1)\big[s(\mathbf{x}_1)-s(\mathbf{x}_2)\big]\geq 0,
\]
so $s(\mathbf{x}_2)\leq s(\mathbf{x}_1)$. Suppose equality holds. Then both inequalities must hold with equality, so $\mathbf{x}_1$ maximizes $\mathbf{x}'(\bm{\beta}_m-\bm{\gamma})-zs(\mathbf{x})$ over unit vectors for both $z=z_1$ and $z=z_2$. The corresponding first-order conditions give
\[
\bm{\beta}_m-\bm{\gamma}=\nu_k\mathbf{x}_1+z_k\nabla s(\mathbf{x}_1),\qquad k=1,2.
\]
Subtracting these conditions yields
\[
(z_2-z_1)\nabla s(\mathbf{x}_1)=(\nu_1-\nu_2)\mathbf{x}_1.
\]
Since $z_2>z_1$ and, as shown in~\eqref{eq:grad_s} below, $\nabla s(\mathbf{x}_1)$ is a positive multiple of $\bm{W}_0\mathbf{x}_1$, it follows that $\mathbf{x}_1$ is an eigenvector of $\bm{Z}_0$. The first-order conditions then imply that $\bm{\beta}_m-\bm{\gamma}$ is also an eigenvector of $\bm{Z}_0$, a contradiction. Hence $s(\mathbf{x}_2)<s(\mathbf{x}_1)$.

\medskip
\noindent\emph{Part (ii).} Let $\bar\alpha:=\inf\{\alpha:\text{some optimal product has }z^*>0\}$. By the first step, $\alpha^N\le\bar\alpha\le\alpha^M$. By part (i), every optimal index at a higher $\alpha$ is strictly larger than every optimal index at a lower one. If $\alpha>\bar\alpha$, some $\alpha'<\alpha$ has an optimal product with a positive index, so every optimal product at $\alpha$ has $z^*>0$, and the monopolist serves a mass market. If $\alpha<\bar\alpha$, no optimal product at $\alpha''\in(\alpha,\bar\alpha)$ has a positive index, so every optimal product at $\alpha$ has $z^*<0$, and the monopolist serves a niche market. No other value has this property, so $\bar\alpha$ is unique. In particular, $z^*\neq0$ whenever $\alpha\neq\bar\alpha$, which we assume from now on.

We now show that the optimal product is neither $\pm\mathbf{x}^M$ nor an eigenvector of $\bm{Z}_0$. Differentiating $s(\mathbf{x})^2=\sigma_m^2+\sigma^2(\mathbf{x}'\bm{W}_0\mathbf{x})^2/(1+\mathbf{x}'\bm{W}_0\mathbf{x})$ shows that
\begin{equation}\label{eq:grad_s}
\nabla s(\mathbf{x})=\frac{\sigma^2}{s(\mathbf{x})}\Big(1-\big(1+\mathbf{x}'\bm{W}_0\mathbf{x}\big)^{-2}\Big)\,\bm{W}_0\mathbf{x},
\end{equation}
a positive multiple of $\bm{W}_0\mathbf{x}$, because $\sigma>0$ and $\mathbf{x}'\bm{W}_0\mathbf{x}>0$. By~\eqref{eq:mono_tangent}, $\mathbf{x}^*$ maximizes $\mathbf{x}'(\bm{\beta}_m-\bm{\gamma})-z^*s(\mathbf{x})$ over unit vectors, so the Lagrange condition gives
\begin{equation}\label{eq:foc_general}
\bm{\beta}_m-\bm{\gamma}=\nu\,\mathbf{x}^*+\mu\,\bm{W}_0\mathbf{x}^*
\end{equation}
for some $\nu\in\mathbb{R}$, where $\mu$ equals $z^*$ times a positive number and is therefore nonzero. If $\mathbf{x}^*$ were an eigenvector of $\bm{Z}_0$, and hence of $\bm{W}_0$, the right-hand side would be proportional to $\mathbf{x}^*$, so the nonzero vector $\bm{\beta}_m-\bm{\gamma}$ would be an eigenvector of $\bm{Z}_0$. If $\mathbf{x}^*=\pm\mathbf{x}^M$, the equation would make $\bm{W}_0(\bm{\beta}_m-\bm{\gamma})$ proportional to $\bm{\beta}_m-\bm{\gamma}$, so again $\bm{\beta}_m-\bm{\gamma}$ would be an eigenvector of $\bm{Z}_0$. Both contradict the assumption. Two consequences follow. First, since $\mathbf{x}^M$ is the unique maximizer of $\mathbf{x}'(\bm{\beta}_m-\bm{\gamma})$ over unit vectors, $m(\mathbf{x}^*)<m(\mathbf{x}^M)$. Second, since $s$ is strictly increasing in $\mathbf{x}'\bm{W}_0\mathbf{x}$ and, by the Rayleigh--Ritz theorem and the simplicity of $\lambda_1$ and $\lambda_n$, $\mathbf{x}'\bm{W}_0\mathbf{x}$ is minimized over unit vectors only at $\pm\mathbf{v}^N$ and maximized only at $\pm\mathbf{v}^C$, we have $s(\mathbf{v}^N)<s(\mathbf{x}^*)<s(\mathbf{v}^C)$.

Finally, applying~\eqref{eq:mono_tangent} to $\mathbf{x}=\mathbf{x}^M$ gives
\[
z^*\big(s(\mathbf{x}^M)-s(\mathbf{x}^*)\big)\ge m(\mathbf{x}^M)-m(\mathbf{x}^*)>0,
\]
so $s(\mathbf{x}^*)<s(\mathbf{x}^M)$ in a mass market and $s(\mathbf{x}^*)>s(\mathbf{x}^M)$ in a niche market, which completes the proof of part (ii).

\medskip
\noindent\emph{Part (iii).} Let $\mathbf{v}_1=\mathbf{v}^N,\dots,\mathbf{v}_n=\mathbf{v}^C$ be orthonormal eigenvectors of $\bm{Z}_0$ associated with $\lambda_1,\dots,\lambda_n$. Since they form an orthonormal basis, $\mathbf{x}^*=\sum_k(\mathbf{v}_k'\mathbf{x}^*)\,\mathbf{v}_k$, and since $\bm{W}_0$ has the same eigenvectors with eigenvalues $1/\lambda_k$,
\[
\sum_{k=1}^n(\mathbf{v}_k'\mathbf{x}^*)^2=\|\mathbf{x}^*\|_2^2=1
\qquad\text{and}\qquad
\mathbf{x}^{*\prime}\bm{W}_0\mathbf{x}^*=\sum_{k=1}^n\frac{(\mathbf{v}_k'\mathbf{x}^*)^2}{\lambda_k}.
\]
The derivative of $s$ with respect to $\mathbf{x}'\bm{W}_0\mathbf{x}$ equals $\frac{\sigma^2}{2s}\big(1-(1+\mathbf{x}'\bm{W}_0\mathbf{x})^{-2}\big)$. Over the range $[1/\lambda_1,1/\lambda_n]$ of $\mathbf{x}'\bm{W}_0\mathbf{x}$, the second factor is smallest at $1/\lambda_1$ and $s\le s(\mathbf{v}^C)$, so this derivative is at least
\[
\delta:=\frac{\sigma^2(1+2\lambda_1)}{2\,s(\mathbf{v}^C)\,(1+\lambda_1)^2}>0.
\]

\emph{Mass market.} Let $\alpha>\bar\alpha$, so that $z^*>0$, and choose the sign of $\mathbf{v}\in\{\mathbf{v}^N,-\mathbf{v}^N\}$ so that $\mathbf{v}'\mathbf{x}^*\ge0$. Then $\operatorname{dist}(\mathbf{x}^*,\mathbf{v}^N)=\|\mathbf{x}^*-\mathbf{v}\|_2$ and, since $0\le\mathbf{v}'\mathbf{x}^*\le1$,
\[
\|\mathbf{x}^*-\mathbf{v}\|_2^2=2\big(1-\mathbf{v}'\mathbf{x}^*\big)\le2\big(1-(\mathbf{v}'\mathbf{x}^*)^2\big).
\]
By~\eqref{eq:mono_tangent} applied to $\mathbf{v}$ and the Cauchy--Schwarz inequality,
\[
z^*\big(s(\mathbf{x}^*)-s(\mathbf{v}^N)\big)\le(\mathbf{x}^*-\mathbf{v})'(\bm{\beta}_m-\bm{\gamma})\le\|\bm{\beta}_m-\bm{\gamma}\|_2\,\|\mathbf{x}^*-\mathbf{v}\|_2.
\]
By the mean value theorem, the decomposition above and $(\mathbf{v}_1'\mathbf{x}^*)^2=(\mathbf{v}'\mathbf{x}^*)^2$,
\[
s(\mathbf{x}^*)-s(\mathbf{v}^N)\ge\delta\sum_{k=2}^n(\mathbf{v}_k'\mathbf{x}^*)^2\Big(\frac{1}{\lambda_k}-\frac{1}{\lambda_1}\Big)\ge\delta\Big(\frac{1}{\lambda_2}-\frac{1}{\lambda_1}\Big)\big(1-(\mathbf{v}'\mathbf{x}^*)^2\big)\ge\frac{\delta}{2}\Big(\frac{1}{\lambda_2}-\frac{1}{\lambda_1}\Big)\|\mathbf{x}^*-\mathbf{v}\|_2^2.
\]
Combining the last two displays and dividing by $\|\mathbf{x}^*-\mathbf{v}\|_2$, which is positive by part (ii), yields
\[
\operatorname{dist}(\mathbf{x}^*,\mathbf{v}^N)\le\frac{2}{\delta z^*}\,\frac{\|\bm{\beta}_m-\bm{\gamma}\|_2}{1/\lambda_2-1/\lambda_1}
\le K^N\,\frac{\|\bm{\beta}_m-\bm{\gamma}\|_2}{1/\lambda_2-1/\lambda_1},
\qquad K^N:=\frac{2}{\delta\,\underline z},
\]
where $\underline z>0$ is the smallest index among the optimal products at $\alpha$. It exists because the set of optimal products is compact and the index is continuous in the product. By part (i), $\underline z$ is strictly increasing in $\alpha$, so $K^N$ is decreasing in $\alpha$.

\emph{Niche market.} Let $\alpha<\bar\alpha$, so that $z^*<0$, and choose the sign of $\mathbf{v}\in\{\mathbf{v}^C,-\mathbf{v}^C\}$ so that $\mathbf{v}'\mathbf{x}^*\ge0$. As before, $\operatorname{dist}(\mathbf{x}^*,\mathbf{v}^C)=\|\mathbf{x}^*-\mathbf{v}\|_2$ and $\|\mathbf{x}^*-\mathbf{v}\|_2^2\le2\big(1-(\mathbf{v}'\mathbf{x}^*)^2\big)$. By~\eqref{eq:mono_tangent} applied to $\mathbf{v}$ and the Cauchy--Schwarz inequality,
\[
|z^*|\big(s(\mathbf{v}^C)-s(\mathbf{x}^*)\big)\le(\mathbf{x}^*-\mathbf{v})'(\bm{\beta}_m-\bm{\gamma})\le\|\bm{\beta}_m-\bm{\gamma}\|_2\,\|\mathbf{x}^*-\mathbf{v}\|_2,
\]
and, by the mean value theorem and $(\mathbf{v}_n'\mathbf{x}^*)^2=(\mathbf{v}'\mathbf{x}^*)^2$,
\[
s(\mathbf{v}^C)-s(\mathbf{x}^*)\ge\delta\sum_{k=1}^{n-1}(\mathbf{v}_k'\mathbf{x}^*)^2\Big(\frac{1}{\lambda_n}-\frac{1}{\lambda_k}\Big)\ge\delta\Big(\frac{1}{\lambda_n}-\frac{1}{\lambda_{n-1}}\Big)\big(1-(\mathbf{v}'\mathbf{x}^*)^2\big)\ge\frac{\delta}{2}\Big(\frac{1}{\lambda_n}-\frac{1}{\lambda_{n-1}}\Big)\|\mathbf{x}^*-\mathbf{v}\|_2^2.
\]
Combining the last two displays as before yields
\[
\operatorname{dist}(\mathbf{x}^*,\mathbf{v}^C)\le K^C\,\frac{\|\bm{\beta}_m-\bm{\gamma}\|_2}{1/\lambda_n-1/\lambda_{n-1}},
\qquad K^C:=\frac{2}{\delta\,|\bar z|},
\]
where $\bar z<0$ is the largest index among the optimal products at $\alpha$. By part (i), $\bar z$ is strictly increasing in $\alpha$, so $|\bar z|$ is decreasing and $K^C$ is increasing in $\alpha$.
\hfill $\blacksquare$

\subsection*{Proof of Corollary~\ref{cor:discovery}}
Let $\mathbf{d}:=\bm{\beta}_m-\bm{\gamma}$ and let $w_i:=1/\lambda_i$, so that $w_1\leq\cdots\leq w_n$ are the eigenvalues of $\bm{W}_0$, with corresponding orthonormal eigenvectors $\mathbf{v}_1,\ldots,\mathbf{v}_n$. Write $x_i=\mathbf{v}_i'\mathbf{x}$ and $d_i=\mathbf{v}_i'\mathbf{d}$. As in~\eqref{eq:foc_general}, every optimal product satisfies
\[
\mathbf{d}=(\nu\bm{I}+\mu\bm{W}_0)\mathbf{x},
\]
where $\mu$ has the sign of the index $z^*$ at the corresponding optimum, and $\mu=0$ if $z^*=0$. The maximum-margin product $\mathbf{x}^M$ satisfies the same condition with $\nu=\|\mathbf{d}\|_2$ and $\mu=0$.

We first show that $\nu+\mu w_i\geq 0$ for every $i$. This is immediate for $\mathbf{x}^M$, so consider an optimal product. If $x_i\neq 0$, then $d_i=(\nu+\mu w_i)x_i$, and the claim follows from $d_ix_i\geq 0$: otherwise, reversing the sign of the coordinate $x_i$ would leave dispersion unchanged and increase the expected margin. If $x_i=0$, the direction $\mathbf{v}_i$ is tangent to the unit sphere at $\mathbf{x}$. Since $\mathbf{v}_i'\bm{W}_0\mathbf{x}=w_ix_i=0$, the second derivative of $z^*s$ along $\mathbf{v}_i$ equals $\mu w_i$, so the second-order necessary condition for maximizing $\mathbf{d}'\mathbf{x}-z^*s(\mathbf{x})$ over unit vectors gives $-\nu-\mu w_i\leq 0$.

Consider any two such products $\mathbf{x}_1$ and $\mathbf{x}_2$, with corresponding multipliers $(\nu_1,\mu_1)$ and $(\nu_2,\mu_2)$, and suppose that
\[
t_2:=\mathbf{x}_2'\bm{W}_0\mathbf{x}_2<\mathbf{x}_1'\bm{W}_0\mathbf{x}_1=:t_1.
\]
Define the probability weights
\[
\theta_{ki}:=\frac{(1+w_i)x_{ki}^2}{1+t_k},\qquad k=1,2,
\]
where $x_{ki}=\mathbf{v}_i'\mathbf{x}_k$. By the first-order conditions,
\[
\sqrt{1+t_k}\,(\nu_k+\mu_k w_i)\sqrt{\theta_{ki}}=\sqrt{1+w_i}\,|d_i|.
\]
We show that the difference $\theta_{2i}-\theta_{1i}$ changes sign at most once as $w_i$ increases. Whenever $d_i\neq 0$, both coefficients $\nu_k+\mu_kw_i$ are positive, and the sign of the difference is opposite to that of
\[
\sqrt{1+t_2}\,(\nu_2+\mu_2w_i)-\sqrt{1+t_1}\,(\nu_1+\mu_1w_i),
\]
which is affine in $w_i$. If $d_i=0$, a positive weight requires the corresponding coefficient to vanish. Since this coefficient is affine, nonnegative at every eigenvalue and, given $\mathbf{d}\neq\mathbf{0}$, not zero at all of them, it can vanish only at an extreme eigenvalue, $w_1$ or $w_n$, each of which is simple. If only one coefficient vanishes there, the same sign comparison holds whenever the weights differ. If both vanish at the same extreme eigenvalue, the two affine functions are proportional, so the weights are proportional at all other eigenvalues. Since both sets of weights sum to one, the difference then has one sign at all other eigenvalues and the opposite sign at the extreme one, so again it changes sign at most once.

Moreover,
\[
\sum_i\frac{\theta_{2i}}{1+w_i}=\frac{1}{1+t_2}>\frac{1}{1+t_1}=\sum_i\frac{\theta_{1i}}{1+w_i}.
\]
Since $1/(1+w_i)$ is strictly decreasing in $w_i$, the difference $\theta_{2i}-\theta_{1i}$ must change sign exactly once, from positive to negative. Hence the distribution of eigenvalues under $\bm{\theta}_1$ strictly first-order stochastically dominates that under $\bm{\theta}_2$.

Recall from the proof of Proposition~\ref{prop:robust} that the reduction in the MSE of estimated preferences is
\[
\sigma^2\,\frac{\mathbf{x}_k'\bm{W}_0^2\mathbf{x}_k}{1+\mathbf{x}_k'\bm{W}_0\mathbf{x}_k}=\sigma^2\sum_i\theta_{ki}\,\frac{w_i^2}{1+w_i}.
\]
Since $w^2/(1+w)$ is strictly increasing for $w>0$, the reduction in the MSE is strictly smaller under $\mathbf{x}_2$ than under $\mathbf{x}_1$.

Finally, recall that $s(\mathbf{x})$ is strictly increasing in $\mathbf{x}'\bm{W}_0\mathbf{x}$. By part (i) of Proposition~\ref{prop:mono_general}, a higher $\alpha$ lowers $s(\mathbf{x}^*)$, so overall preference discovery strictly decreases with $\alpha$. By part (ii), $s(\mathbf{x}^*)<s(\mathbf{x}^M)$ if $\alpha>\bar\alpha$ and $s(\mathbf{x}^*)>s(\mathbf{x}^M)$ if $\alpha<\bar\alpha$, so overall preference discovery is lower than under $\mathbf{x}^M$ in the first case and higher in the second.
\hfill $\blacksquare$

\subsection*{Proof of Proposition~\ref{prop:mono_info}}

The bias shifts the mean of each consumer's surprise by $-\mathbf{x}'\Delta\bm{\beta}$ without changing its variance. By Proposition~\ref{prop:1}, it therefore lowers the mean valuation after the trial by the bias correction in~\eqref{eq:mono_margin_error} and leaves the dispersion $s(\mathbf{x})$ unchanged. Demand has the same form as without the bias, with margin $m(\mathbf{x})$, and the pricing results apply: profit is $\Pi^*$, with $\partial\Pi^*/\partial m=\Phi(z^*)$ and $\partial\Pi^*/\partial s=-z^*\Phi(z^*)$ by~\eqref{eq:mono_envelope}. Since profit is continuous on the unit sphere, which is compact, an optimal product exists.

\medskip
\noindent\emph{Part (i).} We first show that, at any product $\mathbf{x}$, a marginal increase in $t:=\mathbf{x}'\bm{W}_0\mathbf{x}$, holding the margin advantage $\mathbf{x}'(\bm{\beta}_m-\bm{\gamma})$ and the bias $\mathbf{x}'\Delta\bm{\beta}$ fixed, raises optimized profit if and only if
\begin{equation}\label{eq:mono_info_learning}
\mathbf{x}'\Delta\bm{\beta}<-\frac{\sigma^2z^*(\mathbf{x})}{2\,s(\mathbf{x})}\;t\,(2+t),
\end{equation}
and lowers it if and only if the reverse strict inequality holds. Profit is optimized over the price, so by~\eqref{eq:mono_envelope} the price adjustment has no first-order effect. By~\eqref{eq:mono_margin_error}, $\partial m/\partial t=-\mathbf{x}'\Delta\bm{\beta}/(1+t)^2$, and $s^2=\sigma_m^2+\sigma^2t^2/(1+t)$ gives $\partial s/\partial t=\sigma^2t(2+t)/\big(2s(1+t)^2\big)$. Hence
\[
\frac{\partial\Pi^*}{\partial t}=\Phi(z^*)\Big(\frac{\partial m}{\partial t}-z^*\frac{\partial s}{\partial t}\Big)
=-\frac{\Phi(z^*)}{(1+t)^2}\Big(\mathbf{x}'\Delta\bm{\beta}+\frac{\sigma^2z^*}{2s}\,t\,(2+t)\Big),
\]
which, since $\Phi(z^*)>0$, proves the claim.

In a mass market, $z^*>0$, the right-hand side of~\eqref{eq:mono_info_learning} is negative, so greater informativeness raises profit only if $\mathbf{x}'\Delta\bm{\beta}<0$, that is, only if consumers undervalue the product. In a niche market, $z^*<0$, the right-hand side is positive, so greater informativeness lowers profit only if $\mathbf{x}'\Delta\bm{\beta}>0$, that is, only if consumers overvalue the product. Both cases occur. Since $\alpha$ affects~\eqref{eq:mono_info_learning} only through $z^*(\mathbf{x})$, which is continuous in $\alpha$ and takes every real value, the right-hand side can be made arbitrarily close to zero in either type of market. Hence, for any product that consumers undervalue, greater informativeness raises profit in some mass markets, and for any product that they overvalue, it lowers profit in some niche markets.

\medskip
\noindent\emph{Part (ii).} We first show that every optimal product $\mathbf{x}^*$ satisfies
\begin{equation}\label{eq:mono_info_margin}
\frac{\mathbf{x}^{*\prime}\bm{W}_0\mathbf{x}^*}{1+\mathbf{x}^{*\prime}\bm{W}_0\mathbf{x}^*}\;\mathbf{x}^{*\prime}\Delta\bm{\beta}\;\le\;\mathbf{x}^{*\prime}(\bm{\beta}_m-\bm{\gamma}).
\end{equation}
The product $-\mathbf{x}^*$ is feasible and equally informative, $(-\mathbf{x}^*)'\bm{W}_0(-\mathbf{x}^*)=\mathbf{x}^{*\prime}\bm{W}_0\mathbf{x}^*$, so it has the same dispersion as $\mathbf{x}^*$ and its trial corrects the same share of the bias. By~\eqref{eq:mono_margin_error},
\[
m(\mathbf{x}^*)-m(-\mathbf{x}^*)=2\bigg(\mathbf{x}^{*\prime}(\bm{\beta}_m-\bm{\gamma})-\frac{\mathbf{x}^{*\prime}\bm{W}_0\mathbf{x}^*}{1+\mathbf{x}^{*\prime}\bm{W}_0\mathbf{x}^*}\,\mathbf{x}^{*\prime}\Delta\bm{\beta}\bigg).
\]
If this difference were negative, then, since profit is strictly increasing in the margin, $-\mathbf{x}^*$ would earn strictly higher profit than $\mathbf{x}^*$, contradicting optimality. Hence~\eqref{eq:mono_info_margin} holds.

If margins are neutral at average tastes, $\bm{\beta}_m-\bm{\gamma}=\Delta\bm{\beta}$, and~\eqref{eq:mono_info_margin} becomes $\mathbf{x}^{*\prime}\Delta\bm{\beta}/(1+\mathbf{x}^{*\prime}\bm{W}_0\mathbf{x}^*)\ge0$. Hence $\mathbf{x}^{*\prime}\Delta\bm{\beta}\ge0$: consumers do not, on average, undervalue the optimal product. If margins are neutral at estimates, $\bm{\beta}_m=\bm{\gamma}$, the right-hand side of~\eqref{eq:mono_info_margin} is zero. Since the share of the bias corrected by the trial is strictly positive, $\mathbf{x}^{*\prime}\Delta\bm{\beta}\le0$: consumers do not, on average, overvalue it.
\hfill $\blacksquare$

\subsection*{Proof of Proposition~\ref{prop:mono_welfare}}

\emph{Preliminaries.} Write $R(z):=\Phi(z)/\phi(z)$. Since the derivative of $z\Phi(z)+\phi(z)$ is $\Phi(z)>0$ and $z\Phi(z)+\phi(z)\to0$ as $z\to-\infty$, we have $1+zR(z)>0$, so $R'(z)=1+zR(z)>0$. The optimal index solves $z^*+R(z^*)=m/s$, so it depends on the margin and the dispersion only through $r:=m/s$, with $\mathrm{d}z^*/\mathrm{d}r=1/\big(2+z^*R(z^*)\big)>0$. Below we write $z$ for $z^*$ and $R$ for $R(z^*)$. Consumer surplus is $s(z\Phi+\phi)$ and total surplus, adding profit $(m-sz)\Phi$, is $m\Phi+s\phi$. Since $\partial r/\partial m=1/s$ and $\partial r/\partial s=-r/s$, and using $z\Phi+\phi=\phi(1+zR)$, $\Phi=\phi R$ and $r=z+R$,
\[
\frac{\partial CS}{\partial m}=\frac{\Phi(z)}{2+zR},\qquad
\frac{\partial CS}{\partial s}=\frac{\phi(z)\big[(1+zR)^2+1-R^2\big]}{2+zR},\qquad
\frac{\partial TS}{\partial s}=\frac{\phi(z)\,(2-R^2)}{2+zR},
\]
while $\partial\Pi^*/\partial m=\Phi(z)$ and $\partial\Pi^*/\partial s=-z\Phi(z)$ by~\eqref{eq:mono_envelope}.

(a) \emph{Consumer surplus is strictly increasing in the margin and in the dispersion.} The first derivative is positive. The sign of the second is that of $G(z):=\big(z\Phi(z)+\phi(z)\big)^2+\phi(z)^2-\Phi(z)^2$. Using $\phi'(z)=-z\phi(z)$, $G'(z)=2z\big(\Phi(z)^2-\phi(z)^2\big)$. The function $\Phi-\phi$ has derivative $\phi(z)(1+z)$, tends to zero as $z\to-\infty$, and is negative at $z=-1$ and positive at $z=0$, so it has a unique root $z_0\in(-1,0)$, with $\Phi<\phi$ below $z_0$ and $\Phi>\phi$ above. Hence $G$ is increasing on $(-\infty,z_0)$, decreasing on $(z_0,0)$ and increasing on $(0,\infty)$. Since $G(z)\to0$ as $z\to-\infty$, $G>0$ on $(-\infty,z_0]$, and $G\ge G(0)=1/\pi-1/4>0$ on $[z_0,\infty)$.

(b) \emph{If product $\mathbf{x}$ earns at least the profit of product $\mathbf{y}$ and has a strictly higher dispersion, then $CS(\mathbf{x})>CS(\mathbf{y})$.} Along a change in margin and dispersion that keeps profit constant, $\mathrm{d}m/\mathrm{d}s=-(\partial\Pi^*/\partial s)/(\partial\Pi^*/\partial m)=z$, so consumer surplus changes at rate
\[
\frac{\partial CS}{\partial s}+z\,\frac{\partial CS}{\partial m}=\frac{\phi(z)}{2+zR}\Big[(1+zR)(2+zR)-R^2\Big].
\]
The bracket is positive. For $z\ge1$ this is immediate, since $(1+zR)(2+zR)>(zR)^2\ge R^2$. For $z<1$, let $a:=-z>-1$, so that $R$ is the Mills ratio of the standard normal at $a$, $M(a)$; the bracket equals $(a^2-1)M(a)^2-3a\,M(a)+2$, which is positive if $M(a)<4/\big(3a+\sqrt{a^2+8}\big)$, the inequality of \citet{sampford1953}. Profit is continuous and strictly increasing in the margin and takes all positive values, so for each $s$ there is a unique margin $\tilde m(s)$ with $\Pi^*\big(\tilde m(s),s\big)=\Pi^*\big(m(\mathbf{y}),s(\mathbf{y})\big)$, and $\tilde m'(s)=z$. Consumer surplus therefore strictly increases along $\big(\tilde m(s),s\big)$ from $s(\mathbf{y})$ to $s(\mathbf{x})$. Since $\mathbf{x}$ earns at least the profit of $\mathbf{y}$, $m(\mathbf{x})\ge\tilde m\big(s(\mathbf{x})\big)$, and by (a), $CS(\mathbf{x})\ge CS\big(\tilde m(s(\mathbf{x})),s(\mathbf{x})\big)>CS(\mathbf{y})$.

(c) \emph{Total surplus is strictly increasing in the dispersion if $z<\hat z$ and strictly decreasing if $z>\hat z$, where $\hat z\approx0.15$ solves $R(\hat z)=\sqrt2$.} This follows from the sign of $\partial TS/\partial s$, since $R$ is strictly increasing.

\bigskip

\emph{Proof of parts (i) and (ii).} With neutral margins, every product has margin $\alpha$, so consumer surplus depends on the product only through its dispersion, which is minimized by $\mathbf{v}^N$ and maximized by $\mathbf{v}^C$. By (a), $\mathbf{v}^C$ maximizes and $\mathbf{v}^N$ minimizes consumer surplus. By Proposition~\ref{prop:mono_neutral}, the monopolist offers $\mathbf{v}^C$ if $\alpha<\bar\alpha$ and $\mathbf{v}^N$ if $\alpha>\bar\alpha$. With general margins, $m(\mathbf{x}^*)<m(\mathbf{x}^M)$ by Proposition~\ref{prop:mono_general}(ii). In a niche market, $\alpha<\bar\alpha$, the same result gives $s(\mathbf{x}^*)>s(\mathbf{x}^M)$; since $\mathbf{x}^*$ is optimal, it earns at least the profit of $\mathbf{x}^M$, and $CS(\mathbf{x}^*)>CS(\mathbf{x}^M)$ by (b). In a mass market, $\alpha>\bar\alpha$, it gives $s(\mathbf{x}^*)<s(\mathbf{x}^M)$; the optimal product has a lower margin and a lower dispersion, and $CS(\mathbf{x}^*)<CS(\mathbf{x}^M)$ by (a).

\bigskip

\emph{Proof of part (iii).} With general margins in a niche market, $\mathbf{x}^*$ earns at least the profit of $\mathbf{x}^M$ and gives strictly more consumer surplus, so total surplus is strictly higher at $\mathbf{x}^*$. With neutral margins, let $z(s)$ be the optimal index as a function of the dispersion, with margin $\alpha$. If $\alpha\le0$, then $z(s)<z(s)+R\big(z(s)\big)=\alpha/s\le0<\hat z$, so by (c) total surplus is increasing in the dispersion. If $\alpha>0$, then $z(s)$ is strictly decreasing in $s$, so by (c) total surplus is either monotone in the dispersion or first decreasing and then increasing. In both cases it is maximized by $\mathbf{v}^N$ or $\mathbf{v}^C$, and by $\mathbf{v}^C$ if $\alpha\le0$.

We now establish the existence of a unique threshold $\alpha^{TS}>\bar{\alpha}$ at which the two products yield the same total surplus. Let $s_N:=s(\mathbf{v}^N)$ and $s_C:=s(\mathbf{v}^C)$, with $s_N<s_C$. Since the optimal pricing index depends only on the ratio $\alpha/s$, total surplus is homogeneous of degree one in the margin and the dispersion. Hence, for $\alpha>0$,
\[
TS(\alpha,s)=\alpha H(s/\alpha),
\qquad H(q):=TS(1,q).
\]
By (c), $H$ is strictly decreasing for $q<\hat q:=1/(\hat z+\sqrt{2})$ and strictly increasing for $q>\hat q$. Consider the normalized difference
\[
D(\alpha):=
\frac{TS(\alpha,s_C)-TS(\alpha,s_N)}{\alpha}
=H(s_C/\alpha)-H(s_N/\alpha).
\]
If $\alpha\leq s_N/\hat q$, both arguments lie on the increasing branch of $H$, so $D(\alpha)>0$. Similarly, if $\alpha\geq s_C/\hat q$, both arguments lie on the decreasing branch, so $D(\alpha)<0$. For intermediate values,
\[
s_N/\alpha<\hat q<s_C/\alpha,
\]
so, as $\alpha$ increases, $H(s_C/\alpha)$ strictly decreases while $H(s_N/\alpha)$ strictly increases. Hence $D(\alpha)$ is strictly decreasing on this interval. By continuity, there exists a unique
\[
\alpha^{TS}\in
\big(s_N(\hat z+\sqrt{2}),\,
s_C(\hat z+\sqrt{2})\big)
\]
such that $D(\alpha^{TS})=0$. Since $D$ is positive below $\alpha^{TS}$ and negative above it, total surplus is maximized by $\mathbf{v}^C$ if $\alpha<\alpha^{TS}$ and by $\mathbf{v}^N$ if $\alpha>\alpha^{TS}$. Finally, at $\alpha=\bar\alpha$ the two products yield the same profit but consumer surplus is strictly higher under $\mathbf{v}^C$, so $D(\bar\alpha)>0$, and therefore $\alpha^{TS}>\bar\alpha$.

\bigskip

\emph{Proof of part (iv).}
Along the sequence $\mathbf{x}^*,\mathbf{x}^{TS},\mathbf{x}^{CS}$,
profit weakly decreases and consumer surplus weakly increases.
Indeed, $\mathbf{x}^{TS}$ must give consumers
at least as much surplus as $\mathbf{x}^*$ and the monopolist at least
as much profit as $\mathbf{x}^{CS}$, or it would fail to maximize
total surplus. By (b), dispersion cannot decrease.

If two consecutive products had the same dispersion, they would also
have the same margin, since both profit and consumer surplus strictly
increase in $m$ at fixed $s$. Either product would then maximize both
corresponding objectives. Since $TS=\Pi^*+CS$, the differentials of
both $\Pi^*$ and $CS$ would vanish in every direction tangent to the
unit sphere at that product. The envelope derivatives give
$\mathrm{d}m=z\,\mathrm{d}s$, so
\[
 0=\mathrm{d}CS=
 \left(\frac{\partial CS}{\partial s}
       +z\frac{\partial CS}{\partial m}\right)\mathrm{d}s .
\]
The coefficient is strictly positive by (b). Thus
$\mathrm{d}s=\mathrm{d}m=0$ in every tangent direction.
Since $s$ has a strictly positive derivative in
$t:=\mathbf{x}'\bm{W}_0\mathbf{x}$, both $\bm{W}_0\mathbf{x}$ and
$\mathbf{d}:=\bm{\beta}_m-\bm{\gamma}$ must be parallel to $\mathbf{x}$,
contradicting the assumption that $\mathbf{d}$ is not an eigenvector
of $\bm{Z}_0$. This proves the strict ranking of $s$.

To obtain the ranking of $L$, write each objective as $F(m,t)$,
with $F_m>0$. In the eigenbasis used in the proof of
Corollary~\ref{cor:discovery}, the first-order conditions give
\[
 d_i=(\nu+\mu w_i)x_i,\qquad \mu=-2F_t/F_m .
\]
If $x_i\ne0$, reversing its sign leaves $t$ unchanged, so optimality
gives $d_i x_i\ge0$, hence $\nu+\mu w_i\ge0$.
If $x_i=0$, then $d_i=0$. Along
$\mathbf{x}\cos h+\mathbf{v}_i\sin h$, both $m$ and $t$ have zero
first derivative at $h=0$, so the second-order condition gives
\[
 0\ge -F_m\,\mathbf{d}'\mathbf{x}+2F_t(w_i-t)
     =-F_m(\nu+\mu w_i).
\]
Thus $\nu+\mu w_i\ge0$ for every $i$ at each optimum.
The single-crossing argument in the proof of Corollary~\ref{cor:discovery}
applies to each consecutive pair, so $L$ is strictly higher at the
optimum with higher $t$, equivalently higher $s$.
\hfill $\blacksquare$

\subsection*{Proof of Proposition \ref{app:ortho_compl}}
With interaction $\Delta\beta_{ij,t}$, the no-surprise (orthogonality) condition for a two-good bundle is
\[
\Delta\beta_{i,t}x_{i,t+1}+\Delta\beta_{j,t}x_{j,t+1}+\Delta\beta_{ij,t}x_{i,t+1}x_{j,t+1}=0.
\]
Imposing $x_{j,t+1}=1-x_{i,t+1}$ yields the quadratic equation
\[
-\Delta\beta_{ij,t}x_{i,t+1}^2
+(\Delta\beta_{i,t}+\Delta\beta_{ij,t}-\Delta\beta_{j,t})x_{i,t+1}
+\Delta\beta_{j,t}=0,
\]
whose two roots (distinct when $\Delta\beta_{ij,t}\neq 0$) are given by the expression stated in the proposition. Hence, the bundle is orthogonal.

To show that one and only one of them is in the open interval $(0,1)$, define $h(x):=\Delta\beta_{i,t}x+\Delta\beta_{j,t}(1-x)+\Delta\beta_{ij,t}x(1-x)$.
Then $h(0)=\Delta\beta_{j,t}<0$ and $h(1)=\Delta\beta_{i,t}>0$, so by continuity, and by the fact that $h(\cdot)$ is a second order polynomial, there exists a unique
$x^\perp\in(0,1)$ with $h(x^\perp)=0$. \hfill $\blacksquare$

\subsection*{Proof of Proposition \ref{prop:Wzeros_interactions}}

When there are complementarities and goods are proposed in dummies, $\bm{Z} $ has dimension $m+\frac{m(m-1)}{2}$: the $m$ goods and all their possible complementarities.
Consider the case in which a consumer has only tried single goods or single couples.
Call $s_i$ and $c_{ij}$ the number of times it happened.

We can think of $\bm{Z} $ as block matrix.
The top--left $m \times m$ submatrix records occurrences of the goods:
\begin{itemize}
    \item in the diagonal it has the sum $\bm{Z}_{ii} = s_i +\sum_{j \ne i} c_{ij}$
    \item off diagonally it has the occurrences of the couple $\bm{Z}_{ij} =  c_{ij}$
\end{itemize}
The bottom right corner is related to co--occurrence of couples:
\begin{itemize}
    \item it is just diagonal, with  $\bm{Z}_{ij,ij} =  c_{ij}$
\end{itemize}
The remaining two rectangular submatrices are symmetric, and depend on whether the single element is part of the couple or not:
\begin{itemize}
    \item $\bm{Z}_{ij,i}=\bm{Z}_{ij,j}=c_{ij}$
    \item $\bm{Z}_{ij,h}=0$ if $h \ne i,j$
\end{itemize}
We want to show that in the inverse $\bm{W}=\bm{Z}^{-1}$, making the same decomposition in submatrices, the two symmetric rectangular matrices are made of $0$'s for all $\bm{W}_{ij,h}$ such that $h \not \in \{i,j\}$.

The formula for the inverse says that
$\bm{W}_{ij,h}$ is null if and only if the determinant of the corresponding \emph{cofactor} matrix $\bm{C}^{ij,h}$, obtained deleting from $\bm{Z}$ row $ij$ and column $h$, is null.

\bigskip
Since  $h \not \in \{i,j\}$, then:
\begin{itemize}
    \item  row $h$ of $\bm{C}^{ij,h}$ is equal to $c_{hk}$, for $k \ne h$, in the first $m-1$ elements, and $c_{hk}$, for $k \ne h$, in the remaining elements, for the couples where $h$ belongs - so, each $c_{hk}$ appears twice, once in the first $m-1$ elements and once in the remaining elements;
    \item each row $k h$, for $k\ne h$ of $\bm{C}^{ij,h}$ has only element $c_{hk}$ once in the first $m-1$ elements and once in the remaining elements;
    \item so, row $h$ of $\bm{C}^{ij,h}$ is equal to the sum of  rows $k h$, for $k\ne h$ of $\bm{C}^{ij,h}$ (the point is that we can exclude any singular occurrence $s_k$, and column--positions are respected);
    \item hence, $\bm{C}^{ij,h}$ has determinant $0$ and $\bm{W}_{ij,h}=0$.
\end{itemize}

This proves the result. \hfill $\blacksquare$

\subsection*{Proof of Proposition \ref{prop:nolearn}}
    Recall that the consumption surprise at time $t+1$ is defined as
$
\Delta u_{t+1}
:=
u_{t+1}-\mathbb{E}_{\hat{\bm{\beta}}_{t}}[u_{t+1}]
=
\alpha+\mathbf{x}_{t+1}'\bm{\beta}+\varepsilon_{t+1}
-\hat{\alpha}-\mathbf{x}_{t+1}'\hat{\bm{\beta}}_{t},
$
so that
\begin{equation}
\mathbb{E}[\Delta u_{t+1}]
=
-(\hat{\alpha}-\alpha)
-
\mathbf{x}_{t+1}'\Delta\bm{\beta}_t.
   \label{eq:delta_u_expand}
\end{equation}
Hence, the consumer experiences no surprise in expectation, $\mathbb{E}[\Delta u_{t+1}]=0$, if and only if
\begin{equation}
\mathbf{x}_{t+1}'\Delta\bm{\beta}_t
=
-(\hat{\alpha}-\alpha).
\label{eq:zero_surprise_condition}
\end{equation}
This condition defines a hyperplane of bundles that, on expectation, generate zero prediction error.

To characterize the set of bundles that satisfy condition~(\ref{eq:zero_surprise_condition}),
note that any vector $\mathbf{x}_{t+1}\in\mathbb{R}^I$ can be uniquely decomposed into a component parallel to the bias vector $\Delta\bm{\beta}_t$ and a component orthogonal to it.
Formally, by the projection theorem in Euclidean space, there exist scalars $ \xi \in\mathbb{R}$ and a vector $\mathbf{z}$ such that
$$
\mathbf{x}_{t+1} =  \xi \cdot   \Delta\bm{\beta}_t + \mathbf{z},
\qquad
\text{with } \mathbf{z}' \Delta\bm{\beta}_t = 0.
$$
Substituting this orthogonal decomposition into~(\ref{eq:zero_surprise_condition})
and using the property $\Delta\bm{\beta}_t'\Delta\bm{\beta}_t = \|\Delta\bm{\beta}_t\|_2^2$, we obtain
$$
\xi \cdot  \|\Delta\bm{\beta}_t\|_2^2 = -(\hat{\alpha}-\alpha),
$$
from which we get
\begin{equation}
\mathbf{x}_{t+1}
=
-\frac{\hat{\alpha}-\alpha}{\|\Delta\bm{\beta}_t\|_2^2}\,\Delta\bm{\beta}_t
+
\mathbf{z},
\qquad
\mathbf{z}' \Delta\bm{\beta}_t = 0.
\label{eq:x_no_learning}
\end{equation}
Therefore, any bundle of this form yields zero expected surprise.
\\
\\
Also recall that
$$\hat{\bm{\beta}}_{t+1} = \hat{\bm{\beta}}_t + \bm{\omega}_{t+1}\Delta u_{t+1}$$
Taking expectations and using
(\ref{eq:delta_u_expand})--(\ref{eq:x_no_learning}), we get
\[
\mathbb{E}[\hat{\bm{\beta}}_{t+1}]
=
\hat{\bm{\beta}}_t +
\bm{\omega}_{t+1}\mathbb{E}[\Delta u_{t+1}]
=
\hat{\bm{\beta}}_t.
\]
Thus, whenever condition (\ref{eq:x_no_learning}) holds, the consumer’s expected beliefs remain unchanged. Conversely, if
\[
\mathbb{E}[\hat{\bm{\beta}}_{t+1}] = \hat{\bm{\beta}}_{t},
\]
then
\[
\mathbb{E}[\Delta u_{t+1}] = 0,
\]
implying (\ref{eq:zero_surprise_condition}) and therefore (\ref{eq:x_no_learning}).
It follows that the consumer’s expected beliefs remain unchanged if and only if
the bundle $\mathbf{x}_{t+1}$ satisfies (\ref{eq:x_no_learning}).
\hfill $\blacksquare$

\section{Additional analysis on the movies' database}
\label{sec:appendix_movies}

This appendix gathers additional results that complement the analysis of Section~\ref{sec:movies} and could not be included in the main text.
Table \ref{table:top_beta} reports the actors/actresses with the highest estimated $\hat\beta$, computed at the end of time/movie $t=680$. To compute these, we perform an ordinary least squares regression with all the 680 movies in the subsample:
$$
u_t = \alpha + \mathbf{x}_t' \bm{\beta} + \varepsilon_t,
$$
where $\mathbf{x}_t \in \mathbb R^{121}$ is a vector of 0's and 1's, with 1 in position $i$ if the $i$-th actor appears in movie $t = 1, ..., 680$.

\begin{table}[h!]
    \centering
    \begin{tabular}{|c|c|c|}
    \toprule
    \textbf{Rank} & \textbf{Actor/Actress} & {$\hat\beta$ (million \$)} \\
    \hline
    1  & Julie Andrews        & 260 \\
    \hline
    2  & Harrison Ford     & 181 \\
    \hline
    3  & Orlando Bloom        & 172 \\
    \hline
    4  & Richard Dreyfuss    & 168 \\
    \hline
    5  & Robert Downey Jr.        & 140 \\
    \hline
    6  & Ewan McGregor    & 125 \\
    \hline
    7  & Tobey Maguire        & 112 \\
    \hline
    8  & Mike Myers   & 99 \\
    \hline
    9  & Christian Bale         & 97 \\
    \hline
    10 & Michael Keaton      & 93 \\
    \hline
    11 & Tim Allen         & 91 \\
    \hline
    12 & Dustin Hoffman           & 84 \\
    \hline
    13 & Michelle Rodriguez       & 82 \\
    \hline
    14 & Willem Dafoe       & 80 \\
    \hline
    15 & Emma Watson        & 77 \\
    \hline
    16 & Robert Redford            & 74 \\
    \hline
    17 & Sigourney Weaver     & 73 \\
    \hline
    18 & Daniel Radcliffe       & 70 \\
    \hline
    19 & Ian McKellen & 66 \\
    \hline
    20 & Mark Ruffalo          & 62 \\
    \bottomrule
    \end{tabular}
    \caption{\footnotesize  Top 20 of $\hat\beta$'s when considering all the movies in our dataset.}
    \label{table:top_beta}
\end{table}

In our interpretation, each individual's $\hat\beta$ is the estimated contribution of that actor to the movie, which would on average obtain the box office earning given by the intercept value $\alpha_{680} = 279$ M\$ (which, thus, indicates the baseline box office result for a movie).
The network measures, $v^N$ and $v^C$, are computed using the co-starring network at the final date, that is, considering the network whose adjacency matrix is $\mathbf Z_{680}$.

\begin{figure}[h]
    \vspace{-30mm}
    \hspace{-20mm}
    \setlength{\abovecaptionskip}{-20mm}
    \includegraphics[width=1.24\textwidth]{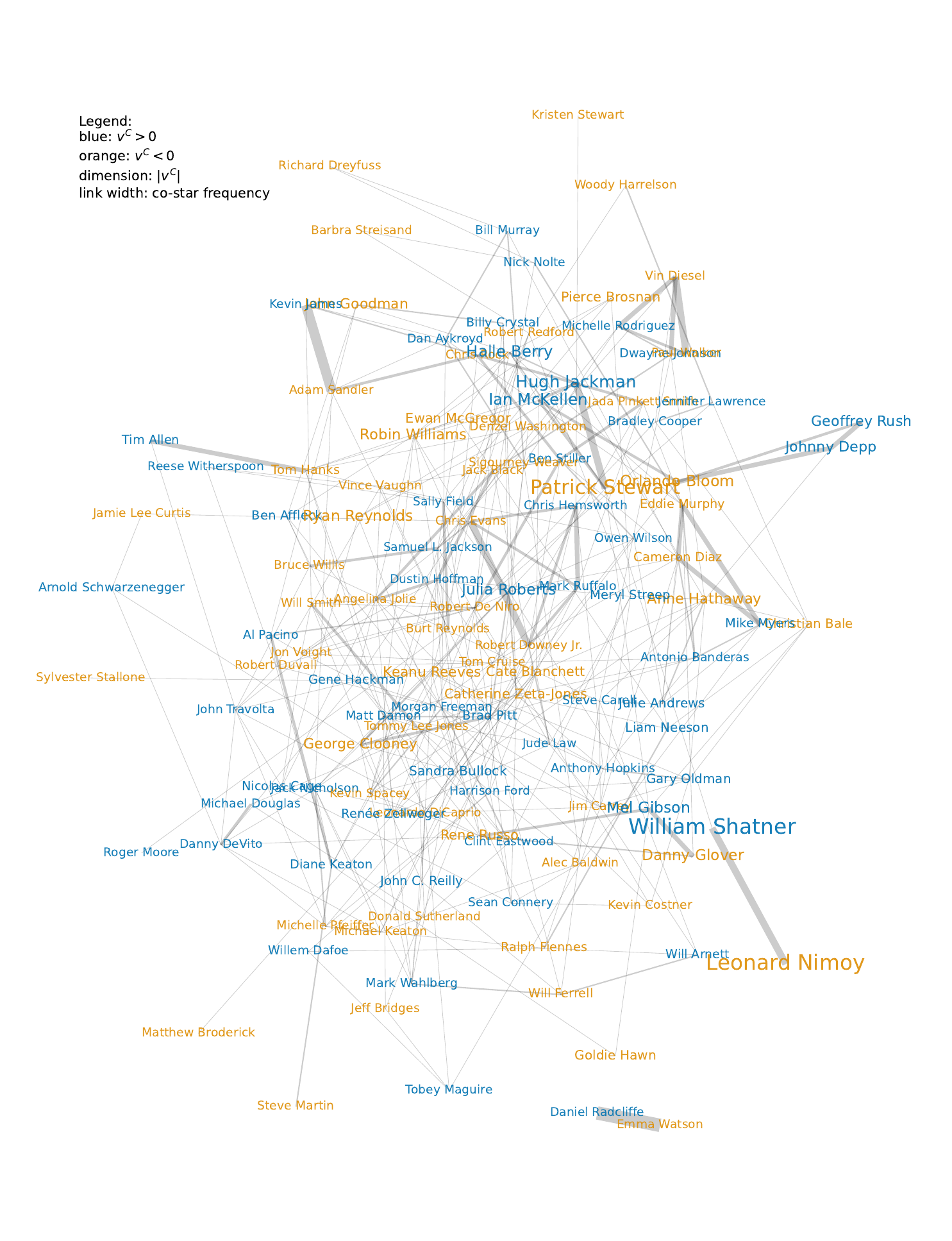}
    \caption{\footnotesize  Co--starring network of the 121 actors in our database, with larger font size for more central nodes according to correlation centrality $\mathbf v^C$. The two groups induced by this eigenvector are in different colors. As in Figure \ref{fig:net1}, the names' position is the same and link width is proportional to the number of movies two actors co-star in. Here, however, the name's dimension is different, because it is proportional to $|v^C|$ (rather than to $v^N$).}
    \label{fig:net2}
\end{figure}

The co-starring network in Figure \ref{fig:net2} shows the 121 actors in the dataset with font size proportional to $|v^C|$ and color given by the sign of $v^C$.

\clearpage
\subsection{Considering complementarities between actors}

This subsection extends the empirical exercise to the case of complementarities between actors, as introduced in Appendix~\ref{subsec:complementarity}. As is standard in econometric specifications with interactions, the vector $\mathbf{x}_t$ includes not only individual actor indicators, but also indicators for selected pairs of actors. Thus, the empirical exercise no longer evaluates only the nodes of the co-starring network, corresponding to individual actors, but also some of its links, corresponding to pairs of actors who appear jointly in movie $t$.

\begin{figure}[htb]
    \centering
    \includegraphics[width=.8\linewidth]{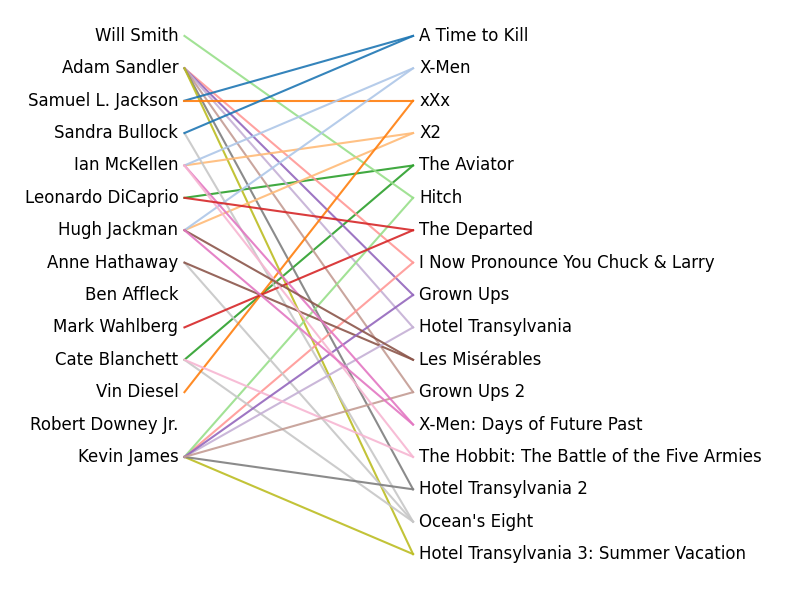}
    \caption{\small On the left, the 14 actors among the 121 in the dataset who appear in at least 4 movies both before and after the adjacency matrix $\bm Z_t$ reaches full rank. On the right, the 17 movies in which they co-star together (except Robert Downey Jr. who does not co-appear with others).}
    \label{fig:network_complementarities}
\end{figure}

To avoid an excessive number of pairs, given the number of variables relative to the total number of available observations, we restrict attention to the actors who appear most frequently in the dataset. Applying the same actor-selection criterion discussed in Section~\ref{subsec:moviebeta}, based on appearances before and after the full-rank threshold at $t=554$, we retain 14 actors, who co-star together in 17 movies and generate 12 distinct pairs. Figure~\ref{fig:network_complementarities} displays this restricted set.

\begin{figure}[htb]
    \centering
    \includegraphics[width=0.8\linewidth]{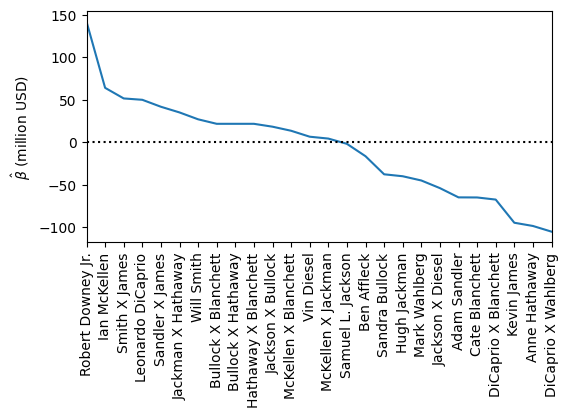}
    \caption{\small Estimated $\hat\beta$'s for 14 selected actors and for their complementarities, indicated by an ``X'' between actors' last names.}
    \label{fig:beta_hat_complementarities}
\end{figure}

For example, since \emph{A Time to Kill} features both Samuel L. Jackson and Sandra Bullock, we include the interaction between these two actors among the regressors. The total number of variables in the estimation is therefore given by 121 actor indicators plus 12 pair indicators. The corresponding estimated $\hat\beta$'s are shown in Figure~\ref{fig:beta_hat_complementarities}. Interestingly, the figure shows that actors such as Leonardo DiCaprio can have a positive estimated $\hat\beta$ as individual actors and, at the same time, negative estimated interaction coefficients when paired with others (e.g., with Cate Blanchett and with Mark Wahlberg).

\end{document}